\PassOptionsToPackage{dvipsnames,svgnames,table}{xcolor}
\PassOptionsToPackage{hyphens}{url}
\documentclass[sigplan, nonacm, screen]{acmart}

\AtBeginDocument{%
}

\usepackage{amsmath,amssymb,amsfonts}
\usepackage{graphicx}
\usepackage{tikz}
\usepackage{booktabs}  
\usepackage{paralist}
\newcommand{\para}[1]{\par\addvspace{\smallskipamount}\noindent\textbf{{#1.}}}
\usepackage{fancyvrb} 
\usepackage[utf8]{inputenc}    
\usepackage{enumitem}    
\usepackage{balance}
\usepackage{comment}
\usepackage{subcaption}
\usepackage{cleveref}
\usepackage{adjustbox}
\usepackage{tabularx}      
\usepackage{longtable}     
\usepackage{makecell}      
\usepackage{textcomp}      
\usepackage{ragged2e}      
\usepackage{threeparttable}
\crefname{algocf}{algorithm}{algorithms}
\Crefname{algocf}{Algorithm}{Algorithms}
\usepackage[T1]{fontenc} 
\usepackage{iftex} 
\usepackage{caption} 
\newcolumntype{L}{>{\RaggedRight\arraybackslash}X}
\newcolumntype{C}{>{\centering\arraybackslash}X}

\definecolor{tablehead}{HTML}{442266}

\newcommand{\param}[1]{\textcolor{red}{#1}} 
\newcommand{\xxx}[1]{\param{XXX}} 

\newcommand{\ignore}[1]{}

\newcounter{obs}
\definecolor{nbs}{rgb}{0.88, 0.07, 0.37}
\definecolor{agyc}{rgb}{0.37, 0.88, 0.07}
\definecolor{moegi}{rgb}{0.357, 0.537, 0.188}
\definecolor{burntorange}{rgb}{0.8, 0.33, 0.0}
\definecolor{carmine}{rgb}{0.59, 0.0, 0.09}
\definecolor{ceruleanblue}{rgb}{0.16, 0.32, 0.75}

\newif\ifcamerareadyiterations
\camerareadyiterationsfalse

\newif\ifcameraready
\camerareadytrue

\newif\ifdraft
\draftfalse

\newif\ifblind
\blindtrue

\newif\ifispassdraft
\ispassdraftfalse

\newif\ifshepherd
\shepherdfalse

\ifshepherd
\usepackage[colorinlistoftodos,prependcaption,textsize=small]{todonotes}

\newcommand{\scomment}[2]{\todo[size=\scriptsize, linecolor=ceruleanblue, bordercolor=ceruleanblue, backgroundcolor=white!90!ceruleanblue]{\textcolor{ceruleanblue}{
\textbf{S#1} #2}}}
\newcommand{\rcomment}[1]{\todo[size=\scriptsize, linecolor=burntorange, bordercolor=burntorange, backgroundcolor=white!90!burntorange]{\textcolor{burntorange}{
\textbf{#1}}}}

\else

\newcommand{\scomment}[2]{}
\newcommand{\rcomment}[1]{}

\fi

\ifdraft
    \usepackage[colorinlistoftodos,prependcaption,textsize=small]{todonotes}
    \newcommand{\nbcomment}[1]{\todo[size=\scriptsize, linecolor=orange, bordercolor=orange, backgroundcolor=white]{\textcolor{nbs}{\textbf{@nb:} #1}}}

    \newcommand{\mma}[1]{\textcolor{orange}{\textbf{[@mma: #1]}}}
    \newcommand\mmatodo[1]{{\textcolor{orange}{#1}}}
    \newcommand{\atbcomment}[1]{\todo[size=\scriptsize, linecolor=orange, bordercolor=orange, backgroundcolor=white]{\textcolor{blue}{\textbf{@atb:} #1}}}

    \newcommand{\omcrcomment}[1]{\todo[size=\scriptsize, linecolor=orange, bordercolor=orange, backgroundcolor=white]{\textcolor{blue}{\textbf{@om:} #1}}}

\else 
    \newcommand{\nbcomment}[1]{}

    \newcommand{\mma}[1]{}
    \newcommand\mmatodo[1]{}
    \newcommand\atbcomment[1]{}
    \newcommand\mmacomment[1]{}

    \newcommand{\omcrcomment}[1]{}
\fi

\ifispassdraft
    \usepackage[colorinlistoftodos,prependcaption,textsize=small]{todonotes}
    \renewcommand{\nbcomment}[1]{\todo[size=\scriptsize, linecolor=orange, bordercolor=orange, backgroundcolor=white]{\textcolor{nbs}{\textbf{@nb:} #1}}}
    
\fi

\definecolor{aliceblue}{rgb}{0.94, 0.97, 1.0}

\usepackage[framemethod=tikz]{mdframed}

\usepackage[most]{tcolorbox} 
\newtcolorbox[auto counter]{tkx}[2][]{%
    enhanced, breakable, center title,
    colframe = #2!45,
    colback  = #2!10,
    colbacktitle=#2!20,
    left=1.5pt,
    right=1.5pt,
    bottom=1.5pt,
    top=1.5pt,
    #1%
}

\newif\ifextendedappendix
\extendedappendixtrue

\hypersetup{
    colorlinks=true,
    linkcolor=ForestGreen,
    citecolor=ForestGreen,
    urlcolor=RoyalBlue,
    filecolor=IndianRed,
    pdftitle={The Illusion of Reachability: Control-Flow Fidelity of SPEC CPU Train Workloads}, 
    pdfauthor={Mahesh Madhav}, 
    pdfsubject={Benchmarks}, 
    pdfkeywords={Benchmarks, Compilers, CPU Performance}, 
    pdfnewwindow=true,
    pdfdisplaydoctitle=true,
    bookmarksopen=true
}
\begin{document}

\begin{abstract}

  Short benchmark inputs are widely used as practical substitutes for long reference workloads during profile-guided optimization (PGO), architectural simulation, and pre-silicon validation. However, this practice assumes that short inputs faithfully capture reference behavior. Evaluating SPEC CPU2017 and SPEC CPU2026 across GCC and LLVM on AArch64 and x86-64, we find that roughly one-third of PGO binaries trained on \texttt{train} inputs experience negative performance transfer on \texttt{ref} inputs, whereas reference-trained binaries recover this lost performance on several regressions.

  To understand and quantify why, we develop a multi-dimensional control-flow fidelity methodology, on top of a Valgrind-based profiling tool (\texttt{exp-branchprof}) that captures branch bias, short-history correlation, branch-target distributions, dynamic callgraphs, and control-flow graph (CFG) edges. We show that static reachability masks dynamic weight distortion. Missing event mass strongly tracks PGO transfer loss, offering practitioners a practical criterion; \(95\%\) dynamic-mass coverage with low total-variation distance is a conservative empirical heuristic for PGO transfer risk.
\end{abstract}

\title[The Illusion of Reachability: Control-Flow Fidelity of SPEC CPU Train Workloads]{The Illusion of Reachability:\texorpdfstring{\\\LARGE}{ }Control-Flow Fidelity of SPEC CPU Train Workloads}

\titlenote{This is an extended version of a paper accepted for presentation at the 2027 IEEE/ACM International Symposium on Code Generation and Optimization (CGO 2027), Salt Lake City, Utah, USA.}

\author{Mahesh Madhav}
\affiliation[obeypunctuation=true]{%
  \institution{Ampere Computing}, \city{Portland}, \state{OR}, \country{USA}
}
\email{mahesh@amperecomputing.com}

\maketitle
\pagestyle{plain}
\newcommand{\Red}[1]{{\color{red} #1}}
\newcommand{\asm}[1]{\texttt{#1}}
\newcommand{\sys}[1]{\texttt{#1}}
\newcommand{\kw}[1]{\textit{#1}}
\newcommand{\kwb}[1]{\textbf{#1}}
\newcommand{\type}[1]{\textit{#1}}
\newcommand{\Response}[1]{{\color{blue} #1}}
\newcommand{\XXX}[1]{\Red{\textbf{XXX[}#1\textbf{]}}}
\newcommand{\tocite}[1]{\Red{CITE:\cite{#1}}}
\newcommand{\toref}[1]{\Red{REF:\ref{#1}}}
\newcommand{\parasub}[1]{\smallskip\noindent\textit{{#1:}\xspace}}
\newcommand{\mahesh}[1]{\textcolor{purple}{#1}}
\newcommand{\anyone}[1]{\textcolor{blue}{#1}}
\newcommand{\niparagraph}[1]{\noindent\textbf{\textsf{#1}\hspace{0.5em}}}
\newcommand\TODO[1]{\textcolor{red}{TODO: #1}}

\newenvironment{CompactItemize}%
  {\begin{list}{$\blacktriangleright$}%
    {\leftmargin=\parindent \itemsep=2pt \topsep=2pt
     \parsep=0pt \partopsep=0pt}}%
  {\end{list}}
\renewcommand{\labelitemi}{$\blacktriangleright$}

\newcommand{\malloc}{{\texttt{Malloc}}}
\newcommand{\linklist}{{\textsf{Linked-List}}}
\newcommand{\plusplus}{\texttt{++}}


\section{Introduction}

Profile-guided optimization (PGO) and pre-silicon emulation are foundational to modern compiler and microprocessor development. Because full reference workloads in benchmark suites such as SPEC CPU2017 and CPU2026 \cite{cpu2017, cpu2026, cpu2026_comparison} require trillions of dynamic instructions and hours of execution time, practitioners routinely substitute them with shorter `train' inputs. The high-performance computing (HPC) community likewise relies on mini-applications and proxy workloads to make system co-design and evaluation tractable \cite{heroux_miniapps_2009, aaziz_proxy_correspondence_2018}. This practice relies on the assumption that the training workload faithfully preserves the dynamic execution characteristics of the full reference workload.

\begin{figure}[t]
  \centering
  \includegraphics[width=\columnwidth]{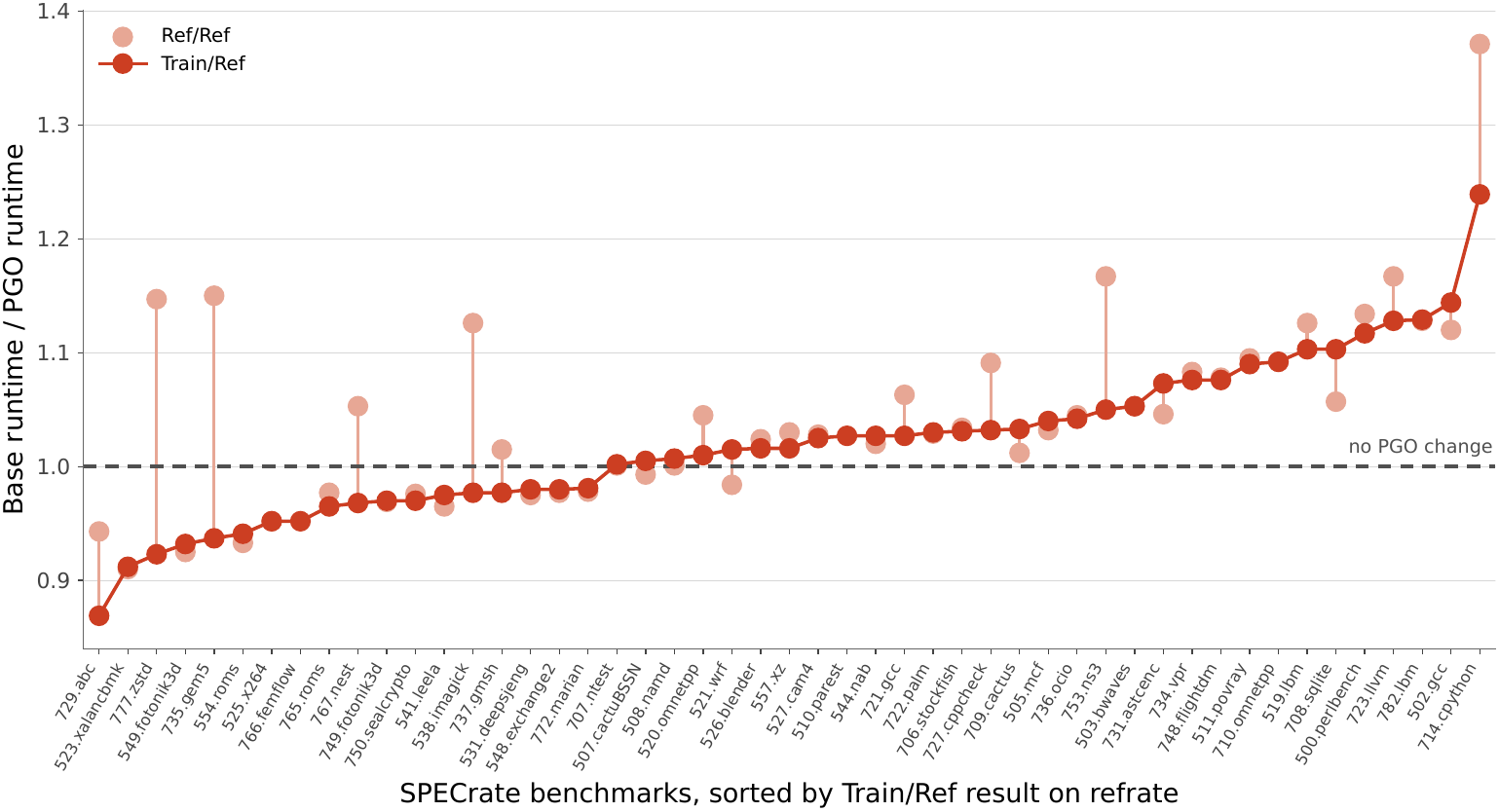}
  \caption{AmpereOneX \cite{AmpereOne_Brief, ampereone_perf} gcc-16.1 PGO transfer results for all 49 CPU2017 and CPU2026 rate benchmarks (single-threaded, single-copy), sorted by Train/Ref reference speedup (Base/PGO runtime; values below \(1.0\) indicate negative transfer). The lighter Ref/Ref series serves as a debug tool. Under matched profiles, \(28\%\) (5/18) of slowdowns recover to a speedup, isolating transfer mismatch, while \(56\%\) (10/18) persist as compiler PGO regressions.}
  \label{fig:ampere-gcc-pgo-scurve}
  \Description{Sorted line plot of base-over-PGO runtime ratios on the reference input for all SPEC CPU2017 and CPU2026 rate benchmarks on AmpereOneX with GCC 16.1. The foreground dark-red Train/Ref line determines the ascending benchmark order. A lighter red Ref/Ref line gives the matched-profile diagnostic control results, showing recovery in 28\% of slowdowns and persistent regressions in 56\%. Gaps denote unavailable measurements. Values below the dashed line at one indicate a PGO regression.}
\end{figure}

When that assumption holds, optimizations tuned on the training input
transfer cleanly to production runs. When it fails, compilers and
microarchitectural tuners optimize against misleading behavior. As shown in
\autoref{fig:ampere-gcc-pgo-scurve}, this failure mode is not a theoretical
edge case. In our experiments with GCC 16.1 on an AArch64 AmpereOneX system,
approximately one-third of all SPEC CPU2017 and CPU2026 rate benchmarks
experience \emph{negative transfer} when built with train-derived PGO. They
improve on their training input but suffer runtime slowdowns on the reference
input.  When we build matched PGO binaries trained directly on the reference
input, this performance loss is recovered on several of these workloads,
demonstrating that their slowdown is caused by profile transfer mismatch. Over
half of the regressions still persist, exposing compiler-internal PGO
limitations.

Why do training inputs fail to transfer? Prior studies on SPEC CPU2006 training inputs \cite{cpu2006_reftrain, cpu2006_workshop} and reduced-input sampling methods such as MinneSPEC and SimPoint \cite{minnespec, simpoints, bbv_distribution} established that input dataset choice alters program behavior. However, these prior characterizations mostly focused on static code reachability or isolated branch metrics.

In this paper, we expose the illusion of reachability. Across modern SPEC CPU benchmarks, training inputs frequently reach nearly all of the same basic blocks, functions, and branch sites as reference runs, yet they assign drastically different dynamic weights to those entities. Compiler transformations and post-link optimizers---including AutoFDO \cite{autofdo_cgo} and BOLT \cite{bolt_cgo}---depend heavily on relative execution frequency rather than mere code presence. This information guides inlining, basic-block layout, loop unrolling, and indirect-call promotion. Weight distortions can therefore mislead optimization heuristics and degrade performance.

To quantify these behavioral disparities, we present a multi-dimensional control-flow fidelity methodology that evaluates execution across two complementary perspectives. First, we capture macroscopic phase structure and whole-run execution distributions. We use Basic-Block Vectors (BBVs) via Valgrind's \texttt{exp-bbv} \cite{weaver-hipeac2008, valgrind-expbbv} to observe temporal phase behavior through recurrence plots, and quantify basic-block distribution overlap using Total Variation Distance (TVD) and hot-block coverage. Second, we capture microscopic control-flow event distributions. We offer a new Valgrind profiling tool, \texttt{exp-branchprof} \cite{ctrl_flow}, to collect five fine-grained profile families from unmodified binaries: dynamic branch-direction bias, 4-bit history-conditioned correlation, branch-target distributions, dynamic callgraph edges, and control-flow graph (CFG) edges.

Applying this framework to single-threaded SPEC CPU2017 and CPU2026 benchmarks, we show that missing dynamic event mass in training profiles strongly correlates with empirical PGO transfer loss. This result holds for GCC on AArch64 and LLVM on x86-64. We also extend our analysis to compare \texttt{refrate} and \texttt{refspeed} workloads, showing that even official reference-size inputs can exhibit meaningful distributional divergences. The outcome is a practical, reusable workflow that allows compiler engineers and hardware designers to diagnose input representativeness before investing in expensive optimization or emulation pipelines.

This paper makes the following contributions.

\begin{itemize}[leftmargin=11pt]
\item \textbf{Downstream Compiler PGO Evaluation.} We evaluate the runtime consequence of train-to-reference profile transfer across 49 SPEC CPU benchmarks using GCC 16.1 and LLVM 23.1 across ARM and x86 platforms, establishing the prevalence of negative PGO transfer.
\item \textbf{Control-Flow Fidelity Methodology.} We define a multi-dimensional fidelity framework that measures set coverage, dynamic event mass coverage, distribution overlap, and entropy across macroscopic BBVs and our five fine-grained profile families.
\item \textbf{Profiling Infrastructure.} We design and implement tooling and rollup infrastructure around \texttt{exp-branchprof} \cite{ctrl_flow}, a Valgrind plugin to extract fine-grained control-flow and dynamic edge distributions from unmodified binaries without source-level modifications.
\item \textbf{Workload Characterization and Root-Cause Analysis.} We provide a detailed benchmark level characterization of SPEC CPU2017 and CPU2026, identifying specific algorithmic and data-dependent outliers, and correlating missing profile event mass with PGO degradation.
\end{itemize}

\section{PGO Transfer Across Input Sizes}
\label{sec:pgo-runtime-results}


\definecolor{low}{HTML}{a31111} 
\definecolor{mid}{HTML}{FFFFFF}
\definecolor{high}{HTML}{FFFFFF}
\definecolor{keylow}{HTML}{FFFFFF}
\definecolor{keymid}{HTML}{E2F0D9}
\definecolor{keyhigh}{HTML}{70AD47}
\newcommand*{\opacity}{90}

\newcommand*{\minval}{0.000}
\newcommand*{\midval}{1.000}
\newcommand*{\maxval}{1.001}

\newcommand{\gradient}[1]{
    \ifdimcomp{#1pt}{>}{\maxval pt}{#1}{
        \ifdimcomp{#1pt}{<}{\minval pt}{#1}{
            \ifdimcomp{#1pt}{<}{\midval pt}{
                \pgfmathparse{int(round(100*(#1-\minval)/(\midval-\minval)))}
                \xdef\tempa{\pgfmathresult}
                \cellcolor{mid!\tempa!low!\opacity} #1
            }{
                \pgfmathparse{int(round(100*(#1-\midval)/(\maxval-\midval)))}
                \xdef\tempa{\pgfmathresult}
                \cellcolor{high!\tempa!mid!\opacity} #1
            }
    }}
}

\newcommand{\invgradient}[1]{
    \ifdimcomp{#1pt}{>}{\maxval pt}{#1}{
        \ifdimcomp{#1pt}{<}{\minval pt}{#1}{
            \pgfmathparse{int(round(100*(#1-\minval)/(\midval-\minval)))}
            \xdef\tempa{\pgfmathresult}
            \cellcolor{low!\tempa!mid!\opacity} #1
    }}
}

\newcommand{\keygradient}[2]{
    \ifdimcomp{#1pt}{>}{1pt}{\cellcolor{keyhigh!\opacity} #2}{
        \ifdimcomp{#1pt}{<}{0pt}{#2}{
            \ifdimcomp{#1pt}{<}{0.5pt}{
                \pgfmathparse{int(round(100*#1/0.5))}
                \xdef\tempa{\pgfmathresult}
                \cellcolor{keymid!\tempa!keylow!\opacity} #2
            }{
                \pgfmathparse{int(round(100*(#1-0.5)/0.5))}
                \xdef\tempa{\pgfmathresult}
                \cellcolor{keyhigh!\tempa!keymid!\opacity} #2
            }
    }}
}

\newcommand{\pgogradient}[1]{
    \ifdimcomp{#1pt}{>}{1.35pt}{\cellcolor{keyhigh!\opacity} #1}{
        \ifdimcomp{#1pt}{<}{0.65pt}{\cellcolor{low!\opacity} #1}{
            \ifdimcomp{#1pt}{<}{1.0pt}{
                \pgfmathparse{int(round(100*(#1-0.65)/(1.0-0.65)))}
                \xdef\tempa{\pgfmathresult}
                \cellcolor{mid!\tempa!low!\opacity} #1
            }{
                \pgfmathparse{int(round(100*(#1-1.0)/(1.35-1.0)))}
                \xdef\tempa{\pgfmathresult}
                \cellcolor{keyhigh!\tempa!mid!\opacity} #1
            }
    }}
}

\begin{table*}[t]
\centering
\footnotesize
\setlength{\tabcolsep}{3pt}
\renewcommand{\arraystretch}{0.74}
\caption{Runtime performance effect of PGO peak builds relative to base O3 builds of CPU2017 (top)
 and CPU2026 (bottom). Ratios are base runtime divided by PGO runtime, so values above 1.000 indicate that the PGO binary is faster. Column labels are profile input/evaluation input: Train/Train evaluates the train-PGO binary on the train input, Train/Ref evaluates that same train-PGO binary on the reference input, and Ref/Ref evaluates a reference-trained PGO binary on the reference input. Each entry uses SPEC harness selected median times from three iterations. The SPEC.org columns report the mean selected Peak/Base ratio and population size from Dec-2026 published SPEC results after excluding scores that do not show explicit PGO use. The vast majority of the published scores are from vendor compilers; none are from the two modern community compiler versions we tested. The low SPEC.org PGO mean for 538.imagick includes, for example, an official result from the Intel Compiler v18 with explicit \texttt{-prof-use} peak flags reporting a Peak/Base ratio of 0.619 \cite{spec-cpu2017-20190204-10957}. Entries shown with a dash [--] are Fortran benchmarks which do not build with llvm-23.1, failed PGO run due to \texttt{ulimit},  or are unavailable due to lack of data.}
\label{tab:pgo-runtime-ratios}
\begin{tabular}{lccc@{\hspace{3pt}}p{0.55em}@{\hspace{3pt}}ccc@{\hspace{3pt}}p{0.55em}@{\hspace{3pt}}ccc@{\hspace{3pt}}p{0.55em}@{\hspace{3pt}}cr}
\toprule
Benchmark & \multicolumn{3}{c}{AmpereOneX gcc-16.1} &  & \multicolumn{3}{c}{AMD EPYC gcc-16.1} &  & \multicolumn{3}{c}{AMD EPYC llvm-23.1} &  & \multicolumn{2}{c}{SPEC.org PGO} \\
\cmidrule(lr){2-4}\cmidrule(lr){6-8}\cmidrule(lr){10-12}\cmidrule(lr){14-15}
 & Train/Train & Train/Ref & Ref/Ref &  & Train/Train & Train/Ref & Ref/Ref &  & Train/Train & Train/Ref & Ref/Ref &  & Mean & $n$ \\
\midrule
500.perlbench & \pgogradient{1.139} & \pgogradient{1.117} & \pgogradient{1.134} &  & \pgogradient{1.142} & \pgogradient{1.113} & \pgogradient{1.121} &  & \pgogradient{1.097} & \pgogradient{1.059} & \pgogradient{1.099} &  & \pgogradient{1.136} & 7830 \\
502.gcc & \pgogradient{1.080} & \pgogradient{1.144} & \pgogradient{1.120} &  & \pgogradient{1.067} & \pgogradient{1.060} & \pgogradient{1.069} &  & \pgogradient{1.089} & \pgogradient{1.070} & \pgogradient{1.092} &  & \pgogradient{1.190} & 6714 \\
503.bwaves & \pgogradient{1.053} & \pgogradient{1.053} & \pgogradient{1.053} &  & \pgogradient{1.009} & \pgogradient{1.015} & \pgogradient{1.015} &  & \multicolumn{1}{c}{--} & \multicolumn{1}{c}{--} & \multicolumn{1}{c}{--} &  & \pgogradient{1.019} & 66 \\
505.mcf & \pgogradient{1.052} & \pgogradient{1.040} & \pgogradient{1.032} &  & \pgogradient{1.039} & \pgogradient{1.010} & \pgogradient{1.004} &  & \pgogradient{1.085} & \pgogradient{1.055} & \pgogradient{1.049} &  & \pgogradient{1.032} & 112 \\
507.cactuBSSN & \pgogradient{0.975} & \pgogradient{1.005} & \pgogradient{0.993} &  & \pgogradient{1.023} & \pgogradient{1.014} & \pgogradient{1.005} &  & \pgogradient{1.002} & \pgogradient{1.004} & \pgogradient{1.014} &  & \pgogradient{0.989} & 1113 \\
508.namd & \pgogradient{0.997} & \pgogradient{1.007} & \pgogradient{1.001} &  & \pgogradient{0.998} & \pgogradient{0.998} & \pgogradient{0.998} &  & \pgogradient{1.025} & \pgogradient{1.026} & \pgogradient{1.015} &  & \pgogradient{1.009} & 2765 \\
510.parest & \pgogradient{1.023} & \pgogradient{1.027} & \multicolumn{1}{c}{--} &  & \pgogradient{1.008} & \pgogradient{1.006} & \pgogradient{1.003} &  & \pgogradient{1.086} & \pgogradient{1.090} & \pgogradient{1.096} &  & \pgogradient{1.004} & 1421 \\
511.povray & \pgogradient{1.087} & \pgogradient{1.090} & \pgogradient{1.095} &  & \pgogradient{1.094} & \pgogradient{1.102} & \pgogradient{1.098} &  & \pgogradient{1.062} & \pgogradient{1.054} & \pgogradient{1.048} &  & \pgogradient{1.126} & 6356 \\
519.lbm & \pgogradient{1.102} & \pgogradient{1.103} & \pgogradient{1.126} &  & \pgogradient{1.001} & \pgogradient{0.999} & \pgogradient{1.007} &  & \pgogradient{0.971} & \pgogradient{0.955} & \pgogradient{1.412} &  & \pgogradient{1.043} & 2778 \\
520.omnetpp & \pgogradient{1.107} & \pgogradient{1.010} & \pgogradient{1.045} &  & \pgogradient{1.044} & \pgogradient{1.063} & \pgogradient{1.038} &  & \pgogradient{1.060} & \pgogradient{1.028} & \pgogradient{1.038} &  & \pgogradient{0.972} & 1446 \\
521.wrf & \pgogradient{1.002} & \pgogradient{1.015} & \pgogradient{0.984} &  & \pgogradient{1.017} & \pgogradient{1.026} & \pgogradient{1.025} &  & \multicolumn{1}{c}{--} & \multicolumn{1}{c}{--} & \multicolumn{1}{c}{--} &  & \pgogradient{1.023} & 3547 \\
523.xalancbmk & \pgogradient{1.198} & \pgogradient{0.912} & \pgogradient{0.910} &  & \pgogradient{1.133} & \pgogradient{0.939} & \pgogradient{1.011} &  & \pgogradient{1.193} & \pgogradient{0.955} & \pgogradient{1.128} &  & \pgogradient{1.169} & 2945 \\
525.x264 & \pgogradient{0.969} & \pgogradient{0.952} & \pgogradient{0.952} &  & \pgogradient{0.968} & \pgogradient{0.958} & \pgogradient{0.951} &  & \pgogradient{0.832} & \pgogradient{0.832} & \pgogradient{0.827} &  & \pgogradient{1.057} & 766 \\
526.blender & \pgogradient{0.994} & \pgogradient{1.016} & \pgogradient{1.024} &  & \pgogradient{0.954} & \pgogradient{0.948} & \pgogradient{0.947} &  & \pgogradient{0.936} & \pgogradient{0.953} & \pgogradient{0.937} &  & \pgogradient{1.008} & 1411 \\
527.cam4 & \pgogradient{1.021} & \pgogradient{1.025} & \pgogradient{1.028} &  & \pgogradient{1.006} & \pgogradient{1.017} & \pgogradient{1.016} &  & \multicolumn{1}{c}{--} & \multicolumn{1}{c}{--} & \multicolumn{1}{c}{--} &  & \pgogradient{1.021} & 2727 \\
531.deepsjeng & \pgogradient{1.022} & \pgogradient{0.980} & \pgogradient{0.975} &  & \pgogradient{0.883} & \pgogradient{0.922} & \pgogradient{0.936} &  & \pgogradient{0.961} & \pgogradient{0.988} & \pgogradient{0.987} &  & \pgogradient{0.993} & 1568 \\
538.imagick & \pgogradient{1.012} & \pgogradient{0.977} & \pgogradient{1.126} &  & \pgogradient{1.009} & \pgogradient{0.997} & \pgogradient{1.044} &  & \pgogradient{1.007} & \pgogradient{1.584} & \pgogradient{1.641} &  & \pgogradient{0.786} & 68 \\
541.leela & \pgogradient{0.973} & \pgogradient{0.975} & \pgogradient{0.965} &  & \pgogradient{0.887} & \pgogradient{0.915} & \pgogradient{0.907} &  & \pgogradient{0.979} & \pgogradient{0.972} & \pgogradient{0.980} &  & \pgogradient{1.015} & 2114 \\
544.nab & \pgogradient{1.027} & \pgogradient{1.027} & \pgogradient{1.020} &  & \pgogradient{1.010} & \pgogradient{1.011} & \pgogradient{1.008} &  & \pgogradient{1.504} & \pgogradient{1.492} & \pgogradient{1.492} &  & \pgogradient{1.009} & 1430 \\
548.exchange2 & \pgogradient{0.984} & \pgogradient{0.980} & \pgogradient{0.977} &  & \pgogradient{0.914} & \pgogradient{0.955} & \pgogradient{0.945} &  & \pgogradient{1.103} & \pgogradient{1.109} & \pgogradient{1.077} &  & \pgogradient{0.918} & 71 \\
549.fotonik3d & \pgogradient{0.947} & \pgogradient{0.932} & \pgogradient{0.925} &  & \pgogradient{0.992} & \pgogradient{0.976} & \pgogradient{0.994} &  & \pgogradient{0.993} & \pgogradient{0.982} & \pgogradient{0.988} &  & \pgogradient{1.013} & 66 \\
554.roms & \pgogradient{0.966} & \pgogradient{0.941} & \pgogradient{0.933} &  & \pgogradient{0.983} & \pgogradient{0.977} & \pgogradient{0.980} &  & \pgogradient{0.989} & \pgogradient{0.990} & \pgogradient{0.996} &  & \pgogradient{1.050} & 2808 \\
557.xz & \pgogradient{1.192} & \pgogradient{1.016} & \pgogradient{1.030} &  & \pgogradient{1.036} & \pgogradient{1.050} & \pgogradient{1.044} &  & \pgogradient{1.021} & \pgogradient{1.006} & \pgogradient{1.001} &  & \pgogradient{0.983} & 81 \\
\midrule
706.stockfish & \pgogradient{1.015} & \pgogradient{1.031} & \pgogradient{1.034} &  & \pgogradient{0.970} & \pgogradient{0.976} & \pgogradient{0.984} &  & \pgogradient{0.988} & \pgogradient{0.988} & \pgogradient{0.986} &  & \pgogradient{1.019} & 56 \\
707.ntest & \pgogradient{1.027} & \pgogradient{1.002} & \pgogradient{1.001} &  & \pgogradient{1.026} & \pgogradient{1.022} & \pgogradient{1.019} &  & \pgogradient{1.019} & \pgogradient{1.008} & \pgogradient{0.998} &  & \pgogradient{1.050} & 5 \\
708.sqlite & \pgogradient{1.154} & \pgogradient{1.103} & \pgogradient{1.057} &  & \pgogradient{1.121} & \pgogradient{1.066} & \pgogradient{1.102} &  & \pgogradient{1.125} & \pgogradient{1.099} & \pgogradient{1.133} &  & \pgogradient{1.090} & 89 \\
709.cactus & \pgogradient{1.022} & \pgogradient{1.033} & \pgogradient{1.012} &  & \pgogradient{1.006} & \pgogradient{1.001} & \pgogradient{1.002} &  & \pgogradient{0.995} & \pgogradient{0.997} & \pgogradient{0.995} &  & \pgogradient{1.003} & 2 \\
710.omnetpp & \pgogradient{1.109} & \pgogradient{1.092} & \pgogradient{1.092} &  & \pgogradient{1.061} & \pgogradient{1.084} & \pgogradient{1.088} &  & \pgogradient{1.078} & \pgogradient{1.097} & \pgogradient{1.119} &  & \pgogradient{1.083} & 79 \\
714.cpython & \pgogradient{1.257} & \pgogradient{1.239} & \pgogradient{1.371} &  & \pgogradient{1.195} & \pgogradient{1.172} & \pgogradient{1.328} &  & \pgogradient{1.346} & \pgogradient{1.261} & \pgogradient{1.427} &  & \pgogradient{1.237} & 89 \\
721.gcc & \pgogradient{1.165} & \pgogradient{1.027} & \pgogradient{1.063} &  & \pgogradient{1.095} & \pgogradient{1.070} & \pgogradient{1.087} &  & \pgogradient{1.103} & \pgogradient{1.073} & \pgogradient{1.080} &  & \pgogradient{1.047} & 73 \\
722.palm & \pgogradient{1.050} & \pgogradient{1.030} & \pgogradient{1.029} &  & \pgogradient{1.030} & \pgogradient{1.025} & \pgogradient{1.029} &  & \pgogradient{1.043} & \pgogradient{1.047} & \pgogradient{1.042} &  & \pgogradient{1.038} & 3 \\
723.llvm & \pgogradient{1.169} & \pgogradient{1.128} & \pgogradient{1.167} &  & \pgogradient{1.132} & \pgogradient{1.072} & \pgogradient{1.098} &  & \pgogradient{1.163} & \pgogradient{1.153} & \pgogradient{1.182} &  & \pgogradient{1.145} & 82 \\
727.cppcheck & \pgogradient{1.225} & \pgogradient{1.032} & \pgogradient{1.091} &  & \pgogradient{1.209} & \pgogradient{1.134} & \pgogradient{1.276} &  & \pgogradient{1.266} & \pgogradient{1.115} & \pgogradient{1.157} &  & \pgogradient{1.091} & 6 \\
729.abc & \pgogradient{1.033} & \pgogradient{0.869} & \pgogradient{0.943} &  & \pgogradient{1.030} & \pgogradient{0.949} & \pgogradient{1.034} &  & \pgogradient{1.028} & \pgogradient{0.985} & \pgogradient{1.006} &  & \pgogradient{1.004} & 1 \\
731.astcenc & \pgogradient{1.050} & \pgogradient{1.073} & \pgogradient{1.046} &  & \pgogradient{1.002} & \pgogradient{1.008} & \pgogradient{0.943} &  & \pgogradient{0.990} & \pgogradient{1.004} & \pgogradient{0.991} &  & \pgogradient{1.048} & 58 \\
734.vpr & \pgogradient{1.062} & \pgogradient{1.076} & \pgogradient{1.083} &  & \pgogradient{1.046} & \pgogradient{1.054} & \pgogradient{1.064} &  & \pgogradient{1.047} & \pgogradient{1.068} & \pgogradient{1.064} &  & \pgogradient{1.051} & 3 \\
735.gem5 & \pgogradient{1.121} & \pgogradient{0.937} & \pgogradient{1.150} &  & \pgogradient{1.081} & \pgogradient{0.910} & \pgogradient{1.090} &  & \pgogradient{1.142} & \pgogradient{0.963} & \pgogradient{1.114} &  & \pgogradient{1.022} & 58 \\
736.ocio & \pgogradient{1.056} & \pgogradient{1.042} & \pgogradient{1.045} &  & \pgogradient{1.003} & \pgogradient{1.015} & \pgogradient{1.013} &  & \pgogradient{1.011} & \pgogradient{0.975} & \pgogradient{0.960} &  & \multicolumn{1}{c}{--} & 0 \\
737.gmsh & \pgogradient{1.076} & \pgogradient{0.977} & \pgogradient{1.015} &  & \pgogradient{1.029} & \pgogradient{0.979} & \pgogradient{1.044} &  & \pgogradient{1.033} & \pgogradient{1.016} & \pgogradient{1.025} &  & \pgogradient{1.031} & 78 \\
748.flightdm & \pgogradient{1.105} & \pgogradient{1.076} & \pgogradient{1.078} &  & \pgogradient{1.042} & \pgogradient{1.077} & \pgogradient{1.081} &  & \pgogradient{1.130} & \pgogradient{1.066} & \pgogradient{1.074} &  & \pgogradient{1.168} & 80 \\
749.fotonik3d & \pgogradient{0.983} & \pgogradient{0.970} & \pgogradient{0.969} &  & \pgogradient{1.004} & \pgogradient{0.895} & \pgogradient{0.994} &  & \pgogradient{0.999} & \pgogradient{0.812} & \pgogradient{1.003} &  & \pgogradient{1.001} & 3 \\
750.sealcrypto & \pgogradient{0.975} & \pgogradient{0.970} & \pgogradient{0.976} &  & \pgogradient{0.956} & \pgogradient{0.954} & \pgogradient{0.967} &  & \pgogradient{0.975} & \pgogradient{0.972} & \pgogradient{0.980} &  & \pgogradient{1.039} & 2 \\
753.ns3 & \pgogradient{1.205} & \pgogradient{1.050} & \pgogradient{1.167} &  & \pgogradient{1.111} & \pgogradient{1.023} & \pgogradient{1.128} &  & \pgogradient{1.182} & \pgogradient{1.093} & \pgogradient{1.156} &  & \pgogradient{1.133} & 76 \\
765.roms & \pgogradient{1.023} & \pgogradient{0.965} & \pgogradient{0.977} &  & \pgogradient{1.001} & \pgogradient{1.000} & \pgogradient{1.001} &  & \pgogradient{0.995} & \multicolumn{1}{c}{--} & \multicolumn{1}{c}{--} &  & \pgogradient{1.017} & 3 \\
766.femflow & \pgogradient{0.923} & \pgogradient{0.952} & \multicolumn{1}{c}{--} &  & \pgogradient{0.666} & \pgogradient{0.712} & \pgogradient{0.636} &  & \pgogradient{1.035} & \pgogradient{1.036} & \pgogradient{1.036} &  & \pgogradient{1.049} & 3 \\
767.nest & \pgogradient{1.142} & \pgogradient{0.968} & \pgogradient{1.053} &  & \pgogradient{1.117} & \pgogradient{0.952} & \pgogradient{1.030} &  & \pgogradient{1.190} & \pgogradient{1.036} & \pgogradient{1.066} &  & \pgogradient{1.049} & 59 \\
772.marian & \pgogradient{1.028} & \pgogradient{0.981} & \pgogradient{0.978} &  & \pgogradient{1.107} & \pgogradient{0.940} & \pgogradient{0.990} &  & \pgogradient{0.980} & \pgogradient{0.986} & \pgogradient{0.990} &  & \pgogradient{1.026} & 3 \\
777.zstd & \pgogradient{1.146} & \pgogradient{0.923} & \pgogradient{1.147} &  & \pgogradient{1.040} & \pgogradient{0.950} & \pgogradient{1.031} &  & \pgogradient{1.143} & \pgogradient{0.970} & \pgogradient{1.032} &  & \pgogradient{1.015} & 57 \\
782.lbm & \pgogradient{1.133} & \pgogradient{1.129} & \pgogradient{1.128} &  & \pgogradient{1.010} & \pgogradient{1.003} & \pgogradient{1.001} &  & \pgogradient{1.444} & \pgogradient{1.475} & \pgogradient{1.450} &  & \pgogradient{1.022} & 3 \\
\bottomrule
\end{tabular}
\end{table*}

We begin by evaluating the downstream compiler impact when PGO relies on short training inputs. In standard benchmark methodology, peak binaries are generated using profiles collected on the \texttt{train} workload and then evaluated on the \texttt{ref} workload. To isolate the effect of profile input selection, we compare baseline \texttt{-O3} builds against PGO builds generated under two distinct profiling inputs. The first is the standard \texttt{train} input. The second is the full \texttt{ref} input, which serves as a matched-profile oracle upper bound. All runtime evaluations report the median execution time across three iterations on a single copy using the official SPEC harness.

\autoref{tab:pgo-runtime-ratios} summarizes runtime performance as the ratio of base runtime over PGO runtime (\(\mathrm{Base}/\mathrm{PGO}\)). Values above \(1.000\) indicate a performance speedup from PGO, while values below \(1.000\) indicate a performance regression.

The evaluation covers three profiling configurations across both AArch64 (AmpereOne A192-32X \cite{AmpereOne_Brief}) and x86-64 (AMD EPYC 9965 \cite{epyc9965}) platforms using GCC 16.1 \cite{gcc16} and LLVM 23.1 \cite{llvm23, llvm_paper}.

\begin{itemize}[leftmargin=11pt]
\item \textbf{Train/Train.} Evaluates the train-trained PGO binary on the train input. This serves as a sanity check to verify that PGO successfully optimizes the code paths it observed.
\item \textbf{Train/Ref.} Evaluates the train-trained PGO binary on the reference input. This represents the real-world deployment scenario, where training profiles are transferred to production runs, or official SPEC peak score reporting.
\item \textbf{Ref/Ref.} Evaluates a reference-trained PGO binary on the reference input. This matched-profile configuration isolates whether a workload is inherently receptive to PGO under ideal profile information.
\end{itemize}

To provide broader historical context, the final columns in \autoref{tab:pgo-runtime-ratios} report the mean Peak/Base ratios and sample counts (\(n\)) from published SPEC.org submissions, filtered to include only results with explicit profile-directed optimization flags.

Several benchmarks transfer effectively. For instance, we see that 714.cpython, 723.llvm, 782.lbm, and 710.omnetpp achieve substantial reference speedups ranging from \(8\%\) to over \(37\%\) across compilers and platforms.

Conversely, some workloads demonstrate severe negative transfer. In 729.abc, the train-PGO binary achieves a \(1.033\times\) speedup on the train input on AmpereOneX, but regresses to \(0.869\times\) on the reference input. Building the binary with reference profile feedback recovers performance to \(0.943\times\). Similarly in 735.gem5, Train/Train is \(1.121\times\), Train/Ref drops to \(0.937\times\), and Ref/Ref recovers to \(1.150\times\). And in 777.zstd, Train/Train is \(1.146\times\), Train/Ref drops to \(0.923\times\), and Ref/Ref recovers to \(1.147\times\). In these workloads, the profile improves the training input that generated it, but misleads compiler optimizations when applied to the reference workload.

Comparing Train/Ref against Ref/Ref provides a diagnostic control rather than a universal remedy. When Train/Ref regresses, the slowdown may stem from proxy mismatch or intrinsic PGO limitations (e.g., code bloat or register pressure). Of the 18 Train/Ref slowdowns (\(<1.000\)) on AmpereOneX GCC 16.1, 6 (\(33\%\)) materially recover by \(\ge 0.020\) under Ref/Ref. Five (\(28\%\)) reach a speedup (\(\ge 1.000\)), and 729.abc partially recovers; together, these cases isolate transfer mismatch. In contrast, 11 (\(61\%\); 10 or \(56\%\) with gain \(\le 0.010\)) persist as regressions, and 766.femflow (\(6\%\)) failed during PGO rebuild. Across all three \autoref{tab:pgo-runtime-ratios} configurations, 29--33 of 56 slowdown instances (\(52\%\)--\(59\%\)) persist under matched profiles, depending on the gain threshold. Thus, Ref/Ref supports a transfer-mismatch attribution only when it improves over Train/Ref.

A clear example of a persistent compiler regression is CPU2026 766.femflow on AMD EPYC with GCC 16.1. All three measured configurations regress, yielding \(0.666\times\) for \mbox{Train/Train}, \(0.712\times\) for \mbox{Train/Ref}, and \(0.636\times\) for \mbox{Ref/Ref}. Because the matched reference profile fails to recover performance, this loss reflects a compiler optimization regression rather than input divergence. Indeed, as evaluated in \autoref{sec:results}, 766.femflow maintains complete dynamic control-flow coverage and matching execution distributions between inputs, and achieves a consistent \(1.036\times\) speedup under LLVM 23.1. This GCC PGO regression has been reported upstream as PR128022 \cite{gcc-pr128022}. Diagnostic profiling reveals that GCC's interprocedural scalar replacement pass swaps packed-double SIMD vector operations in \texttt{dealii::VectorizedArray} with a suboptimal scalar stack-copy loop. Disabling this pass during PGO using \texttt{-fno-ipa-sra} eliminates the regressions. It instead provides speedups of \(1.123\times\) (Train/Train) and \(1.156\times\) (Train/Ref).

While these runtime measurements establish the presence of PGO transfer failure, runtime ratios alone cannot reveal which dynamic behaviors the training input failed to preserve. A performance metric cannot distinguish whether the compiler suffered from missing basic blocks, altered branch biases, shifted dynamic call targets, or distorted CFG edge weights. This motivates the creation of a control-flow profiling tool, along with a multi-dimensional fidelity methodology presented in the next section.

\section{Control-Flow Fidelity Methodology}
\label{sec:control-flow-methodology}

The PGO transfer results in \autoref{sec:pgo-runtime-results} establish that training-derived profiles can fail to transfer to reference executions. To diagnose and quantify the behavioral differences between executions of the same program, we evaluate control-flow across multiple dimensions. We combine macroscopic phase analysis using BBVs with fine-grained control-flow profiling using \texttt{exp-branchprof} across our five profile families.

\subsection{Build Configuration}
\label{data_collection}

All profile-fidelity measurements in this study use binaries compiled with GCC 16.1 at optimization level \texttt{-O3} targeting the AArch64 ISA. Evaluating identical binaries across both input sizes ensures that the static instruction stream, symbol layout, and basic-block addresses remain fixed. Consequently, all measured fidelity differences stem exclusively from workload-dependent execution paths rather than compiler or layout variations.

When compared against the x86-64 and LLVM PGO runs from \autoref{sec:pgo-runtime-results}, these AArch64 GCC profile metrics serve as workload-level proxies for input representativeness in comparisons with x86-64 LLVM runtime outcomes. They do not exactly reflect LLVM's internal intermediate representation (IR) profile weights. Our profiler evaluates whether train and ref exercise the same control-flow paths, whereas the PGO experiments measure how different compiler optimization pipelines respond to those profile inputs.

\subsection{Basic-Block Vector Methodology}
\label{bbv_methodology}

BBVs summarize program execution as sparse frequency vectors over executed basic blocks. We collect BBVs using Valgrind's \texttt{exp-bbv} tool \cite{weaver-hipeac2008, valgrind-expbbv, valgrind}, recording dynamic basic-block executions in discrete intervals of one billion instructions. Single-threaded SPEC reference runs span one to two trillion instructions, so this interval size yields 1,000 to 2,000 intervals per workload. It exposes coarse-grained phase transitions while maintaining computational and visual tractability for self-similarity analysis.


\begin{figure}[t]
  \centering
  \includegraphics[width=1.0\linewidth]{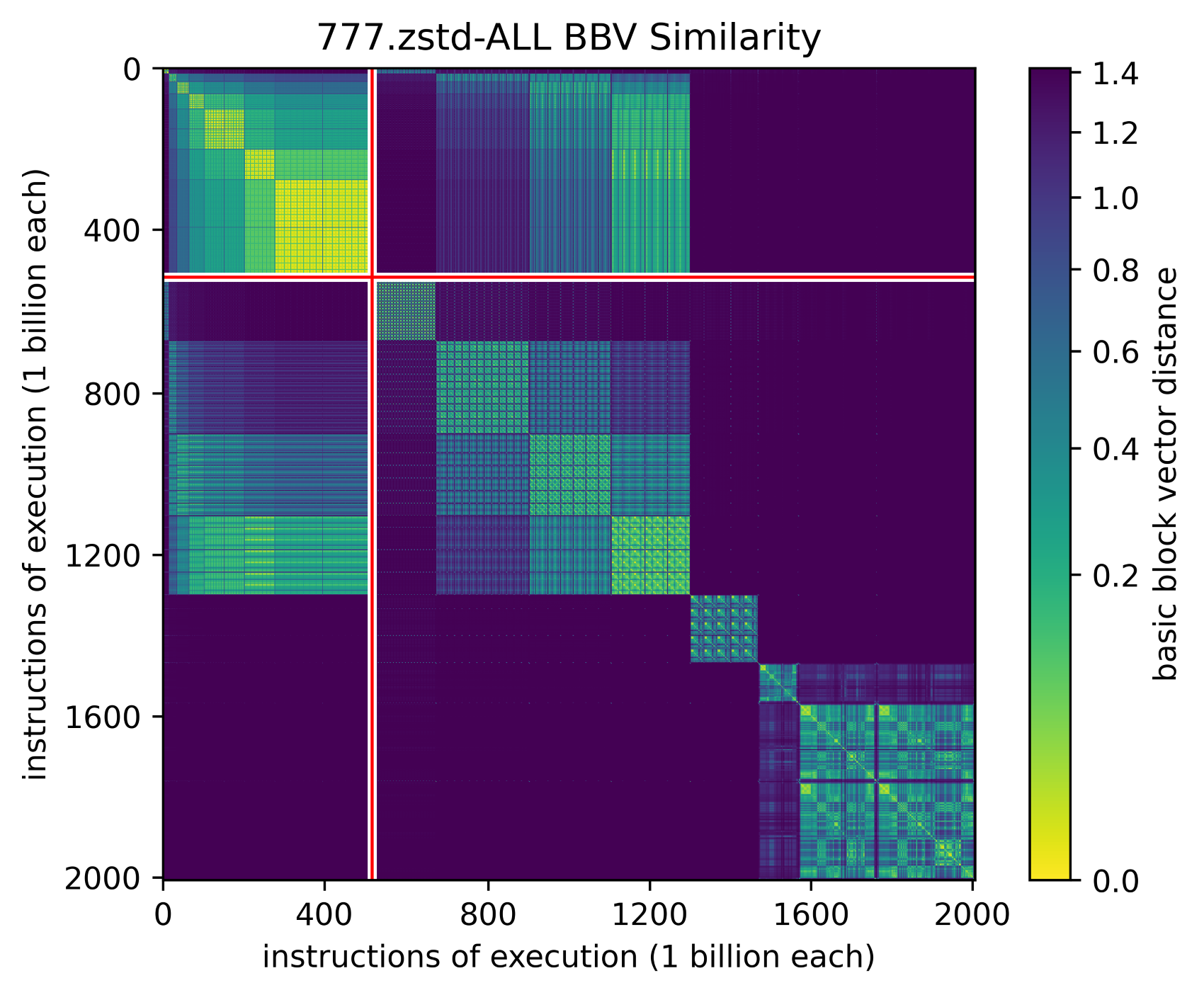}
  \caption{BBV recurrence plot for 777.zstd. Training intervals precede reference intervals on both axes; red lines at interval 500 mark the boundary and are not data. Diagonal quadrants show within-input recurrence, and off-diagonal quadrants show cross-input similarity. Lighter cells denote smaller Euclidean BBV distance. Training phases recur through the first half of the reference execution, but the second half (past 1300) exhibits distinct behavior that is unexercised by train.}
  \label{fig:zstd-bbvss}
  \Description{A BBV distance matrix for 777.zstd. Training intervals occupy the first 500 rows and columns, followed by reference intervals; black boundary lines separate them. The two diagonal quadrants depict within-input recurrence, and the two off-diagonal quadrants depict train-reference similarity. Lighter cells indicate smaller Euclidean distance. The first half of the reference run resembles training, whereas the latter half is dissimilar.}
\end{figure}

To evaluate phase recurrence, we concatenate the normalized interval vectors from the training run followed by the reference run, and construct an all-pairs Euclidean distance matrix. The diagonal quadrants depict internal phase structure within each run, whereas the off-diagonal quadrants show whether phases established during training recur during reference execution. \autoref{fig:zstd-bbvss} illustrates this recurrence structure for 777.zstd.

To quantify whole-run basic-block fidelity, we aggregate intervals into whole-run histograms and evaluate five complementary statistical measures.

    \begin{itemize}[leftmargin=11pt, itemsep=1.5pt, parsep=0pt]
    \item \textbf{Set Overlap.} Unweighted coverage ($\mathrm{C}$) and accuracy ($\mathrm{A}$) assessing whether identical static basic-block identities
  are reached across both runs.
    \item \textbf{Dynamic Mass Overlap.} Event-weighted coverage ($\mathrm{WC}$) and accuracy ($\mathrm{WA}$) measuring the fraction
  of total reference dynamic instruction mass covered by training-observed blocks, and the fraction of training execution mass spent
  in reference-relevant code.
    \item \textbf{Distributional Distance.} $\mathrm{TVD}$ measuring whether training and reference runs
  assign identical relative execution weights to shared blocks.
    \item \textbf{Vector Alignment.} Cosine similarity ($\mathrm{Cos}$) measuring directional alignment between whole-run dynamic
  frequency vectors in the basic-block coordinate space.
    \item \textbf{Hot-Block Focus.} Set coverage ($\mathrm{HotC}$) and dynamic frequency coverage ($\mathrm{HotF}$) restricted to the
  minimal subset of basic blocks for the top \(90\%\) of ref execution mass.
    \end{itemize}

Complete mathematical formulations for these metrics appear in \cite{ctrl_flow}. Together, the BBV recurrence plots capture temporal phase behavior, while the aggregate histogram metrics quantify whole-program coverage and distribution fidelity.

\subsection{Conditional Branch Bias and History Correlation}
\label{sec:branch-methodology}

To characterize branch-direction behavior, \texttt{exp-branchprof} records dynamic taken and not-taken counts for every executed conditional branch. From these counts, we compute the empirical taken probability, branch bias, and binary entropy for each static branch PC. At the benchmark level, we aggregate execution mass into bias categories, identifying branches that are near-unbiased, highly biased, or invariant.

Because static branch bias alone does not indicate whether outcome variation follows predictable temporal patterns, the profiler also records history-conditioned branch outcomes. For each conditional branch execution, the tool captures the 4-bit per-thread global branch history and increments the outcome counter in the corresponding branch and history bucket. Comparing aggregate branch entropy against history-conditioned entropy measures the reduction in outcome uncertainty provided by short global history. All entropy calculations use base-2 logarithms and are reported in bits. Complete formulas appear in \cite{ctrl_flow}.

These metrics characterize dynamic workload behavior rather than simulating a specific hardware branch predictor, table capacity, or aliasing scheme. They evaluate whether the training input covers reference-critical branch PCs, reproduces similar branch biases, and preserves short-history correlation patterns.

\subsection{Branch-Target Profiles}
\label{sec:branch-target-methodology}

The branch-target profile records dynamic destination distributions for control transfers resolved at runtime. Profile keys are \((\mathrm{branch\_pc}, \mathrm{target\_pc})\) pairs with associated execution counts. While related to general CFG edges, branch-target profiling specifically isolates destination sets reached from dynamic branch, jump, and call sites. This makes it directly applicable to compiler decisions regarding indirect-call promotion, polymorphic inline caching, devirtualization, and code layout.

When comparing training and reference executions, key coverage and accuracy measure static target-pair set overlap. Event coverage (\(E\)) quantifies the fraction of total dynamic reference target-event mass accounted for by target keys observed during training. We also evaluate reference-event-weighted target-entropy error across shared branch PCs to determine whether common dynamic sites exhibit consistent monomorphic or polymorphic behavior across inputs.

Branch-target event coverage serves as the primary branch-level metric in our evaluation in \autoref{sec:results} (\autoref{tab:cpu2026-reference-profile-summary} and \autoref{tab:cpu2017-reference-profile-summary}). While branch-direction bias remains useful for conditional branch characterization, branch-target event coverage directly captures whether training workloads observe the concrete destination edges that drive target-sensitive compiler optimizations.

\subsection{Dynamic Edge Profiles: Calls and Control-Flow}
\label{sec:dynamic-edge-methodology}

We characterize dynamic callgraphs and CFGs using a unified weighted directed-edge model. Each executed edge is recorded as a tuple \((s, d, C_{s,d})\), where \(s\) is the source instruction address, \(d\) is the destination address, and \(C_{s,d}\) is the dynamic transfer count.

In callgraphs, an edge connects a callsite address \(s\) to a callee entry \(d\), capturing call volume, polymorphism, and fan-in relevant to compiler inlining. In CFGs, an edge connects an executed transfer source to its destination, mapping intra-procedural paths, basic-block layout, and loop structure.

For both families, our summary tables report key cardinality, key set overlap (coverage \(C\) and accuracy \(A\)), and dynamic reference event coverage (\(E\)). They also report reference-event-weighted target entropy error (\(\mathrm{Tgt\text{-}En}\)) for callgraphs and successor entropy error (\(\mathrm{Succ\text{-}En}\)) for CFGs. Operating at the machine-instruction level, these edge profiles provide a concrete characterization of dynamic control-flow topology.

\subsection{Metric Hierarchy and Interpretation Guide}
\label{sec:metric-hierarchy}

Because compiler optimizations interact with program control flow at multiple
granularities, our framework collects a multi-dimensional set of execution
statistics. This is an operational hierarchy to guide
interpretation, since not every collected statistic is an
independent predictor of transfer loss, and not all measures are equally
informative. Although this is not a proven minimal set, it was found empirically
valuable for our analysis (\autoref{tab:metric-hierarchy}):

\begin{table}[t]
\centering
\footnotesize
\setlength{\tabcolsep}{3pt}
\caption{Control-flow metric interpretation hierarchy. We do not claim all measures are independent predictors or form a minimal set; multi-dimensional profiles expose distinct transfer blind spots.}
\label{tab:metric-hierarchy}
\begin{tabularx}{\columnwidth}{@{}l >{\RaggedRight}p{0.32\columnwidth} L@{}}
\toprule
\textbf{Role} & \textbf{Key Metrics} & \textbf{Interpretation \& Diagnostic Purpose} \\
\midrule
\textbf{Primary Risk} & BBV $\mathrm{WC}$, $\mathrm{HotF}$; Edge Event $E$ & Primary screening signal; missing dynamic mass directly flags unexercised ref paths. \\
\addlinespace[2pt]
\textbf{Companion} & Distance $\mathrm{TVD}$, Cosine Similarity & Essential companion to coverage; quantifies mass distortion on shared code. \\
\addlinespace[2pt]
\textbf{Structural} & Target, Callgraph, CFG keys ($C$, $A$, $E$) & Diagnoses \emph{where} missing mass occurs (indirect calls, inlining, intra-procedural paths). \\
\addlinespace[2pt]
\textbf{Supporting} & Branch bias, 4-bit history, entropy errors & Context on branch predictability and outcome uncertainty; not standalone predictors. \\
\bottomrule
\end{tabularx}
\end{table}

\begin{itemize}[leftmargin=11pt, itemsep=1.5pt, parsep=0pt]
\item \textbf{Primary Risk Signals (Event Mass):} Dynamic mass overlap (\(\mathrm{WC}\)), hot-block frequency coverage (\(\mathrm{HotF}\)), and edge event coverage (\(E\)) across branch targets, callgraphs, and CFG edges provide the primary screening indicators for input transfer risk. Missing event mass directly flags unexercised reference execution paths.
\item \textbf{Necessary Companion to Coverage (Distributional Distance):} Distributional distance (\(\mathrm{TVD}\)) and vector alignment (\(\mathrm{Cos}\)) must be evaluated jointly with coverage. High coverage is necessary but insufficient; an input can reach nearly all reference basic blocks yet assign distorted execution weights that misdirect profile-guided optimizations.
\item \textbf{Structural Failure Localization (Edge Profiles):} Fine-grained profiles (branch targets, dynamic callgraphs, and CFG edges) diagnose \emph{where} missing mass occurs. Each profile family captures distinct compiler vulnerabilities (indirect-call devirtualization, callsite inlining, loop layouts), preventing blind spots where a benchmark appears sound along one dimension but divergent along another.
\item \textbf{Supporting Diagnostic Context (Branch Direction and Entropy):} Conditional branch bias, short-history correlation, and entropy-reduction measures provide useful supporting diagnostic context on branch predictability. However, branch-direction correspondence alone is an insufficient standalone PGO predictor; \cite{ctrl_flow} provides detailed branch-direction analyses.
\end{itemize}

\subsection{Valgrind Branch-Profile Implementation}
\label{sec:exp-branchprof-implementation}

We implemented \texttt{exp-branchprof} as a Valgrind tool operating on VEX IR. By instrumenting machine code directly at runtime, the tool profiles unmodified benchmark binaries without requiring source-code access, compiler plugin support, or build-system modifications. Consequently, the exact same binaries can be used for native execution, BBV extraction, and fine-grained control-flow profiling.

While prior tools like CFGgrind \cite{cfggrind} focus on full CFG reconstruction and source-level symbolization, we specifically designed \texttt{exp-branchprof}  for statistical profile comparison. The tool intercepts conditional exits, call instructions, indirect control transfers, and block terminators, accumulating transition frequencies in search trees held in memory. At process exit, it serializes five address-keyed profile tables: conditional branch counts, 4-bit history conditioned outcomes, branch-target distributions, dynamic callgraph edges, and dynamic CFG transitions. Complete implementation details and CSV data schemas appear in \cite{ctrl_flow}.

\subsection{Overhead, Reproducibility, and Scope}
\label{sec:overhead-limitations}

Because \texttt{exp-branchprof} is designed for offline characterization rather than online deployment, execution overhead is typical for dynamic binary translation frameworks. Across all evaluated SPEC benchmarks, the median profiling slowdown is \(49\times\), with an interquartile range of \(29\times\) to \(85\times\). Profiling overhead is primarily driven by dynamic control-flow frequency per native second rather than absolute binary size. Workloads with intense control-flow (such as 753.ns3, 735.gem5, and 523.xalancbmk) experience higher slowdowns due to increased instrumentation callback density.

To verify measurement reproducibility, we collected three independent train and refrate profiles for three SPEC workloads which exhibit severe control-flow fidelity gaps: 729.abc, 735.gem5, and 777.zstd. Across all within-input repetitions and five profile families, event coverage is at least \(0.99999998\) and repeated-run TVD is at most \(1.59 \times 10^{-4}\), far below the corresponding train/refrate gaps.

Our experimental study is scoped to single-threaded benchmark executions. Although \texttt{exp-branchprof} tracks short branch history on a per-thread basis, its summary tables aggregate process-wide transitions. Evaluating single-threaded executions isolates input-dependent control-flow divergence from multi-threaded scheduling non-determinism. Because profiles are indexed by instruction addresses, all comparisons evaluate identical binaries built under fixed compiler and linking configurations.

\section{Control-Flow Fidelity Results}
\label{sec:results}

Having established the profiling methodology, we evaluate train-to-reference control-flow fidelity across SPEC CPU2017 and SPEC CPU2026. We first analyze whole-corpus fidelity patterns to identify stable workloads and prominent outliers. Next, we apply the framework to paired \texttt{refrate} and \texttt{refspeed} executions. Finally, we connect the observed control flow fidelity gaps to the empirical PGO transfer outcomes reported in \autoref{sec:pgo-runtime-results}.

\subsection{Broader Train-to-Ref Fidelity Characterization}
\label{sec:broad-fidelity-results}

\begin{table}[t]
\centering
\footnotesize
\setlength{\tabcolsep}{3.0pt}
\setlength{\aboverulesep}{0pt}
\setlength{\belowrulesep}{0pt}
\caption{CPU2026 train-to-reference BBV histogram cardinality and fidelity. KBB T/R reports train/reference unique basic-block identities in thousands, shaded by the reference basic-block count using a log scale. C and A report unweighted basic-block coverage and accuracy. WC and WA report frequency-weighted coverage and accuracy. TVD is total variation distance over normalized basic-block frequencies. Cos is cosine similarity. HotC and HotF report train coverage of the reference hot-block set by block identity and by hot-block dynamic frequency. Coverage, accuracy, weighted coverage, weighted accuracy, cosine, and hot-block coverage cells use a colored gradient where lower is worse; TVD uses the inverted gradient where higher is worse.}
\label{tab:cpu2026-bbv-summary}
\begin{adjustbox}{max width=\columnwidth}
\begin{tabular}{lccccccccc}
\toprule
Benchmark & KBB T/R & C & A & WC & WA & TVD & Cos & HotC & HotF \\
\midrule
706.stockfish & \keygradient{0.106}{4.21/4.47} & \gradient{0.939} & \gradient{0.998} & \gradient{1.000} & \gradient{1.000} & \invgradient{0.054} & \gradient{0.996} & \gradient{1.000} & \gradient{1.000} \\
707.ntest & \keygradient{0.254}{9.11/9.10} & \gradient{0.999} & \gradient{0.997} & \gradient{1.000} & \gradient{1.000} & \invgradient{0.519} & \gradient{0.766} & \gradient{1.000} & \gradient{1.000} \\
708.sqlite & \keygradient{0.385}{16.7/17.1} & \gradient{0.980} & \gradient{1.000} & \gradient{0.903} & \gradient{1.000} & \invgradient{0.246} & \gradient{0.913} & \gradient{0.900} & \gradient{0.898} \\
709.cactus & \keygradient{0.474}{26.1/26.1} & \gradient{1.000} & \gradient{1.000} & \gradient{1.000} & \gradient{1.000} & \invgradient{0.015} & \gradient{1.000} & \gradient{1.000} & \gradient{1.000} \\
710.omnetpp & \keygradient{0.538}{34.0/35.5} & \gradient{0.942} & \gradient{0.984} & \gradient{0.977} & \gradient{1.000} & \invgradient{0.310} & \gradient{0.667} & \gradient{0.983} & \gradient{0.992} \\
714.cpython & \keygradient{0.593}{45.7/46.3} & \gradient{0.985} & \gradient{0.999} & \gradient{0.995} & \gradient{0.984} & \invgradient{0.359} & \gradient{0.900} & \gradient{0.991} & \gradient{0.996} \\
721.gcc & \keygradient{1.000}{278/327} & \gradient{0.803} & \gradient{0.945} & \gradient{0.999} & \gradient{1.000} & \invgradient{0.291} & \gradient{0.661} & \gradient{0.997} & \gradient{0.999} \\
722.palm & \keygradient{0.369}{15.8/15.8} & \gradient{0.991} & \gradient{0.995} & \gradient{0.975} & \gradient{0.996} & \invgradient{0.162} & \gradient{0.961} & \gradient{0.935} & \gradient{0.982} \\
723.llvm & \keygradient{0.923}{201/226} & \gradient{0.846} & \gradient{0.951} & \gradient{0.991} & \gradient{0.981} & \invgradient{0.195} & \gradient{0.876} & \gradient{0.985} & \gradient{0.992} \\
727.cppcheck & \keygradient{0.705}{76.0/79.3} & \gradient{0.841} & \gradient{0.878} & \gradient{0.939} & \gradient{0.998} & \invgradient{0.507} & \gradient{0.800} & \gradient{0.801} & \gradient{0.939} \\
729.abc & \keygradient{0.563}{15.5/40.2} & \gradient{0.357} & \gradient{0.923} & \gradient{0.488} & \gradient{0.839} & \invgradient{0.795} & \textcolor{white}{\gradient{0.015}} & \gradient{0.549} & \gradient{0.494} \\
731.astcenc & \keygradient{0.268}{9.06/9.73} & \gradient{0.930} & \gradient{0.999} & \gradient{0.985} & \gradient{1.000} & \invgradient{0.246} & \gradient{0.808} & \gradient{1.000} & \gradient{1.000} \\
734.vpr & \keygradient{0.636}{58.0/56.9} & \gradient{0.983} & \gradient{0.963} & \gradient{0.999} & \gradient{0.992} & \invgradient{0.205} & \gradient{0.908} & \gradient{0.998} & \gradient{0.999} \\
735.gem5 & \keygradient{0.863}{131/170} & \gradient{0.772} & \gradient{1.000} & \gradient{0.547} & \gradient{1.000} & \invgradient{0.528} & \gradient{0.831} & \gradient{0.420} & \gradient{0.554} \\
736.ocio & \keygradient{0.447}{22.5/22.9} & \gradient{0.965} & \gradient{0.982} & \gradient{0.916} & \gradient{0.883} & \invgradient{0.309} & \gradient{0.804} & \gradient{0.900} & \gradient{0.924} \\
737.gmsh & \keygradient{0.583}{33.6/44.1} & \gradient{0.623} & \gradient{0.816} & \gradient{0.775} & \gradient{0.718} & \invgradient{0.569} & \gradient{0.557} & \gradient{0.804} & \gradient{0.782} \\
748.flightdm & \keygradient{0.469}{25.3/25.5} & \gradient{0.933} & \gradient{0.940} & \gradient{0.993} & \gradient{0.994} & \invgradient{0.231} & \gradient{0.898} & \gradient{0.994} & \gradient{0.999} \\
749.fotonik3d & \keygradient{0.229}{7.88/8.07} & \gradient{0.975} & \gradient{0.999} & \gradient{0.968} & \gradient{1.000} & \invgradient{0.468} & \gradient{0.687} & \gradient{0.941} & \gradient{0.966} \\
750.sealcrypto & \keygradient{0.265}{9.54/9.58} & \gradient{0.995} & \gradient{0.999} & \gradient{1.000} & \gradient{1.000} & \invgradient{0.003} & \gradient{1.000} & \gradient{1.000} & \gradient{1.000} \\
753.ns3 & \keygradient{0.858}{118/166} & \gradient{0.710} & \gradient{0.999} & \gradient{0.820} & \gradient{1.000} & \invgradient{0.403} & \gradient{0.866} & \gradient{0.773} & \gradient{0.836} \\
765.roms & \keygradient{0.414}{19.6/19.6} & \gradient{1.000} & \gradient{1.000} & \gradient{1.000} & \gradient{1.000} & \invgradient{0.017} & \gradient{1.000} & \gradient{1.000} & \gradient{1.000} \\
766.femflow & \keygradient{0.546}{36.3/37.0} & \gradient{0.981} & \gradient{1.000} & \gradient{1.000} & \gradient{1.000} & \invgradient{0.054} & \gradient{0.996} & \gradient{1.000} & \gradient{1.000} \\
767.nest & \keygradient{0.546}{32.4/37.0} & \gradient{0.865} & \gradient{0.985} & \gradient{0.688} & \gradient{0.745} & \textcolor{white}{\invgradient{0.885}} & \textcolor{white}{\gradient{0.061}} & \gradient{0.549} & \gradient{0.708} \\
772.marian & \keygradient{0.362}{15.7/15.3} & \gradient{0.994} & \gradient{0.965} & \gradient{0.994} & \gradient{0.946} & \invgradient{0.079} & \gradient{0.995} & \gradient{1.000} & \gradient{1.000} \\
777.zstd & \keygradient{0.212}{5.51/7.45} & \gradient{0.693} & \gradient{0.936} & \gradient{0.548} & \gradient{0.989} & \invgradient{0.588} & \gradient{0.660} & \gradient{0.500} & \gradient{0.559} \\
782.lbm & \keygradient{0.000}{2.67/2.68} & \gradient{0.997} & \gradient{1.000} & \gradient{1.000} & \gradient{1.000} & \invgradient{0.002} & \gradient{1.000} & \gradient{1.000} & \gradient{1.000} \\
\midrule
829.abc & \keygradient{0.323}{14.2/12.6} & \gradient{0.771} & \gradient{0.687} & \gradient{0.701} & \gradient{0.297} & \invgradient{0.714} & \textcolor{white}{\gradient{0.083}} & \gradient{0.735} & \gradient{0.703} \\
834.vpr & \keygradient{0.646}{58.0/59.7} & \gradient{0.963} & \gradient{0.991} & \gradient{0.996} & \gradient{0.999} & \invgradient{0.325} & \gradient{0.763} & \gradient{0.990} & \gradient{0.996} \\
835.gem5 & \keygradient{0.843}{131/154} & \gradient{0.840} & \gradient{0.986} & \gradient{0.549} & \gradient{0.964} & \invgradient{0.556} & \gradient{0.509} & \gradient{0.358} & \gradient{0.572} \\
846.minizinc & \keygradient{0.658}{49.0/63.2} & \gradient{0.762} & \gradient{0.983} & \gradient{0.903} & \gradient{0.982} & \invgradient{0.642} & \gradient{0.877} & \gradient{0.767} & \gradient{0.927} \\
853.ns3 & \keygradient{0.869}{118/174} & \gradient{0.673} & \gradient{0.995} & \gradient{0.818} & \gradient{0.999} & \invgradient{0.410} & \gradient{0.749} & \gradient{0.794} & \gradient{0.834} \\
\bottomrule
\end{tabular}
\end{adjustbox}
\end{table}

\AddToHookNext{env/table/end}{\vspace{18pt}}
\begin{table}[t]
\centering
\footnotesize
\setlength{\tabcolsep}{3.0pt}
\setlength{\aboverulesep}{0pt}
\setlength{\belowrulesep}{0pt}
\caption{CPU2017 train-to-reference BBV histogram cardinality and fidelity.}
\label{tab:cpu2017-bbv-summary}
\begin{adjustbox}{max width=\columnwidth}
\begin{tabular}{lccccccccc}
\toprule
Benchmark & KBB T/R & C & A & WC & WA & TVD & Cos & HotC & HotF \\
\midrule
500.perlbench & \keygradient{0.601}{28.9/31.9} & \gradient{0.892} & \gradient{0.985} & \gradient{0.995} & \gradient{1.000} & \invgradient{0.383} & \gradient{0.804} & \gradient{0.997} & \gradient{0.999} \\
502.gcc & \keygradient{0.993}{135/159} & \gradient{0.831} & \gradient{0.974} & \gradient{0.990} & \gradient{1.000} & \invgradient{0.286} & \gradient{0.615} & \gradient{0.981} & \gradient{0.994} \\
503.bwaves & \keygradient{0.145}{4.91/4.93} & \gradient{0.996} & \gradient{0.999} & \gradient{1.000} & \gradient{1.000} & \invgradient{0.071} & \gradient{0.999} & \gradient{1.000} & \gradient{1.000} \\
505.mcf & \keygradient{0.057}{3.39/3.44} & \gradient{0.984} & \gradient{0.999} & \gradient{1.000} & \gradient{1.000} & \invgradient{0.211} & \gradient{0.899} & \gradient{1.000} & \gradient{1.000} \\
507.cactuBSSN & \keygradient{0.636}{36.7/36.7} & \gradient{0.999} & \gradient{1.000} & \gradient{1.000} & \gradient{1.000} & \invgradient{0.033} & \gradient{0.997} & \gradient{1.000} & \gradient{1.000} \\
508.namd & \keygradient{0.252}{7.62/7.63} & \gradient{0.999} & \gradient{1.000} & \gradient{1.000} & \gradient{1.000} & \invgradient{0.010} & \gradient{1.000} & \gradient{1.000} & \gradient{1.000} \\
510.parest & \keygradient{0.616}{31.5/34.0} & \gradient{0.928} & \gradient{1.000} & \gradient{0.999} & \gradient{1.000} & \invgradient{0.087} & \gradient{0.997} & \gradient{1.000} & \gradient{1.000} \\
511.povray & \keygradient{0.380}{12.9/12.9} & \gradient{0.998} & \gradient{1.000} & \gradient{1.000} & \gradient{1.000} & \invgradient{0.004} & \gradient{1.000} & \gradient{1.000} & \gradient{1.000} \\
519.lbm & \keygradient{0.000}{2.68/2.72} & \gradient{0.966} & \gradient{0.982} & \gradient{0.990} & \gradient{0.987} & \invgradient{0.069} & \gradient{0.989} & \gradient{1.000} & \gradient{1.000} \\
520.omnetpp & \keygradient{0.504}{21.0/21.4} & \gradient{0.983} & \gradient{0.999} & \gradient{1.000} & \gradient{1.000} & \invgradient{0.056} & \gradient{0.997} & \gradient{1.000} & \gradient{1.000} \\
521.wrf & \keygradient{0.806}{73.7/73.7} & \gradient{1.000} & \gradient{1.000} & \gradient{1.000} & \gradient{1.000} & \invgradient{0.013} & \gradient{1.000} & \gradient{1.000} & \gradient{1.000} \\
523.xalancbmk & \keygradient{0.580}{23.1/29.2} & \gradient{0.782} & \gradient{0.987} & \gradient{0.749} & \gradient{1.000} & \invgradient{0.703} & \gradient{0.287} & \gradient{0.872} & \gradient{0.727} \\
525.x264 & \keygradient{0.362}{10.5/12.0} & \gradient{0.879} & \gradient{0.999} & \gradient{0.998} & \gradient{1.000} & \invgradient{0.091} & \gradient{0.990} & \gradient{0.996} & \gradient{0.999} \\
526.blender & \keygradient{0.617}{34.2/34.0} & \gradient{0.869} & \gradient{0.866} & \gradient{0.996} & \gradient{0.983} & \invgradient{0.155} & \gradient{0.992} & \gradient{1.000} & \gradient{1.000} \\
527.cam4 & \keygradient{0.673}{42.4/42.8} & \gradient{0.991} & \gradient{1.000} & \gradient{1.000} & \gradient{1.000} & \invgradient{0.306} & \gradient{0.765} & \gradient{1.000} & \gradient{1.000} \\
531.deepsjeng & \keygradient{0.212}{6.46/6.49} & \gradient{0.979} & \gradient{0.984} & \gradient{1.000} & \gradient{1.000} & \invgradient{0.054} & \gradient{0.995} & \gradient{1.000} & \gradient{1.000} \\
538.imagick & \keygradient{0.227}{7.22/6.90} & \gradient{0.922} & \gradient{0.882} & \gradient{0.211} & \textcolor{white}{\gradient{0.013}} & \textcolor{white}{\invgradient{0.991}} & \textcolor{white}{\gradient{0.000}} & \gradient{0.533} & \textcolor{white}{\gradient{0.162}} \\
541.leela & \keygradient{0.240}{6.71/7.28} & \gradient{0.923} & \gradient{1.000} & \gradient{1.000} & \gradient{1.000} & \invgradient{0.067} & \gradient{0.994} & \gradient{1.000} & \gradient{1.000} \\
544.nab & \keygradient{0.167}{5.38/5.40} & \gradient{0.990} & \gradient{0.994} & \gradient{1.000} & \gradient{1.000} & \invgradient{0.048} & \gradient{0.995} & \gradient{1.000} & \gradient{1.000} \\
548.exchange2 & \keygradient{0.248}{7.43/7.51} & \gradient{0.989} & \gradient{1.000} & \gradient{1.000} & \gradient{1.000} & \invgradient{0.118} & \gradient{0.992} & \gradient{1.000} & \gradient{1.000} \\
549.fotonik3d & \keygradient{0.263}{7.94/7.97} & \gradient{0.995} & \gradient{1.000} & \gradient{0.989} & \gradient{1.000} & \invgradient{0.236} & \gradient{0.967} & \gradient{0.964} & \gradient{0.988} \\
554.roms & \keygradient{0.397}{13.8/13.8} & \gradient{1.000} & \gradient{0.999} & \gradient{1.000} & \gradient{1.000} & \invgradient{0.055} & \gradient{0.994} & \gradient{1.000} & \gradient{1.000} \\
557.xz & \keygradient{0.171}{5.44/5.48} & \gradient{0.991} & \gradient{0.998} & \gradient{1.000} & \gradient{1.000} & \invgradient{0.296} & \gradient{0.805} & \gradient{1.000} & \gradient{1.000} \\
\midrule
600.perlbench & \keygradient{0.604}{29.2/32.3} & \gradient{0.893} & \gradient{0.985} & \gradient{0.995} & \gradient{1.000} & \invgradient{0.383} & \gradient{0.804} & \gradient{0.997} & \gradient{0.999} \\
602.gcc & \keygradient{1.000}{136/163} & \gradient{0.815} & \gradient{0.982} & \gradient{0.987} & \gradient{1.000} & \invgradient{0.398} & \gradient{0.218} & \gradient{0.975} & \gradient{0.992} \\
605.mcf & \keygradient{0.080}{3.76/3.78} & \gradient{0.982} & \gradient{0.986} & \gradient{1.000} & \gradient{1.000} & \invgradient{0.155} & \gradient{0.946} & \gradient{1.000} & \gradient{1.000} \\
620.omnetpp & \keygradient{0.507}{21.4/21.7} & \gradient{0.984} & \gradient{0.999} & \gradient{1.000} & \gradient{1.000} & \invgradient{0.056} & \gradient{0.997} & \gradient{1.000} & \gradient{1.000} \\
623.xalancbmk & \keygradient{0.583}{23.5/29.6} & \gradient{0.785} & \gradient{0.988} & \gradient{0.749} & \gradient{1.000} & \invgradient{0.703} & \gradient{0.287} & \gradient{0.873} & \gradient{0.727} \\
625.x264 & \keygradient{0.369}{10.9/12.3} & \gradient{0.884} & \gradient{0.999} & \gradient{0.998} & \gradient{1.000} & \invgradient{0.091} & \gradient{0.990} & \gradient{0.996} & \gradient{0.999} \\
631.deepsjeng & \keygradient{0.226}{6.82/6.88} & \gradient{0.980} & \gradient{0.988} & \gradient{1.000} & \gradient{1.000} & \invgradient{0.058} & \gradient{0.986} & \gradient{1.000} & \gradient{1.000} \\
641.leela & \keygradient{0.252}{7.08/7.64} & \gradient{0.927} & \gradient{1.000} & \gradient{1.000} & \gradient{1.000} & \invgradient{0.067} & \gradient{0.994} & \gradient{1.000} & \gradient{1.000} \\
648.exchange2 & \keygradient{0.259}{7.77/7.85} & \gradient{0.989} & \gradient{0.999} & \gradient{1.000} & \gradient{1.000} & \invgradient{0.118} & \gradient{0.992} & \gradient{1.000} & \gradient{1.000} \\
657.xz & \keygradient{0.195}{6.08/6.06} & \gradient{0.992} & \gradient{0.989} & \gradient{1.000} & \gradient{1.000} & \invgradient{0.263} & \gradient{0.839} & \gradient{1.000} & \gradient{1.000} \\
\bottomrule
\end{tabular}
\end{adjustbox}
\end{table}

The PGO transfer failures observed in \autoref{sec:pgo-runtime-results} raise a fundamental question. Which SPEC training inputs faithfully represent their reference counterparts? Across both suites, the dominant pattern is that training inputs frequently reach the majority of static basic blocks present in reference runs, but fail to execute them with matching dynamic hotness distributions.

We evaluate these workloads according to the metric hierarchy established in \autoref{sec:metric-hierarchy}. \autoref{tab:cpu2026-bbv-summary} and \autoref{tab:cpu2017-bbv-summary} present this distinction at the BBV level. While unweighted coverage (\(C\)) and accuracy (\(A\)) measure static basic-block presence, weighted coverage (\(\mathrm{WC}\)) and hot-block frequency coverage (\(\mathrm{HotF}\)) provide the primary risk signals by measuring dynamic reference execution mass. Then, \(\mathrm{TVD}\) and cosine similarity (\(\mathrm{Cos}\)) act as the necessary companion to coverage, quantifying relative frequency shifts on shared code. Weighted and distributional metrics provide the decisive signals for compiler optimization, because transformations such as inlining, block placement, and loop unrolling depend on execution frequencies rather than mere static reachability.

\begin{table*}[t]
\centering
\footnotesize
\setlength{\tabcolsep}{1.55pt}
\setlength{\aboverulesep}{0pt}
\setlength{\belowrulesep}{0pt}
\caption{CPU2026 train-to-reference control-flow profile cardinality and fidelity. The data compares train to refrate/refspeed benchmarks. Key counts are shown as Train/Reference static profile keys in thousands for branch-target, branch-history, callgraph, and CFG-edge profiles. Key-count cells are shaded by the reference key count within each profile family using a log scale, so darker cells indicate larger static profile cardinality. C and A report key coverage and accuracy. E reports reference dynamic event coverage by train-observed keys. The final column in each group reports reference-event-weighted error for the profile quantity used in the paper methodology: branch-target entropy (Ent), branch-history entropy reduction (ER-En), callgraph target entropy (Tgt-En), and CFG-edge successor entropy (Succ-En). Coverage, accuracy, and event-coverage cells use a forward gradient where lower is worse; error cells use an inverted gradient where higher is worse.}
\label{tab:cpu2026-reference-profile-summary}
\resizebox{\textwidth}{!}{%
\begin{tabular}{lccccc ccccc ccccc ccccc}
\toprule
& \multicolumn{5}{c}{Branch-target} & \multicolumn{5}{c}{Branch-history} & \multicolumn{5}{c}{Callgraph} & \multicolumn{5}{c}{CFG-edge} \\
\cmidrule(lr){2-6}\cmidrule(lr){7-11}\cmidrule(lr){12-16}\cmidrule(lr){17-21}
Benchmark & KTgt T/R & C & A & E & Ent & KKeys T/R & C & A & E & ER-En & KKeys T/R & C & A & E & Tgt-En & KKeys T/R & C & A & E & Succ-En \\
\midrule
706.stockfish & \keygradient{0.214}{4.23/4.30} & \gradient{0.981} & \gradient{0.997} & \gradient{1.000} & \invgradient{0.051} & \keygradient{0.244}{21.3/22.5} & \gradient{0.943} & \gradient{0.993} & \gradient{1.000} & \invgradient{0.005} & \keygradient{0.201}{4.39/4.46} & \gradient{0.983} & \gradient{0.999} & \gradient{1.000} & \invgradient{0.000} & \keygradient{0.199}{19.7/20.2} & \gradient{0.975} & \gradient{0.997} & \gradient{1.000} & \invgradient{0.022} \\
707.ntest & \keygradient{0.218}{4.39/4.39} & \gradient{0.997} & \gradient{0.997} & \gradient{1.000} & \invgradient{0.078} & \keygradient{0.150}{15.2/15.2} & \gradient{0.992} & \gradient{0.992} & \gradient{1.000} & \invgradient{0.014} & \keygradient{0.200}{4.46/4.44} & \gradient{0.998} & \gradient{0.995} & \gradient{1.000} & \invgradient{0.000} & \keygradient{0.171}{18.1/18.0} & \gradient{0.998} & \gradient{0.995} & \gradient{1.000} & \invgradient{0.032} \\
708.sqlite & \keygradient{0.277}{5.57/5.66} & \gradient{0.982} & \gradient{0.998} & \gradient{0.961} & \invgradient{0.171} & \keygradient{0.306}{28.4/29.1} & \gradient{0.970} & \gradient{0.994} & \gradient{0.870} & \invgradient{0.029} & \keygradient{0.286}{6.19/6.32} & \gradient{0.978} & \gradient{0.998} & \gradient{0.913} & \invgradient{0.007} & \keygradient{0.286}{28.0/28.6} & \gradient{0.980} & \gradient{0.998} & \gradient{0.887} & \invgradient{0.078} \\
709.cactus & \keygradient{0.498}{14.8/14.8} & \gradient{1.000} & \gradient{0.999} & \gradient{1.000} & \invgradient{0.003} & \keygradient{0.228}{21.1/21.0} & \gradient{0.998} & \gradient{0.996} & \gradient{1.000} & \invgradient{0.003} & \keygradient{0.492}{14.7/14.7} & \gradient{1.000} & \gradient{0.999} & \gradient{1.000} & \invgradient{0.000} & \keygradient{0.402}{45.5/45.5} & \gradient{1.000} & \gradient{0.999} & \gradient{1.000} & \invgradient{0.002} \\
710.omnetpp & \keygradient{0.590}{20.9/22.0} & \gradient{0.941} & \gradient{0.987} & \gradient{0.948} & \invgradient{0.186} & \keygradient{0.367}{36.0/37.6} & \gradient{0.939} & \gradient{0.981} & \gradient{0.975} & \invgradient{0.023} & \keygradient{0.560}{18.8/19.5} & \gradient{0.954} & \gradient{0.987} & \gradient{0.958} & \invgradient{0.013} & \keygradient{0.479}{60.0/62.0} & \gradient{0.952} & \gradient{0.985} & \gradient{0.970} & \invgradient{0.075} \\
714.cpython & \keygradient{0.560}{19.2/19.3} & \gradient{0.995} & \gradient{0.998} & \gradient{0.986} & \invgradient{0.374} & \keygradient{0.502}{65.6/66.1} & \gradient{0.989} & \gradient{0.996} & \gradient{0.990} & \invgradient{0.041} & \keygradient{0.548}{18.5/18.5} & \gradient{0.996} & \gradient{0.999} & \gradient{0.990} & \invgradient{0.038} & \keygradient{0.525}{74.4/74.7} & \gradient{0.995} & \gradient{0.998} & \gradient{0.991} & \invgradient{0.125} \\
721.gcc & \keygradient{1.000}{102/130} & \gradient{0.722} & \gradient{0.917} & \gradient{0.996} & \invgradient{0.469} & \keygradient{1.000}{434/529} & \gradient{0.765} & \gradient{0.934} & \gradient{0.997} & \invgradient{0.030} & \keygradient{1.000}{97.0/119} & \gradient{0.762} & \gradient{0.933} & \gradient{0.997} & \invgradient{0.006} & \keygradient{1.000}{417/504} & \gradient{0.774} & \gradient{0.937} & \gradient{0.998} & \invgradient{0.114} \\
722.palm & \keygradient{0.289}{5.96/5.96} & \gradient{0.999} & \gradient{0.999} & \gradient{1.000} & \invgradient{0.021} & \keygradient{0.213}{19.7/19.7} & \gradient{0.984} & \gradient{0.986} & \gradient{0.981} & \invgradient{0.006} & \keygradient{0.295}{6.54/6.55} & \gradient{0.997} & \gradient{0.998} & \gradient{0.994} & \invgradient{0.000} & \keygradient{0.267}{26.5/26.5} & \gradient{0.992} & \gradient{0.995} & \gradient{0.984} & \invgradient{0.025} \\
723.llvm & \keygradient{0.868}{66.6/73.5} & \gradient{0.848} & \gradient{0.936} & \gradient{0.993} & \invgradient{0.142} & \keygradient{0.885}{279/328} & \gradient{0.804} & \gradient{0.944} & \gradient{0.992} & \invgradient{0.016} & \keygradient{0.906}{73.4/80.8} & \gradient{0.858} & \gradient{0.945} & \gradient{0.993} & \invgradient{0.001} & \keygradient{0.894}{294/329} & \gradient{0.844} & \gradient{0.948} & \gradient{0.992} & \invgradient{0.052} \\
727.cppcheck & \keygradient{0.669}{29.6/31.0} & \gradient{0.839} & \gradient{0.881} & \gradient{0.822} & \invgradient{0.595} & \keygradient{0.614}{100/105} & \gradient{0.805} & \gradient{0.845} & \gradient{0.939} & \invgradient{0.058} & \keygradient{0.676}{30.1/31.4} & \gradient{0.852} & \gradient{0.890} & \gradient{0.855} & \invgradient{0.001} & \keygradient{0.658}{122/128} & \gradient{0.838} & \gradient{0.880} & \gradient{0.919} & \invgradient{0.177} \\
729.abc & \keygradient{0.461}{6.36/12.6} & \gradient{0.482} & \gradient{0.954} & \gradient{0.735} & \invgradient{0.189} & \keygradient{0.512}{22.9/68.9} & \gradient{0.308} & \gradient{0.925} & \gradient{0.382} & \invgradient{0.104} & \keygradient{0.484}{6.91/14.3} & \gradient{0.460} & \gradient{0.949} & \gradient{0.673} & \invgradient{0.007} & \keygradient{0.480}{27.4/62.4} & \gradient{0.413} & \gradient{0.940} & \gradient{0.488} & \invgradient{0.187} \\
731.astcenc & \keygradient{0.142}{3.09/3.15} & \gradient{0.979} & \gradient{0.998} & \gradient{1.000} & \invgradient{0.055} & \keygradient{0.220}{19.2/20.3} & \gradient{0.936} & \gradient{0.993} & \gradient{0.999} & \invgradient{0.041} & \keygradient{0.161}{3.70/3.78} & \gradient{0.974} & \gradient{0.996} & \gradient{0.999} & \invgradient{0.000} & \keygradient{0.176}{17.6/18.4} & \gradient{0.953} & \gradient{0.996} & \gradient{0.996} & \invgradient{0.059} \\
734.vpr & \keygradient{0.606}{23.7/23.6} & \gradient{0.977} & \gradient{0.971} & \gradient{0.998} & \invgradient{0.068} & \keygradient{0.530}{74.9/74.3} & \gradient{0.946} & \gradient{0.939} & \gradient{0.998} & \invgradient{0.007} & \keygradient{0.611}{24.4/24.1} & \gradient{0.985} & \gradient{0.970} & \gradient{0.998} & \invgradient{0.000} & \keygradient{0.569}{90.9/89.2} & \gradient{0.979} & \gradient{0.961} & \gradient{0.998} & \invgradient{0.024} \\
735.gem5 & \keygradient{0.897}{65.8/83.4} & \gradient{0.790} & \gradient{1.000} & \gradient{0.567} & \invgradient{0.307} & \keygradient{0.688}{110/144} & \gradient{0.766} & \gradient{0.999} & \gradient{0.521} & \invgradient{0.040} & \keygradient{0.903}{63.1/79.7} & \gradient{0.791} & \gradient{1.000} & \gradient{0.510} & \invgradient{0.020} & \keygradient{0.831}{203/256} & \gradient{0.792} & \gradient{1.000} & \gradient{0.538} & \invgradient{0.116} \\
736.ocio & \keygradient{0.428}{10.8/10.9} & \gradient{0.968} & \gradient{0.980} & \gradient{0.657} & \invgradient{0.144} & \keygradient{0.268}{24.4/24.8} & \gradient{0.964} & \gradient{0.977} & \gradient{0.849} & \invgradient{0.098} & \keygradient{0.419}{10.8/10.9} & \gradient{0.970} & \gradient{0.982} & \gradient{0.678} & \invgradient{0.000} & \keygradient{0.359}{37.9/38.4} & \gradient{0.969} & \gradient{0.982} & \gradient{0.841} & \invgradient{0.153} \\
737.gmsh & \keygradient{0.541}{14.3/17.8} & \gradient{0.720} & \gradient{0.894} & \gradient{0.848} & \invgradient{0.228} & \keygradient{0.483}{43.5/61.1} & \gradient{0.555} & \gradient{0.779} & \gradient{0.809} & \invgradient{0.022} & \keygradient{0.552}{14.8/18.8} & \gradient{0.681} & \gradient{0.864} & \gradient{0.794} & \invgradient{0.012} & \keygradient{0.505}{53.8/69.0} & \gradient{0.658} & \gradient{0.842} & \gradient{0.816} & \invgradient{0.080} \\
748.flightdm & \keygradient{0.488}{13.9/14.1} & \gradient{0.934} & \gradient{0.947} & \gradient{0.985} & \invgradient{0.134} & \keygradient{0.301}{28.9/28.5} & \gradient{0.940} & \gradient{0.928} & \gradient{0.987} & \invgradient{0.018} & \keygradient{0.464}{12.9/13.1} & \gradient{0.936} & \gradient{0.952} & \gradient{0.987} & \invgradient{0.026} & \keygradient{0.402}{45.2/45.6} & \gradient{0.940} & \gradient{0.949} & \gradient{0.992} & \invgradient{0.057} \\
749.fotonik3d & \keygradient{0.161}{3.42/3.43} & \gradient{0.985} & \gradient{0.988} & \gradient{0.964} & \invgradient{0.030} & \keygradient{0.129}{13.7/13.9} & \gradient{0.977} & \gradient{0.986} & \gradient{0.918} & \invgradient{0.057} & \keygradient{0.153}{3.65/3.66} & \gradient{0.996} & \gradient{0.998} & \gradient{1.000} & \invgradient{0.000} & \keygradient{0.148}{16.4/16.4} & \gradient{0.992} & \gradient{0.995} & \gradient{0.974} & \invgradient{0.042} \\
750.sealcrypto & \keygradient{0.212}{4.23/4.27} & \gradient{0.989} & \gradient{0.997} & \gradient{1.000} & \invgradient{0.000} & \keygradient{0.157}{15.6/15.6} & \gradient{0.990} & \gradient{0.992} & \gradient{1.000} & \invgradient{0.000} & \keygradient{0.188}{4.21/4.22} & \gradient{0.993} & \gradient{0.996} & \gradient{1.000} & \invgradient{0.000} & \keygradient{0.187}{19.2/19.2} & \gradient{0.993} & \gradient{0.996} & \gradient{1.000} & \invgradient{0.000} \\
753.ns3 & \keygradient{0.909}{64.3/87.7} & \gradient{0.733} & \gradient{0.999} & \gradient{0.805} & \invgradient{0.274} & \keygradient{0.643}{73.1/119} & \gradient{0.613} & \gradient{0.998} & \gradient{0.773} & \invgradient{0.026} & \keygradient{0.928}{65.2/88.5} & \gradient{0.736} & \gradient{0.999} & \gradient{0.760} & \invgradient{0.012} & \keygradient{0.836}{186/261} & \gradient{0.712} & \gradient{0.999} & \gradient{0.791} & \invgradient{0.100} \\
765.roms & \keygradient{0.308}{6.49/6.49} & \gradient{1.000} & \gradient{1.000} & \gradient{1.000} & \invgradient{0.001} & \keygradient{0.261}{24.1/24.1} & \gradient{0.998} & \gradient{0.998} & \gradient{1.000} & \invgradient{0.003} & \keygradient{0.327}{7.49/7.48} & \gradient{1.000} & \gradient{1.000} & \gradient{1.000} & \invgradient{0.000} & \keygradient{0.307}{31.1/31.1} & \gradient{0.999} & \gradient{1.000} & \gradient{1.000} & \invgradient{0.024} \\
766.femflow & \keygradient{0.488}{13.9/14.1} & \gradient{0.983} & \gradient{1.000} & \gradient{1.000} & \invgradient{0.033} & \keygradient{0.415}{44.4/46.0} & \gradient{0.964} & \gradient{0.998} & \gradient{1.000} & \invgradient{0.001} & \keygradient{0.505}{15.3/15.5} & \gradient{0.983} & \gradient{1.000} & \gradient{1.000} & \invgradient{0.000} & \keygradient{0.463}{57.1/58.2} & \gradient{0.981} & \gradient{1.000} & \gradient{1.000} & \invgradient{0.009} \\
767.nest & \keygradient{0.535}{16.1/17.3} & \gradient{0.909} & \gradient{0.982} & \gradient{0.611} & \invgradient{0.413} & \keygradient{0.367}{33.1/37.5} & \gradient{0.859} & \gradient{0.973} & \gradient{0.593} & \invgradient{0.055} & \keygradient{0.534}{16.2/17.5} & \gradient{0.910} & \gradient{0.984} & \gradient{0.520} & \invgradient{0.138} & \keygradient{0.466}{54.1/59.1} & \gradient{0.900} & \gradient{0.982} & \gradient{0.650} & \invgradient{0.185} \\
772.marian & \keygradient{0.546}{18.3/18.1} & \gradient{0.995} & \gradient{0.988} & \gradient{1.000} & \invgradient{0.102} & \keygradient{0.382}{40.3/39.9} & \gradient{0.986} & \gradient{0.976} & \gradient{0.957} & \invgradient{0.003} & \keygradient{0.543}{18.3/18.1} & \gradient{0.997} & \gradient{0.990} & \gradient{1.000} & \invgradient{0.000} & \keygradient{0.476}{61.9/61.3} & \gradient{0.995} & \gradient{0.986} & \gradient{0.967} & \invgradient{0.018} \\
777.zstd & \keygradient{0.047}{1.91/2.09} & \gradient{0.886} & \gradient{0.971} & \gradient{0.307} & \invgradient{0.507} & \keygradient{0.168}{11.3/16.4} & \gradient{0.665} & \gradient{0.968} & \gradient{0.511} & \invgradient{0.029} & \keygradient{0.092}{2.38/2.84} & \gradient{0.816} & \gradient{0.976} & \gradient{0.434} & \invgradient{0.000} & \keygradient{0.115}{11.5/14.4} & \gradient{0.781} & \gradient{0.976} & \gradient{0.502} & \invgradient{0.127} \\
782.lbm & \keygradient{0.000}{1.70/1.70} & \gradient{0.994} & \gradient{0.996} & \gradient{1.000} & \invgradient{0.000} & \keygradient{0.000}{8.07/8.10} & \gradient{0.989} & \gradient{0.992} & \gradient{1.000} & \invgradient{0.000} & \keygradient{0.000}{1.95/1.95} & \gradient{0.998} & \gradient{0.999} & \gradient{1.000} & \invgradient{0.000} & \keygradient{0.000}{9.05/9.05} & \gradient{0.996} & \gradient{0.996} & \gradient{1.000} & \invgradient{0.000} \\
\midrule
829.abc & \keygradient{0.265}{6.36/5.37} & \gradient{0.886} & \gradient{0.749} & \gradient{0.880} & \invgradient{0.091} & \keygradient{0.225}{22.9/20.8} & \gradient{0.763} & \gradient{0.691} & \gradient{0.699} & \invgradient{0.019} & \keygradient{0.268}{6.90/5.86} & \gradient{0.855} & \gradient{0.726} & \gradient{0.846} & \invgradient{0.007} & \keygradient{0.238}{27.4/23.6} & \gradient{0.834} & \gradient{0.718} & \gradient{0.733} & \invgradient{0.044} \\
834.vpr & \keygradient{0.611}{23.7/24.0} & \gradient{0.978} & \gradient{0.991} & \gradient{0.995} & \invgradient{0.057} & \keygradient{0.539}{74.9/77.1} & \gradient{0.951} & \gradient{0.979} & \gradient{0.996} & \invgradient{0.008} & \keygradient{0.617}{24.4/24.6} & \gradient{0.985} & \gradient{0.993} & \gradient{0.995} & \invgradient{0.000} & \keygradient{0.576}{90.9/91.8} & \gradient{0.980} & \gradient{0.990} & \gradient{0.996} & \invgradient{0.025} \\
835.gem5 & \keygradient{0.872}{65.8/74.6} & \gradient{0.871} & \gradient{0.986} & \gradient{0.610} & \invgradient{0.225} & \keygradient{0.665}{110/131} & \gradient{0.828} & \gradient{0.980} & \gradient{0.543} & \invgradient{0.029} & \keygradient{0.877}{63.1/71.7} & \gradient{0.869} & \gradient{0.987} & \gradient{0.500} & \invgradient{0.007} & \keygradient{0.807}{203/232} & \gradient{0.862} & \gradient{0.986} & \gradient{0.548} & \invgradient{0.126} \\
846.minizinc & \keygradient{0.640}{21.9/27.4} & \gradient{0.782} & \gradient{0.980} & \gradient{0.814} & \invgradient{0.551} & \keygradient{0.528}{57.4/73.7} & \gradient{0.751} & \gradient{0.965} & \gradient{0.855} & \invgradient{0.079} & \keygradient{0.651}{22.6/28.3} & \gradient{0.786} & \gradient{0.985} & \gradient{0.844} & \invgradient{0.140} & \keygradient{0.599}{79.9/101} & \gradient{0.779} & \gradient{0.981} & \gradient{0.861} & \invgradient{0.175} \\
853.ns3 & \keygradient{0.921}{64.3/92.5} & \gradient{0.692} & \gradient{0.995} & \gradient{0.823} & \invgradient{0.287} & \keygradient{0.666}{73.1/131} & \gradient{0.555} & \gradient{0.995} & \gradient{0.763} & \invgradient{0.030} & \keygradient{0.941}{65.2/93.4} & \gradient{0.696} & \gradient{0.996} & \gradient{0.775} & \invgradient{0.016} & \keygradient{0.851}{186/277} & \gradient{0.667} & \gradient{0.996} & \gradient{0.784} & \invgradient{0.113} \\
\bottomrule
\end{tabular}
}
\end{table*}

\begin{table*}[t]
\centering
\footnotesize
\setlength{\tabcolsep}{1.55pt}
\setlength{\aboverulesep}{0pt}
\setlength{\belowrulesep}{0pt}
\caption{CPU2017 train-to-reference control-flow profile cardinality and fidelity. Refrate and Refspeed data is laid out in the same manner as in \autoref{tab:cpu2026-reference-profile-summary}.}
\label{tab:cpu2017-reference-profile-summary}
\resizebox{\textwidth}{!}{%
\begin{tabular}{lccccc ccccc ccccc ccccc}
\toprule
& \multicolumn{5}{c}{Branch-target} & \multicolumn{5}{c}{Branch-history} & \multicolumn{5}{c}{Callgraph} & \multicolumn{5}{c}{CFG-edge} \\
\cmidrule(lr){2-6}\cmidrule(lr){7-11}\cmidrule(lr){12-16}\cmidrule(lr){17-21}
Benchmark & KTgt T/R & C & A & E & Ent & KKeys T/R & C & A & E & ER-En & KKeys T/R & C & A & E & Tgt-En & KKeys T/R & C & A & E & Succ-En \\
\midrule
500.perlbench & \keygradient{0.486}{8.84/9.43} & \gradient{0.920} & \gradient{0.980} & \gradient{0.995} & \invgradient{0.367} & \keygradient{0.509}{43.2/48.3} & \gradient{0.876} & \gradient{0.979} & \gradient{0.991} & \invgradient{0.026} & \keygradient{0.519}{10.3/11.1} & \gradient{0.910} & \gradient{0.984} & \gradient{0.994} & \invgradient{0.004} & \keygradient{0.517}{45.6/49.9} & \gradient{0.898} & \gradient{0.983} & \gradient{0.994} & \invgradient{0.104} \\
502.gcc & \keygradient{0.989}{45.4/55.1} & \gradient{0.793} & \gradient{0.963} & \gradient{0.981} & \invgradient{0.342} & \keygradient{0.988}{219/262} & \gradient{0.802} & \gradient{0.958} & \gradient{0.990} & \invgradient{0.043} & \keygradient{0.991}{45.6/54.7} & \gradient{0.812} & \gradient{0.972} & \gradient{0.985} & \invgradient{0.011} & \keygradient{0.990}{203/240} & \gradient{0.816} & \gradient{0.968} & \gradient{0.989} & \invgradient{0.118} \\
503.bwaves & \keygradient{0.108}{2.50/2.50} & \gradient{0.996} & \gradient{0.996} & \gradient{1.000} & \invgradient{0.000} & \keygradient{0.077}{10.5/10.5} & \gradient{0.992} & \gradient{0.995} & \gradient{1.000} & \invgradient{0.005} & \keygradient{0.093}{2.65/2.65} & \gradient{0.998} & \gradient{0.999} & \gradient{1.000} & \invgradient{0.000} & \keygradient{0.089}{12.1/12.1} & \gradient{0.996} & \gradient{0.997} & \gradient{1.000} & \invgradient{0.006} \\
505.mcf & \keygradient{0.046}{2.00/2.01} & \gradient{0.994} & \gradient{0.999} & \gradient{1.000} & \invgradient{0.127} & \keygradient{0.044}{9.31/9.35} & \gradient{0.989} & \gradient{0.994} & \gradient{1.000} & \invgradient{0.017} & \keygradient{0.031}{2.14/2.15} & \gradient{0.997} & \gradient{1.000} & \gradient{1.000} & \invgradient{0.098} & \keygradient{0.034}{10.0/10.0} & \gradient{0.994} & \gradient{0.998} & \gradient{1.000} & \invgradient{0.062} \\
507.cactuBSSN & \keygradient{0.707}{20.5/20.5} & \gradient{1.000} & \gradient{1.000} & \gradient{1.000} & \invgradient{0.038} & \keygradient{0.318}{24.5/24.6} & \gradient{0.997} & \gradient{0.999} & \gradient{1.000} & \invgradient{0.017} & \keygradient{0.741}{23.5/23.5} & \gradient{1.000} & \gradient{1.000} & \gradient{1.000} & \invgradient{0.000} & \keygradient{0.589}{63.4/63.4} & \gradient{0.999} & \gradient{1.000} & \gradient{1.000} & \invgradient{0.008} \\
508.namd & \keygradient{0.141}{2.81/2.81} & \gradient{0.997} & \gradient{0.998} & \gradient{1.000} & \invgradient{0.012} & \keygradient{0.200}{16.2/16.2} & \gradient{0.996} & \gradient{0.998} & \gradient{1.000} & \invgradient{0.000} & \keygradient{0.164}{3.37/3.37} & \gradient{0.999} & \gradient{1.000} & \gradient{1.000} & \invgradient{0.000} & \keygradient{0.165}{15.5/15.5} & \gradient{0.998} & \gradient{0.999} & \gradient{1.000} & \invgradient{0.000} \\
510.parest & \keygradient{0.614}{13.9/14.8} & \gradient{0.942} & \gradient{0.999} & \gradient{0.998} & \invgradient{0.404} & \keygradient{0.462}{36.6/40.9} & \gradient{0.891} & \gradient{0.996} & \gradient{0.999} & \invgradient{0.001} & \keygradient{0.600}{13.8/14.7} & \gradient{0.940} & \gradient{1.000} & \gradient{0.997} & \invgradient{0.000} & \keygradient{0.535}{49.6/53.1} & \gradient{0.934} & \gradient{0.999} & \gradient{0.999} & \invgradient{0.017} \\
511.povray & \keygradient{0.350}{5.84/5.84} & \gradient{0.999} & \gradient{0.999} & \gradient{1.000} & \invgradient{0.001} & \keygradient{0.247}{19.0/19.1} & \gradient{0.994} & \gradient{0.998} & \gradient{1.000} & \invgradient{0.000} & \keygradient{0.342}{6.14/6.14} & \gradient{0.999} & \gradient{0.999} & \gradient{1.000} & \invgradient{0.000} & \keygradient{0.297}{24.1/24.1} & \gradient{0.998} & \gradient{0.999} & \gradient{1.000} & \invgradient{0.001} \\
519.lbm & \keygradient{0.000}{1.70/1.71} & \gradient{0.991} & \gradient{0.995} & \gradient{0.999} & \invgradient{0.000} & \keygradient{0.000}{7.93/8.01} & \gradient{0.980} & \gradient{0.990} & \gradient{0.985} & \invgradient{0.168} & \keygradient{0.000}{1.93/1.94} & \gradient{0.990} & \gradient{0.994} & \gradient{0.515} & \invgradient{0.000} & \keygradient{0.000}{8.94/8.98} & \gradient{0.988} & \gradient{0.993} & \gradient{0.992} & \invgradient{0.085} \\
520.omnetpp & \keygradient{0.576}{12.9/12.9} & \gradient{1.000} & \gradient{1.000} & \gradient{1.000} & \invgradient{0.066} & \keygradient{0.336}{26.2/26.2} & \gradient{0.997} & \gradient{0.996} & \gradient{1.000} & \invgradient{0.005} & \keygradient{0.530}{11.5/11.5} & \gradient{1.000} & \gradient{1.000} & \gradient{1.000} & \invgradient{0.000} & \keygradient{0.440}{38.6/38.6} & \gradient{0.999} & \gradient{0.999} & \gradient{1.000} & \invgradient{0.024} \\
521.wrf & \keygradient{0.764}{25.0/25.0} & \gradient{0.999} & \gradient{1.000} & \gradient{1.000} & \invgradient{0.038} & \keygradient{0.592}{64.4/64.6} & \gradient{0.996} & \gradient{1.000} & \gradient{1.000} & \invgradient{0.004} & \keygradient{0.778}{26.7/26.7} & \gradient{0.999} & \gradient{1.000} & \gradient{1.000} & \invgradient{0.000} & \keygradient{0.734}{103/103} & \gradient{0.999} & \gradient{1.000} & \gradient{1.000} & \invgradient{0.010} \\
523.xalancbmk & \keygradient{0.646}{13.8/16.5} & \gradient{0.829} & \gradient{0.989} & \gradient{0.823} & \invgradient{0.066} & \keygradient{0.399}{26.3/32.7} & \gradient{0.780} & \gradient{0.971} & \gradient{0.656} & \invgradient{0.044} & \keygradient{0.592}{12.1/14.3} & \gradient{0.837} & \gradient{0.991} & \gradient{0.807} & \invgradient{0.005} & \keygradient{0.506}{40.3/48.2} & \gradient{0.824} & \gradient{0.986} & \gradient{0.730} & \invgradient{0.158} \\
525.x264 & \keygradient{0.292}{4.34/4.76} & \gradient{0.911} & \gradient{0.999} & \gradient{0.995} & \invgradient{0.049} & \keygradient{0.319}{22.1/24.7} & \gradient{0.893} & \gradient{0.997} & \gradient{0.996} & \invgradient{0.007} & \keygradient{0.283}{4.57/5.04} & \gradient{0.907} & \gradient{1.000} & \gradient{0.995} & \invgradient{0.004} & \keygradient{0.276}{20.4/22.5} & \gradient{0.906} & \gradient{0.999} & \gradient{0.996} & \invgradient{0.022} \\
526.blender & \keygradient{0.702}{19.8/20.1} & \gradient{0.915} & \gradient{0.930} & \gradient{0.978} & \invgradient{0.203} & \keygradient{0.445}{39.0/38.5} & \gradient{0.825} & \gradient{0.814} & \gradient{0.998} & \invgradient{0.025} & \keygradient{0.697}{20.2/20.3} & \gradient{0.920} & \gradient{0.927} & \gradient{0.987} & \invgradient{0.003} & \keygradient{0.571}{59.6/59.8} & \gradient{0.892} & \gradient{0.895} & \gradient{0.997} & \invgradient{0.082} \\
527.cam4 & \keygradient{0.653}{16.8/16.9} & \gradient{0.992} & \gradient{1.000} & \gradient{1.000} & \invgradient{0.118} & \keygradient{0.510}{47.8/48.4} & \gradient{0.988} & \gradient{0.999} & \gradient{1.000} & \invgradient{0.004} & \keygradient{0.676}{18.8/18.9} & \gradient{0.992} & \gradient{1.000} & \gradient{1.000} & \invgradient{0.000} & \keygradient{0.605}{66.4/67.0} & \gradient{0.992} & \gradient{1.000} & \gradient{1.000} & \invgradient{0.018} \\
531.deepsjeng & \keygradient{0.143}{2.81/2.83} & \gradient{0.987} & \gradient{0.992} & \gradient{1.000} & \invgradient{0.039} & \keygradient{0.196}{15.8/16.0} & \gradient{0.974} & \gradient{0.987} & \gradient{0.999} & \invgradient{0.010} & \keygradient{0.156}{3.27/3.28} & \gradient{0.984} & \gradient{0.988} & \gradient{1.000} & \invgradient{0.000} & \keygradient{0.147}{14.6/14.6} & \gradient{0.984} & \gradient{0.988} & \gradient{1.000} & \invgradient{0.032} \\
538.imagick & \keygradient{0.200}{3.47/3.45} & \gradient{0.932} & \gradient{0.927} & \textcolor{white}{\gradient{0.030}} & \invgradient{0.053} & \keygradient{0.123}{12.5/12.4} & \gradient{0.925} & \gradient{0.918} & \gradient{0.336} & \invgradient{0.003} & \keygradient{0.197}{3.81/3.77} & \gradient{0.943} & \gradient{0.933} & \gradient{0.286} & \invgradient{0.000} & \keygradient{0.162}{15.6/15.4} & \gradient{0.939} & \gradient{0.924} & \gradient{0.335} & \invgradient{0.009} \\
541.leela & \keygradient{0.234}{3.68/3.89} & \gradient{0.942} & \gradient{0.996} & \gradient{1.000} & \invgradient{0.039} & \keygradient{0.185}{14.3/15.4} & \gradient{0.923} & \gradient{0.995} & \gradient{0.999} & \invgradient{0.007} & \keygradient{0.201}{3.63/3.82} & \gradient{0.951} & \gradient{1.000} & \gradient{1.000} & \invgradient{0.000} & \keygradient{0.182}{15.7/16.4} & \gradient{0.955} & \gradient{0.999} & \gradient{1.000} & \invgradient{0.025} \\
544.nab & \keygradient{0.097}{2.41/2.40} & \gradient{0.998} & \gradient{0.992} & \gradient{1.000} & \invgradient{0.067} & \keygradient{0.099}{11.4/11.3} & \gradient{0.986} & \gradient{0.981} & \gradient{0.994} & \invgradient{0.012} & \keygradient{0.103}{2.74/2.74} & \gradient{0.996} & \gradient{0.996} & \gradient{1.000} & \invgradient{0.000} & \keygradient{0.097}{12.4/12.4} & \gradient{0.994} & \gradient{0.993} & \gradient{1.000} & \invgradient{0.032} \\
548.exchange2 & \keygradient{0.075}{2.22/2.23} & \gradient{0.996} & \gradient{0.999} & \gradient{1.000} & \invgradient{0.000} & \keygradient{0.276}{20.6/21.2} & \gradient{0.970} & \gradient{0.999} & \gradient{1.000} & \invgradient{0.011} & \keygradient{0.106}{2.76/2.77} & \gradient{0.996} & \gradient{1.000} & \gradient{1.000} & \invgradient{0.000} & \keygradient{0.157}{15.1/15.1} & \gradient{0.996} & \gradient{0.999} & \gradient{1.000} & \invgradient{0.053} \\
549.fotonik3d & \keygradient{0.197}{3.41/3.42} & \gradient{0.991} & \gradient{0.993} & \gradient{0.999} & \invgradient{0.007} & \keygradient{0.155}{13.7/13.8} & \gradient{0.981} & \gradient{0.989} & \gradient{0.947} & \invgradient{0.016} & \keygradient{0.188}{3.64/3.65} & \gradient{0.997} & \gradient{1.000} & \gradient{1.000} & \invgradient{0.001} & \keygradient{0.182}{16.3/16.4} & \gradient{0.994} & \gradient{0.998} & \gradient{0.991} & \invgradient{0.014} \\
554.roms & \keygradient{0.307}{5.03/5.03} & \gradient{0.999} & \gradient{0.999} & \gradient{1.000} & \invgradient{0.014} & \keygradient{0.254}{19.6/19.6} & \gradient{0.998} & \gradient{0.998} & \gradient{1.000} & \invgradient{0.007} & \keygradient{0.304}{5.40/5.40} & \gradient{0.999} & \gradient{0.999} & \gradient{1.000} & \invgradient{0.000} & \keygradient{0.291}{23.6/23.6} & \gradient{0.999} & \gradient{0.999} & \gradient{1.000} & \invgradient{0.044} \\
557.xz & \keygradient{0.045}{1.97/2.00} & \gradient{0.979} & \gradient{0.997} & \gradient{0.995} & \invgradient{0.082} & \keygradient{0.121}{12.2/12.3} & \gradient{0.981} & \gradient{0.991} & \gradient{1.000} & \invgradient{0.035} & \keygradient{0.084}{2.56/2.57} & \gradient{0.993} & \gradient{0.999} & \gradient{1.000} & \invgradient{0.000} & \keygradient{0.083}{11.7/11.8} & \gradient{0.989} & \gradient{0.998} & \gradient{1.000} & \invgradient{0.095} \\
\midrule
600.perlbench & \keygradient{0.490}{8.98/9.57} & \gradient{0.921} & \gradient{0.981} & \gradient{0.995} & \invgradient{0.367} & \keygradient{0.512}{43.6/48.7} & \gradient{0.876} & \gradient{0.979} & \gradient{0.991} & \invgradient{0.026} & \keygradient{0.521}{10.4/11.2} & \gradient{0.911} & \gradient{0.984} & \gradient{0.994} & \invgradient{0.004} & \keygradient{0.520}{46.0/50.4} & \gradient{0.899} & \gradient{0.983} & \gradient{0.994} & \invgradient{0.104} \\
602.gcc & \keygradient{1.000}{45.5/57.3} & \gradient{0.775} & \gradient{0.975} & \gradient{0.972} & \invgradient{0.208} & \keygradient{1.000}{219/272} & \gradient{0.781} & \gradient{0.970} & \gradient{0.990} & \invgradient{0.084} & \keygradient{1.000}{45.8/56.4} & \gradient{0.796} & \gradient{0.980} & \gradient{0.984} & \invgradient{0.005} & \keygradient{1.000}{203/248} & \gradient{0.800} & \gradient{0.978} & \gradient{0.988} & \invgradient{0.213} \\
605.mcf & \keygradient{0.065}{2.15/2.15} & \gradient{0.996} & \gradient{0.996} & \gradient{1.000} & \invgradient{0.242} & \keygradient{0.053}{9.69/9.65} & \gradient{0.989} & \gradient{0.985} & \gradient{1.000} & \invgradient{0.029} & \keygradient{0.044}{2.25/2.25} & \gradient{0.995} & \gradient{0.995} & \gradient{1.000} & \invgradient{0.223} & \keygradient{0.046}{10.5/10.5} & \gradient{0.994} & \gradient{0.993} & \gradient{1.000} & \invgradient{0.095} \\
620.omnetpp & \keygradient{0.579}{13.1/13.1} & \gradient{0.999} & \gradient{0.999} & \gradient{1.000} & \invgradient{0.066} & \keygradient{0.339}{26.5/26.5} & \gradient{0.997} & \gradient{0.996} & \gradient{1.000} & \invgradient{0.005} & \keygradient{0.532}{11.7/11.7} & \gradient{1.000} & \gradient{1.000} & \gradient{1.000} & \invgradient{0.000} & \keygradient{0.443}{39.1/39.1} & \gradient{0.999} & \gradient{0.999} & \gradient{1.000} & \invgradient{0.024} \\
623.xalancbmk & \keygradient{0.648}{14.0/16.6} & \gradient{0.831} & \gradient{0.989} & \gradient{0.823} & \invgradient{0.066} & \keygradient{0.402}{26.6/33.0} & \gradient{0.783} & \gradient{0.972} & \gradient{0.656} & \invgradient{0.043} & \keygradient{0.595}{12.2/14.4} & \gradient{0.838} & \gradient{0.991} & \gradient{0.806} & \invgradient{0.005} & \keygradient{0.509}{40.7/48.6} & \gradient{0.826} & \gradient{0.986} & \gradient{0.730} & \invgradient{0.158} \\
625.x264 & \keygradient{0.300}{4.48/4.90} & \gradient{0.914} & \gradient{0.999} & \gradient{0.995} & \invgradient{0.049} & \keygradient{0.323}{22.5/25.0} & \gradient{0.895} & \gradient{0.997} & \gradient{0.996} & \invgradient{0.007} & \keygradient{0.290}{4.68/5.15} & \gradient{0.909} & \gradient{0.999} & \gradient{0.995} & \invgradient{0.004} & \keygradient{0.282}{20.9/22.9} & \gradient{0.909} & \gradient{0.999} & \gradient{0.996} & \invgradient{0.022} \\
631.deepsjeng & \keygradient{0.158}{2.95/2.98} & \gradient{0.988} & \gradient{0.995} & \gradient{1.000} & \invgradient{0.033} & \keygradient{0.202}{16.1/16.3} & \gradient{0.974} & \gradient{0.987} & \gradient{1.000} & \invgradient{0.010} & \keygradient{0.167}{3.38/3.40} & \gradient{0.985} & \gradient{0.992} & \gradient{1.000} & \invgradient{0.000} & \keygradient{0.157}{15.0/15.1} & \gradient{0.985} & \gradient{0.991} & \gradient{1.000} & \invgradient{0.030} \\
641.leela & \keygradient{0.244}{3.82/4.03} & \gradient{0.944} & \gradient{0.996} & \gradient{1.000} & \invgradient{0.039} & \keygradient{0.191}{14.6/15.7} & \gradient{0.925} & \gradient{0.995} & \gradient{0.999} & \invgradient{0.007} & \keygradient{0.209}{3.74/3.93} & \gradient{0.953} & \gradient{1.000} & \gradient{1.000} & \invgradient{0.000} & \keygradient{0.190}{16.2/16.9} & \gradient{0.957} & \gradient{0.999} & \gradient{1.000} & \invgradient{0.025} \\
648.exchange2 & \keygradient{0.092}{2.35/2.36} & \gradient{0.996} & \gradient{0.999} & \gradient{1.000} & \invgradient{0.000} & \keygradient{0.280}{20.9/21.5} & \gradient{0.970} & \gradient{0.998} & \gradient{1.000} & \invgradient{0.011} & \keygradient{0.117}{2.86/2.87} & \gradient{0.997} & \gradient{1.000} & \gradient{1.000} & \invgradient{0.000} & \keygradient{0.165}{15.5/15.5} & \gradient{0.996} & \gradient{0.999} & \gradient{1.000} & \invgradient{0.053} \\
657.xz & \keygradient{0.091}{2.35/2.36} & \gradient{0.988} & \gradient{0.992} & \gradient{1.000} & \invgradient{0.031} & \keygradient{0.149}{13.5/13.5} & \gradient{0.985} & \gradient{0.987} & \gradient{1.000} & \invgradient{0.054} & \keygradient{0.120}{2.90/2.90} & \gradient{0.991} & \gradient{0.991} & \gradient{1.000} & \invgradient{0.000} & \keygradient{0.119}{13.3/13.4} & \gradient{0.991} & \gradient{0.992} & \gradient{1.000} & \invgradient{0.084} \\
\bottomrule
\end{tabular}
}
\end{table*}

SPEC CPU2026 exhibits greater behavioral divergence than CPU2017, reflecting the inclusion of larger, more complex real-world applications with multi-faceted reference workloads. In \autoref{tab:cpu2026-bbv-summary}, several workloads demonstrate high fidelity. Stable computational kernels, including 709.cactus, 750.sealcrypto, 765.roms, 766.femflow, and 782.lbm, achieve complete weighted coverage (\(1.000\)), hot-block frequency coverage (\(1.000\)), and minimal distributional distance (\(\mathrm{TVD} \le 0.054\)). Similarly, 706.stockfish and 772.marian preserve reference hot regions with cosine similarities exceeding \(0.995\). For these workloads, the training input accurately exposes the dominant execution paths of the reference workload to the compiler.
\begin{table*}[t]
\centering
\footnotesize
\setlength{\tabcolsep}{1.2pt}
\setlength{\aboverulesep}{0pt}
\setlength{\belowrulesep}{0pt}
\caption{Refrate-to-refspeed control-flow profile cardinality and fidelity using the same rate binary. Data is laid out in the same manner as in \autoref{tab:cpu2026-reference-profile-summary}.}
\label{tab:refrate-refspeed-profile-summary}
\resizebox{\textwidth}{!}{%
\begin{tabular}{lccccc ccccc ccccc ccccc}
\toprule
& \multicolumn{5}{c}{Branch-target} & \multicolumn{5}{c}{Branch-history} & \multicolumn{5}{c}{Callgraph} & \multicolumn{5}{c}{CFG-edge} \\
\cmidrule(lr){2-6}\cmidrule(lr){7-11}\cmidrule(lr){12-16}\cmidrule(lr){17-21}
Benchmark & KTgt R/S & C & A & E & Ent & KKeys R/S & C & A & E & ER-En & KKeys R/S & C & A & E & Tgt-En & KKeys R/S & C & A & E & Succ-En \\
\midrule
502/602.gcc & \keygradient{0.875}{55.1/57.2} & \gradient{0.951} & \gradient{0.986} & \gradient{0.997} & \invgradient{0.166} & \keygradient{1.000}{262/272} & \gradient{0.946} & \gradient{0.984} & \gradient{0.998} & \invgradient{0.026} & \keygradient{0.866}{54.7/56.3} & \gradient{0.961} & \gradient{0.989} & \gradient{0.998} & \invgradient{0.003} & \keygradient{0.966}{240/248} & \gradient{0.959} & \gradient{0.989} & \gradient{0.998} & \invgradient{0.080} \\
505/605.mcf & \keygradient{0.003}{2.01/2.01} & \gradient{0.999} & \gradient{0.995} & \gradient{1.000} & \invgradient{0.120} & \keygradient{0.000}{9.35/9.28} & \gradient{0.992} & \gradient{0.985} & \gradient{1.000} & \invgradient{0.011} & \keygradient{0.000}{2.15/2.14} & \gradient{0.997} & \gradient{0.994} & \gradient{1.000} & \invgradient{0.118} & \keygradient{0.000}{10.0/9.99} & \gradient{0.997} & \gradient{0.992} & \gradient{1.000} & \invgradient{0.051} \\
557/657.xz & \keygradient{0.000}{2.00/1.98} & \gradient{0.996} & \gradient{0.987} & \gradient{1.000} & \invgradient{0.063} & \keygradient{0.082}{12.3/12.2} & \gradient{0.989} & \gradient{0.985} & \gradient{1.000} & \invgradient{0.033} & \keygradient{0.047}{2.57/2.56} & \gradient{0.999} & \gradient{0.993} & \gradient{1.000} & \invgradient{0.000} & \keygradient{0.049}{11.8/11.8} & \gradient{0.996} & \gradient{0.992} & \gradient{1.000} & \invgradient{0.113} \\
\midrule
729/829.abc & \keygradient{0.259}{12.6/5.37} & \gradient{0.984} & \gradient{0.420} & \gradient{0.999} & \invgradient{0.121} & \keygradient{0.238}{68.9/20.8} & \gradient{0.975} & \gradient{0.294} & \gradient{1.000} & \invgradient{0.042} & \keygradient{0.266}{14.3/5.86} & \gradient{0.988} & \gradient{0.406} & \gradient{0.998} & \invgradient{0.012} & \keygradient{0.258}{62.4/23.6} & \gradient{0.987} & \gradient{0.373} & \gradient{0.999} & \invgradient{0.069} \\
734/834.vpr & \keygradient{0.649}{23.6/24.0} & \gradient{0.972} & \gradient{0.990} & \gradient{0.999} & \invgradient{0.058} & \keygradient{0.626}{74.3/77.0} & \gradient{0.941} & \gradient{0.975} & \gradient{0.999} & \invgradient{0.006} & \keygradient{0.647}{24.1/24.6} & \gradient{0.970} & \gradient{0.994} & \gradient{0.999} & \invgradient{0.000} & \keygradient{0.667}{89.2/91.8} & \gradient{0.963} & \gradient{0.990} & \gradient{0.999} & \invgradient{0.019} \\
735/835.gem5 & \keygradient{0.944}{83.4/74.6} & \gradient{0.947} & \gradient{0.848} & \gradient{0.787} & \invgradient{0.176} & \keygradient{0.783}{144/131} & \gradient{0.926} & \gradient{0.841} & \gradient{0.709} & \invgradient{0.033} & \keygradient{0.930}{79.7/71.7} & \gradient{0.948} & \gradient{0.852} & \gradient{0.717} & \invgradient{0.005} & \keygradient{0.947}{256/232} & \gradient{0.943} & \gradient{0.855} & \gradient{0.723} & \invgradient{0.113} \\
753/853.ns3 & \keygradient{1.000}{87.7/92.5} & \gradient{0.902} & \gradient{0.952} & \gradient{0.992} & \invgradient{0.083} & \keygradient{0.784}{119/131} & \gradient{0.853} & \gradient{0.939} & \gradient{0.996} & \invgradient{0.018} & \keygradient{1.000}{88.5/93.4} & \gradient{0.903} & \gradient{0.953} & \gradient{0.992} & \invgradient{0.004} & \keygradient{1.000}{261/277} & \gradient{0.894} & \gradient{0.951} & \gradient{0.995} & \invgradient{0.037} \\
\bottomrule
\end{tabular}
}
\end{table*}

\begin{table}[t]
\centering
\footnotesize
\setlength{\tabcolsep}{3.0pt}
\setlength{\aboverulesep}{0pt}
\setlength{\belowrulesep}{0pt}
\caption{SPEC refrate-to-refspeed BBV histogram cardinality and fidelity using the same rate binary. Data is laid out in the same manner as in \autoref{tab:cpu2026-bbv-summary}.}
\label{tab:refrate-refspeed-bbv-summary}
\begin{adjustbox}{max width=\columnwidth}
\begin{tabular}{lccccccccc}
\toprule
Benchmark & KBB R/S & C & A & WC & WA & TVD & Cos & HotC & HotF \\
\midrule
502/602.gcc & \keygradient{0.983}{159/163} & \gradient{0.965} & \gradient{0.992} & \gradient{0.997} & \gradient{0.999} & \invgradient{0.324} & \gradient{0.624} & \gradient{0.996} & \gradient{0.998} \\
505/605.mcf & \keygradient{0.000}{3.44/3.41} & \gradient{0.995} & \gradient{0.986} & \gradient{1.000} & \gradient{1.000} & \invgradient{0.154} & \gradient{0.916} & \gradient{1.000} & \gradient{1.000} \\
557/657.xz & \keygradient{0.119}{5.48/5.45} & \gradient{0.996} & \gradient{0.991} & \gradient{1.000} & \gradient{1.000} & \invgradient{0.302} & \gradient{0.888} & \gradient{1.000} & \gradient{1.000} \\
\midrule
729/829.abc & \keygradient{0.333}{40.2/12.6} & \gradient{0.969} & \gradient{0.305} & \gradient{1.000} & \gradient{0.318} & \textcolor{white}{\invgradient{0.862}} & \textcolor{white}{\gradient{0.112}} & \gradient{1.000} & \gradient{1.000} \\
734/834.vpr & \keygradient{0.728}{56.9/59.7} & \gradient{0.945} & \gradient{0.992} & \gradient{0.999} & \gradient{0.999} & \invgradient{0.194} & \gradient{0.915} & \gradient{1.000} & \gradient{1.000} \\
735/835.gem5 & \keygradient{0.968}{170/154} & \gradient{0.940} & \gradient{0.852} & \gradient{0.711} & \gradient{0.691} & \invgradient{0.503} & \gradient{0.459} & \gradient{0.676} & \gradient{0.706} \\
753/853.ns3 & \keygradient{1.000}{166/174} & \gradient{0.904} & \gradient{0.951} & \gradient{0.996} & \gradient{0.997} & \invgradient{0.122} & \gradient{0.865} & \gradient{0.996} & \gradient{0.999} \\
\bottomrule
\end{tabular}
\end{adjustbox}
\end{table}

Conversely, multiple workloads exhibit severe fidelity breakdowns. The most pronounced outlier in CPU2026 is 729.abc. Its basic-block accuracy is \(0.923\), indicating that code executed in train is mostly valid reference code. However, unweighted coverage is only \(0.357\), weighted coverage is \(0.488\), \(\mathrm{TVD}\) is \(0.795\), and cosine similarity drops to \(0.015\). As shown in \autoref{tab:cpu2026-reference-profile-summary}, 729.abc exercises a large dynamic control-flow surface, comprising 12.6K branch-target keys and 14.3K callgraph edges. The abc logic-synthesis framework \cite{729-abc, 729-abc-doc} executes command stanzas whose internal algorithmic paths vary substantially based on circuit graph structure. Although the training workload includes stanzas designed to mimic reference invocations, key stanzas are omitted, and matching stanzas follow distinct dynamic paths.

In 735.gem5, a different pathology emerges. Its basic-block accuracy is \(1.000\), confirming that the training run executes zero extraneous code. However, train covers only \(54.7\%\) of dynamic reference BBV weight and \(55.4\%\) of reference hot-block execution mass. The training input executes a valid sub-component of the application, but fails to reach major subsystems active during full reference execution. Other CPU2026 benchmarks with large distributional shifts include 767.nest (\(\mathrm{TVD}=0.885\), \(\mathrm{Cos}=0.061\)), 777.zstd (\(\mathrm{WC}=0.548\), \(\mathrm{HotF}=0.559\)), and 737.gmsh (\(\mathrm{WC}=0.775\), \(\mathrm{TVD}=0.569\)).

While SPEC CPU2017 is generally more stable (\autoref{tab:cpu2017-bbv-summary}), notable outliers exist. The clearest example is \mbox{538.imagick}\footnote{538.imagick seems to be historically challenging, as \autoref{tab:pgo-runtime-ratios} shows the SPEC.org results for PGO transfer are few in number and quite negative.}. Its weighted coverage is \(0.211\), weighted accuracy is \(0.013\), \(\mathrm{TVD}\) is \(0.991\), and cosine similarity rounds to \(0.000\). The training input exercises a distinct image processing pipeline that fails to overlap with reference execution. In 523.xalancbmk\footnote{523.xalancbmk is also known to be notoriously challenging due to input data dependent behavior \cite{alberta_workloads} and indirect memory access patterns \cite{mav_perf}.}, dynamic memory access patterns and input XML document characteristics produce a weighted coverage of \(0.749\). Its \(\mathrm{TVD}\) is \(0.703\), and its cosine similarity is only \(0.287\).

The fine-grained control-flow profiles in \autoref{tab:cpu2026-reference-profile-summary} and \autoref{tab:cpu2017-reference-profile-summary} reinforce the BBV findings and fulfill the structural diagnostic role in our metric hierarchy. Rather than treating each statistic as an independent predictor or claiming a minimal set, these multi-dimensional views localize where dynamic mass is missing. While stable computational kernels approach complete event coverage (\(E \approx 1.000\)) and minimal entropy errors across all edge families, outlier workloads expose structural vulnerabilities in specific optimization domains. In 729.abc, branch-target event coverage is \(0.735\) and CFG-edge event coverage is \(0.488\). In 735.gem5, branch-target event coverage is \(0.567\) and CFG-edge event coverage is \(0.538\). In 777.zstd, branch-target event coverage drops to \(0.307\). These results demonstrate that basic-block distributional shifts correspond to missing dynamic transfer edges that directly influence compiler code layout, inlining, and target prediction.

Unweighted code coverage cannot validate an input proxy. A training input can reach reference functions yet mislead optimizations when dynamic mass concentrates on different paths. Event-mass coverage (\(\mathrm{WC}\), \(\mathrm{HotF}\), and edge \(E\)) is therefore the primary screening signal. In this corpus, the \(95\%\) level is a conservative empirical heuristic for weighted and hot-block BBV coverage and callgraph and CFG-edge event coverage. Lower coverage warrants further examination. Higher coverage still requires distributional distance (\(\mathrm{TVD}\)) and structural edge profiles to identify weight shifts and missing mass. For example, 714.cpython has near-complete event coverage (\(\ge 0.990\)) but substantial weight shifts (\(\mathrm{TVD}=0.359\)), as discussed in \autoref{sec:pgo-coverage-correlation}.

\subsection{Refrate Versus Refspeed}
\label{sec:refrate-refspeed-results}

The control-flow fidelity framework applies to any paired execution of a fixed binary under differing input configurations. As an enrichment test, we evaluate input sensitivity across official reference-size workloads by comparing \texttt{refrate} against \texttt{refspeed} for the seven single-threaded benchmarks with distinct speed inputs. As shown in \autoref{tab:refrate-refspeed-profile-summary} and \autoref{tab:refrate-refspeed-bbv-summary}, five pairs exhibit high stability, with weighted BBV coverage and control-flow event coverage exceeding \(99\%\). These pairs are CPU2017 502/602.gcc, 505/605.mcf, and 557/657.xz, as well as CPU2026 734/834.vpr and 753/853.ns3. For these stable workloads, the rate and speed inputs exercise nearly identical dynamic control-flow in the same binary.

The remaining CPU2026 pairs expose notable input sensitivities. In 729/829.abc, \texttt{refrate} achieves perfect coverage of \texttt{refspeed} dynamic mass (\(\mathrm{WC}=1.000\), \(\mathrm{HotF}=1.000\)), but weighted accuracy drops to \(0.318\) and \(\mathrm{TVD}\) reaches \(0.862\). The \texttt{refrate} execution acts as a superset, exercising numerous logic synthesis command sequences unused by \texttt{refspeed}. Conversely, 735/835.gem5 exhibits true structural divergence across official reference inputs. Its weighted BBV coverage is \(0.711\), and control-flow event coverage across branch targets, callgraphs, and CFG edges ranges from \(0.71\) to \(0.79\). These contrasting cases demonstrate that official reference-size workloads can range from identical to structurally disjoint in dynamic execution paths.

\subsection{From Control-Flow Fidelity to PGO Transfer}
\label{sec:pgo-coverage-correlation}

\begin{figure}[t]
  \centering
  \includegraphics[width=\columnwidth]{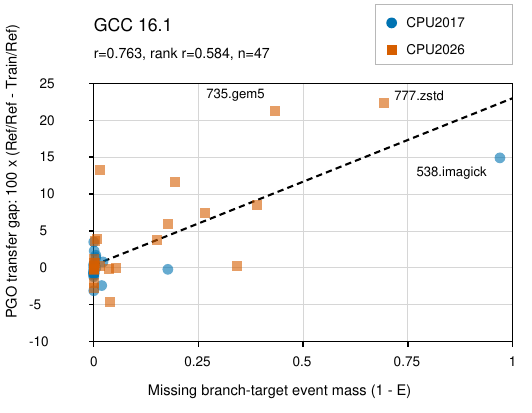}
  \caption{Missing train branch-target event mass versus PGO transfer gap for AmpereOneX gcc-16.1. The dashed line is an ordinary least-squares fit.}
  \label{fig:branch-pgo-gap-gcc}
  \Description{Scatter plot of missing branch-target event mass versus PGO transfer gap for GCC.}
\end{figure}

\begin{figure}[t]
  \centering
  \includegraphics[width=\columnwidth]{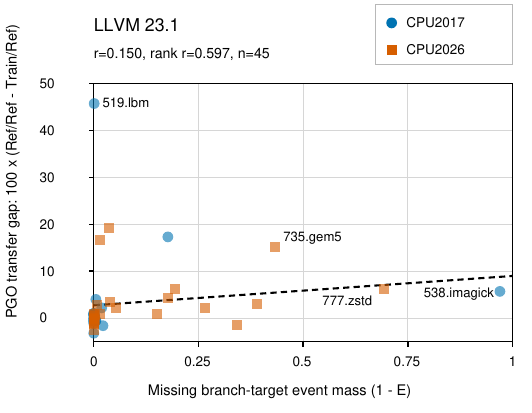}
  \caption{Missing train branch-target event mass versus PGO transfer gap for AMD EPYC llvm-23.1. The dashed line is an ordinary least-squares fit.}
  \label{fig:branch-pgo-gap-llvm}
  \Description{Scatter plot of missing branch-target event mass versus PGO transfer gap for LLVM.}
\end{figure}

To connect control-flow fidelity gaps to compiler outcomes, we evaluate whether missing reference event mass in training profiles explains the empirical PGO transfer gap. For our primary evaluation, we use branch-target event coverage (\(E\)), the fraction of dynamic reference branch-target events observed during training. In \autoref{fig:branch-pgo-gap-gcc} and \autoref{fig:branch-pgo-gap-llvm}, the horizontal axis plots missing target event mass (\(1-E\)), while the vertical axis plots the PGO transfer gap, \(100 \times(\mathrm{Ref/Ref}-\mathrm{Train/Ref})\). Positive values quantify the performance left unexploited due to profile mismatch.

While we focus on branch targets because they directly govern target-sensitive compiler transformations (such as indirect-call promotion, devirtualization, and basic-block placement), other control-flow families exhibit related trends, as summarized in \autoref{tab:pgo-profile-correlations}. For GCC, branch-target coverage yields both the strongest linear correlation (\(r=0.763\)) and the strongest rank correlation (\(r=0.584\)), closely followed by CFG-edge coverage (\(r=0.759\)). For LLVM, callgraph coverage yields the highest linear fit and branch-history coverage yields the strongest rank correlation.

These correlations are descriptive rather than causal performance models. As Langdale and Gross observed \cite{langdale_profile_usefulness_2003}, profile fidelity serves as a risk signal rather than a deterministic performance predictor, since compiler profitability heuristics can amplify or dampen the effect of profile disparities. We evaluate two representative datasets, AmpereOneX GCC-16.1 (AMD EPYC GCC-16.1 exhibits identical trends) and AMD EPYC LLVM-23.1. For LLVM, fixed-binary profile metrics act as workload-level proxies for internal IR weights.

The GCC data in \autoref{fig:branch-pgo-gap-gcc} shows a strong relationship between missing branch-target event mass and the PGO transfer gap. Pearson \(r\) is \(0.763\), and rank correlation is \(0.584\) across 47 benchmarks. The largest performance losses occur in the low-fidelity outliers identified in \autoref{sec:broad-fidelity-results}, including 538.imagick, 735.gem5, and 777.zstd. In these workloads, training profiles fail to observe substantial portions of reference target mass, and reference-trained binaries recover the lost performance. This disparity is visually corroborated by the BBV recurrence plot of 777.zstd in \autoref{fig:zstd-bbvss}.

\begin{table}[t]
\centering
\scriptsize
\setlength{\tabcolsep}{2.5pt}
\renewcommand{\arraystretch}{0.82}
\caption{Profile-family correlations with PGO transfer gap. Each row correlates missing reference event mass, $(1-E)$, against $100 \times (\mathrm{Ref/Ref}-\mathrm{Train/Ref})$ across benchmarks. Pearson confidence intervals use Fisher's $z$ transform and are included to make the correlation strength visible; these correlations are descriptive rather than causal.}
\label{tab:pgo-profile-correlations}
\resizebox{\columnwidth}{!}{%
\begin{tabular}{llrccc}
\toprule
Dataset & Profile & $n$ & Pearson $r$ (95\% CI) & Rank $r$ & $R^2$ \\
\midrule
AmpereOneX gcc-16.1 & branch direction & 47 & 0.742 [0.579, 0.849] & 0.470 & 0.551 \\
 & branch history & 47 & 0.722 [0.549, 0.836] & 0.428 & 0.522 \\
 & branch target & 47 & 0.763 [0.609, 0.861] & 0.584 & 0.582 \\
 & callgraph & 47 & 0.742 [0.578, 0.848] & 0.570 & 0.551 \\
 & CFG edges & 47 & 0.759 [0.603, 0.859] & 0.459 & 0.576 \\
AMD EPYC llvm-23.1 & branch direction & 45 & 0.208 [-0.091, 0.473] & 0.497 & 0.043 \\
 & branch history & 45 & 0.217 [-0.082, 0.480] & 0.640 & 0.047 \\
 & branch target & 45 & 0.150 [-0.150, 0.425] & 0.597 & 0.022 \\
 & callgraph & 45 & 0.459 [0.191, 0.663] & 0.565 & 0.211 \\
 & CFG edges & 45 & 0.195 [-0.104, 0.462] & 0.612 & 0.038 \\
\bottomrule
\end{tabular}%
}
\end{table}

The LLVM dataset in \autoref{fig:branch-pgo-gap-llvm} exhibits a weaker linear fit (\(r=0.150\)) but maintains a strong positive rank relationship (rank \(r=0.597\)). This divergence is driven by compiler-specific outliers with high branch-target coverage but large matched-profile advantages. A prime example is 519.lbm. Its branch-target profile matches reference execution closely (\(E=0.999\), \(\mathrm{TVD}\) of \(0.003\)), yet LLVM train-PGO achieves a Train/Ref ratio of only \(0.955\) while ref-PGO reaches \(1.412\). The disparity is captured by a different profile dimension, in that the training input covers only \(51.5\%\) of dynamic reference callgraph event mass. Compiler optimization records confirm the cause. In 519.lbm, the reference profile records a \(10\times\) higher execution count, which allows LLVM to cross its cost-model threshold and vectorize the inner \texttt{LBM\_performStreamCollideTRT} loop. The training profile fails to trigger vectorization. In contrast, 782.lbm achieves complete event coverage across all profile families, vectorizing the loop under both profiles and matching Train/Ref (\(1.475\)) closely with Ref/Ref (\(1.450\)). In 777.zstd, reference profiles in both LLVM and GCC successfully promote indirect calls in \texttt{ZSTD\_compressBlock\_opt\_generic} directly to \texttt{ZSTD\_btGetAllMatches\_noDict\_3}, whereas the training profiles record zero promotions at those sites.

Even when high coverage holds across all edge families, distributional divergence can still restrict optimization transfer. In 714.cpython, training profiles achieve over \(98.6\%\) event coverage across branch targets (0.986), histories (0.990), callgraphs (0.990), and CFG edges (0.991). Despite easily passing a coverage-only screen, 714.cpython leaves a substantial matched-profile advantage unexploited across all platforms. Across the three platforms, Ref/Ref provides \(13.2\)--\(16.6\) percentage points more Base/PGO speedup than Train/Ref. This transfer shortfall aligns with substantial whole-run BBV TVD (0.359) and high edge entropy errors (Ent=0.374, Succ-En=0.125), confirming that coverage alone cannot certify a proxy without verifying dynamic distribution.

We conducted an ablation study to determine whether these transfer regressions stem from isolated compiler passes or pervasive profile distortion across optimization stages. The four major outliers are 538.imagick, 729.abc, 735.gem5, and 777.zstd. During train-PGO compilation, we selectively disabled indirect-call devirtualization, hot/cold block partitioning, hot-block inlining, and loop unrolling/peeling. Disabling core passes like inlining or hot/cold partitioning causes severe runtime degradations (exceeding \(34\%\) in 538.imagick and \(11\%\) in 777.zstd), confirming that profile-directed optimizations operate holistically and cannot be repaired by simply disabling global passes. The sole exception occurred in 735.gem5, where disabling profile-guided loop unrolling and peeling recovered \(1.3\%\) of the performance lost during train-PGO transfer. Because the training input exercises a restricted sub-component of the application, its profile over-weights local utility loops while failing to observe major subsystems active during full execution. Consequently, the compiler over-unrolled loops that became code bloat and instruction-cache bottlenecks under reference execution. The accompanying artifact provides the full compiler diagnostic records, ablation dataset, and per-pass analysis.

\section{Related Work}
\label{sec:related-work}

Empirical software profiling builds upon the foundational principles established by Knuth \cite{knuth_prof} and Samples \cite{samples_report}, who first demonstrated that dynamic execution frequencies are essential for understanding software behavior and guiding compiler optimizations. Modern research in this area spans several related domains:

\subsection{Train Inputs and Workload Representativeness}

The closest predecessor to our study is the SPEC CPU2006 training-input
characterization by Gove and Spracklen \cite{cpu2006_reftrain,
cpu2006_workshop}, which evaluated whether \texttt{train} profile feedback
matched control-flow under \texttt{ref}. Their study used
reference-count-weighted basic-block coverage (analogous to our weighted BBV coverage
\(\mathrm{WC}\)) and a reference-weighted branch-direction score based on
agreement of each branch's majority taken/not-taken direction.  While we also
measured conditional branch direction, our findings show that weighted BBV
coverage and branch direction alone are insufficient standalone PGO
predictors. We extend their foundation by adding branch-target distributions,
dynamic callgraph edges, CFG edges, distributional distance metrics
(\(\mathrm{TVD}\) and cosine similarity), and matched Ref/Ref versus
Train/Ref PGO runtime evaluations across multiple compilers and
ISAs.

More broadly, prior literature emphasizes that input datasets and proxy
construction define workload behavior. Eeckhout et al.\ \cite{input_datasets} demonstrated how input
choices alter microarchitectural behavior, subsequent
studies measured benchmark overlap via hardware counters and distance
functions \cite{bm_similarity, server_wkld_distances}, and the Alberta
Workloads initiative analyzed dataset-induced variations
\cite{alberta_workloads}. Al-Otoom and Madhav \cite{adaptation_fidelity} show how well SPEC CPU benchmarks represent their real world counterparts using the same inputs. Li et al.\ \cite{li_cpu2026_microscope_2026} find on CPU2026 that \texttt{train} often matches \texttt{ref} IPC yet diverges in cache/branch MPKI and across Rate/Speed pairs, and that phase variation can undermine BBV-based sampled simulation. In HPC, mini-applications
serve as simplified, standalone proxies for large parent applications
\cite{heroux_miniapps_2009}. Aaziz et al.\
\cite{aaziz_proxy_correspondence_2018} evaluate correspondence between proxy
and parent applications by collecting whole-run hardware counter
vectors (IPC, cache miss rates, memory bandwidth, FLOPS, and aggregate
instruction mix) alongside MPI statistics, applying principal component
analysis and hierarchical clustering across platforms. Because their
proxies and parents are separate codebases, they must compare runs through
coarse, code-agnostic hardware aggregates---reducing branch behavior to a
single whole-program instruction percentage---and explicitly identify input
sensitivity and function-level attribution as open future work. In contrast,
SPEC \texttt{train} and \texttt{ref} workloads execute the exact same binary
under different inputs. Our framework complements their methodology by
moving below whole-program counters to align execution directly across BBVs and
our five fine-grained profile families, quantifying input sensitivity and
downstream PGO impact.

\subsection{Reduced Inputs, BBVs, and Phase Selection}

Reduced-input and sampling methods address benchmark execution cost differently. Detailed microarchitectural simulation typically samples intervals directly from reference runs via SimPoint \cite{bbv_distribution, simpoints, simpoints3, li_cpu2026_microscope_2026} or SMARTS \cite{smarts}, whereas MinneSPEC introduced reduced inputs \cite{minnespec}. Conversely, compiler PGO and full-program future-CPU emulation require complete executions \cite{ampere_pv}, motivating shorter inputs.

Our BBV analysis complements SimPoint. Rather than selecting intervals within one reference run, we use whole-run BBV histograms and cross-run recurrence matrices to audit whether a shorter proxy reaches and weights the same basic blocks. Recurrence and self-similarity plots have been widely applied to dynamical systems \cite{recurrence_complex_systems}, audio signals \cite{music_viz, music_ss}, human motion \cite{action_ss}, and memory access patterns \cite{mav_perf}. In our framework (\autoref{fig:zstd-bbvss}), diagonal quadrants capture intra-run phase progression, while off-diagonal quadrants reveal whether training phases recur in reference runs.

\subsection{PGO and Branch Behavior}

PGO relies on dynamic branch frequencies, call volumes, and execution weights to guide inlining, basic-block layout, and loop transformations. Pettis and Hansen \cite{pettis_code_positioning_1990} established foundational profile-guided code positioning, which was later
advanced by Ottoni and Maher \cite{ottoni_hfsort_cgo2017} for large-scale function placement. In early cross-input characterizations, Fisher and Freudenberger \cite{fisher_predicting_branches_1992} demonstrated that branch directions from previous runs predict subsequent execution paths. Wall \cite{wall_predicting_profiles_1991} evaluated the utility of empirical versus estimated profiles, and Wu and Larus \cite{wu_static_branch_1994} developed static heuristics to predict branch probabilities. Langdale and Gross \cite{langdale_profile_usefulness_2003} evaluated the relationship between profile accuracy and optimization utility, showing that high profile similarity does not uniformly translate to performance gains. Their findings motivate our framing of control-flow fidelity metrics as risk indicators rather than deterministic models.

Savari and Young \cite{savari_combining_profiles_2000} formulated an information-theoretic profile comparison framework. We use entropy to quantify target dispersion, polymorphism, and CFG fan-out uncertainty. Recent studies continue to explore PGO vulnerabilities \cite{empirical_pgo, profix, unveiling_pgo}, showing that mass distortion degrades performance even with static code coverage. Foundational work on two-level adaptive branch prediction demonstrated that short global history exposes correlation patterns absent from static bias \cite{branch_correlation_92, two_level_corr}. Our 4-bit history-conditioned profiling adapts this principle to workload characterization without simulating specific predictor tables.

\subsection{Cachegrind and Branch Simulation}

Cachegrind optionally simulates cache hierarchy and branch predictor behavior while profiling application binaries under Valgrind \cite{cachegrind_manual}. When branch simulation is enabled, Cachegrind records conditional branch executions and mispredictions alongside indirect branch target mispredictions. Its conditional predictor models a table of two-bit saturating counters indexed by branch address and recent global history, while its indirect predictor models a small branch target buffer predicting the most recent target.

While both tools observe dynamic control-flow events at runtime, their objectives diverge. Cachegrind simulates the hardware performance of a fixed, idealized predictor configuration during a single execution. In contrast, \texttt{exp-branchprof} captures underlying statistical distributions across its five profile families. We compare these distributions across paired executions rather than estimating predictor miss rates.

Recent work also instruments control flow for security rather than workload characterization. Joia Neto et al.\ \cite{joiaNeto_ara_2026} use an LLVM pass to record control-flow events for attestation and report aggregate conditional-branch, indirect-branch, and return counts for eight SPEC CPU2026 reference workloads. Their goal is to quantify the cost of protected execution-integrity logging for a single run; our work instead compares paired-execution distributions of unmodified binaries to assess proxy fidelity and PGO transfer risk.

\subsection{Dynamic CFG Reconstruction and Profiling}

CFGgrind \cite{cfggrind} demonstrates that Valgrind-based dynamic binary instrumentation can accurately reconstruct executed CFGs from binaries at SPEC scale, outperforming earlier frameworks such as DCFG/PinPlay \cite{dcfg_pinplay}. CFGgrind focuses on structural graph reconstruction, evaluating how much of a function's CFG can be recovered dynamically and how dynamic tracing complements static tools like Dyninst \cite{dyninst_binary_code_not_easy}.

Complementary work studies exact compiler-inserted edge profiling. Frenot and Pereira reuse affine loop variables to replace counters \cite{frenot_affine_profiling_2024}, and Mamun et al.\ show that minimum-counter selection is NP-complete and APX-hard \cite{mamun_fewest_edge_counters_2026}.
        

Our work shares this dynamic instrumentation foundation but addresses a distinct question. Rather than reconstructing full per-function CFGs or resolving phantom nodes, \texttt{exp-branchprof} builds upon foundational control-flow edge profiling principles \cite{ball_larus_profiling_1994} to aggregate compact, address-keyed frequency distributions across our five profile families. These distributions enable statistical profile comparison across executions of the same binary. While CFGgrind evaluates graph completeness and reconstruction accuracy, our framework evaluates paired-execution workload fidelity. CFGgrind's observation that dynamic graph coverage expands with more input sets reinforces our premise that dynamic control-flow measurements depend strictly on input representativeness.

Graph-based representations also appear in program behavior prediction and binary similarity analysis \cite{codeflow, binary_similarity, cebin_similarity}, where CFGs are used to reason about program identity across different binaries or compilation settings. Conversely, we evaluate identical binaries across inputs to isolate workload-induced control-flow divergence.

\section{Conclusion}
\label{sec:conclusion}

Short benchmark inputs are valuable assets, but for many workloads, static coverage creates an illusion of reachability. Across SPEC CPU2017 and SPEC CPU2026, stable computational kernels maintain high fidelity. However, multiple complex applications reach nearly all static functions and basic blocks of reference workloads yet fail to exercise them with matching dynamic distributions. This divergence is important to measure, because compiler and hardware optimizations depend on relative event frequency rather than mere code reachability.

For compiler optimization, unweighted code coverage is an insufficient proxy for workload fidelity. When dynamic execution mass shifts, profile-guided transformations---such as function inlining, basic-block layout, loop unrolling, and indirect-call promotion---can be misdirected by profiles that cover the static instruction stream but assign incorrect execution weights. In this corpus, \(95\%\) dynamic coverage across macroscopic BBVs and fine-grained callgraph and CFG-edge event families is a conservative empirical screen for transfer risk when considered alongside distributional distance.

Importantly, this transfer divergence does not reflect flawed benchmark design. We acknowledge that SPEC engineers make best-effort choices to provide fast, practical training inputs. Rather, the layered software architectures, expanded code footprints, and algorithmic complexity of modern software, especially in the SPEC CPU2026 benchmarks, make representative training inherently challenging within short execution budgets. Brief training runs lack the execution volume required to fully manifest the multi-faceted phases present in trillion-instruction reference executions.

This paper's broader contribution is an open, multidimensional control-flow fidelity methodology. It combines macroscopic BBVs and phase recurrence with five fine-grained control-flow profile families, providing a rigorous foundation for validating workload representativeness before deploying reduced execution proxies.

\clearpage

\section*{Data Availability Statement}

\para{Artifact and availability}
The artifact \cite{zenodo_artifact} contains the raw and derived data, analysis programs, plotting
code, Valgrind patches, and SPEC harness configuration fragments used for this
paper. It is archived at 
\url{https://doi.org/10.5281/zenodo.24140269}. The
original analysis programs, documentation, and
derived data are released under the MIT License. The supplied
Valgrind-derived patches are GPL-2.0-only, consistent with the upstream code
they modify. SPEC CPU source code, benchmark binaries, and workload inputs are
not redistributed; independently obtained SPEC materials remain subject to
SPEC's license.

\para{Contents and claims}
The fast reproduction path regenerates the data-derived main and appendix
tables, the PGO slowdown-recovery classification table, and the PGO figures
from bundled rollups, then compares them against reference outputs. It also
includes the raw BBV and five profile families from \texttt{exp-branchprof}, recurrence matrices and images, the N=3 repeatability
profiles for 729.abc, 735.gem5, and 777.zstd, and the structured compiler
diagnostic and ablation data used in the extended appendix.

\para{Requirements and setup}
Fast reproduction requires Linux, Python 3.10--3.11 (or the provided
\texttt{Dockerfile} / Ubuntu 24.04 system packages), and the pinned packages in the file
\texttt{requirements.txt}; it does not require SPEC CPU, Valgrind, network
access, or root access. From the artifact root, run:
\begin{Verbatim}[fontsize=\scriptsize]
python3 artifact.py reproduce-and-verify --output results
\end{Verbatim}
The expected outcome is successful validation of every deterministic reference
output. The generated LaTeX fragments and classification CSV are under
\texttt{results/tables/}; PGO figures and their backing CSVs are under
\texttt{results/figures/}.

\para{Extended reproduction}
The following command recomputes and verifies the N=3 repeatability analysis
from 90 raw profiles:
\begin{Verbatim}[fontsize=\scriptsize]
python3 artifact.py repeatability --output results
\end{Verbatim}
For students and new researchers, \texttt{ae/QUICKSTART.md} provides a
seven-step getting-started guide. It begins with artifact verification and
then walks through one-benchmark BBV and BranchProf collection and analysis
using an independently licensed SPEC CPU installation.

BBV recurrence images can be re-rendered and verified with
\texttt{artifact.py render-bbv};
this requires substantial memory and disk space because some matrices exceed
1~GiB. For a licensed fresh SPEC collection, \texttt{ae/SPEC.md} documents the
exact Valgrind revision, required patches, and harness stanzas. To align blocks
across independent train and reference
executions, the \texttt{exp-bbv} patch keys basic blocks by instruction address
(\texttt{BB\_addr}) rather than Valgrind-local discovery order; additionally, the
brk-reservation patch raises the initial reservation from 8~MiB to 32~MiB for
large profile runs. The \texttt{exp-branchprof} patch and its analysis scripts
are included for reuse with independently licensed SPEC installations or
standalone binaries.

\section*{Acknowledgements}

We used Codex with GPT-5.4 to assist with development with \texttt{exp-branchprof}, and with data management, results parsing, and crafting/testing the artifact. We used Google Gemini 3.7 during the editing process of this paper for prose refactoring and phrasing refinement. The authors are responsible for all content.


\bibliographystyle{ACM-Reference-Format}

\bibliography{90-citations}

\ifextendedappendix

\appendix
\setlist{itemsep=1pt, topsep=2pt, parsep=0pt}
\setlength{\textfloatsep}{8pt plus 2pt minus 2pt}
\setlength{\dbltextfloatsep}{8pt plus 2pt minus 2pt}
\setlength{\floatsep}{6pt plus 2pt minus 2pt}
\apptocmd{\normalsize}{%
  \setlength{\abovedisplayskip}{4pt plus 1.5pt minus 1.5pt}%
  \setlength{\belowdisplayskip}{4pt plus 1.5pt minus 1.5pt}%
  \setlength{\abovedisplayshortskip}{2pt plus 1pt minus 1pt}%
  \setlength{\belowdisplayshortskip}{2pt plus 1pt minus 1pt}%
}{}{}
\normalsize
\section*{Appendix}

\section{System Configurations}
\label{app:system-config}

\autoref{tab:sys-config} summarizes the hardware and software configurations of the experimental systems evaluated in this study.

\begin{table}[ht]
\footnotesize
\centering
\setlength{\aboverulesep}{0pt}
\setlength{\belowrulesep}{0pt}
\setlength{\extrarowheight}{.75ex}

\caption{In-house Experimental System Configurations}
\label{tab:sys-config}

\begin{tabularx}{\columnwidth}{@{}
  >{\hsize=0.60\hsize}L
  >{\hsize=1.02\hsize}L
  >{\hsize=1.38\hsize}L
  @{}}
\arrayrulecolor{lightgray!40}

\rowcolor{tablehead}
\thead[l]{\textbf{\textcolor{white}{Component}}} &
\thead[l]{\textbf{\textcolor{white}{SUT \#1}}}   &
\thead[l]{\textbf{\textcolor{white}{SUT \#2}}}  \\
\bottomrule
Processor &  AMD EPYC 9965 \cite{epyc9965} & AmpereOne A192-32X \cite{AmpereOne_Brief} \\
\bottomrule
Architecture &  x86-64 & aarch64 \\
\bottomrule
Frequency & 2.25 GHz (max 3.7) & 3.2 GHz \\
\bottomrule
Max TDP & 500 W & 425 W \\
\bottomrule
Memory &  1536 GB DDR5-6000 & 512 GB DDR5-5600 \\
\bottomrule
L1 Cache &  32 KB I + 48 KB D & 16 KB I + 64 KB D \\
\bottomrule
L2 Cache &  1 MB & 2 MB \\
\bottomrule
L3 Cache &  192 MB LLC & 64 MB SLC \\
\bottomrule
Compilers &  gcc-16.1 -O3 & gcc-16.1 -O3 \\
 &  llvm-23.1 -O3 &  \\
\bottomrule
Operating &  Fedora 42 Linux & Ubuntu 24.04.4 LTS  \\ Environment & Kernel 6.17.5-200 & Kernel 6.8.0-101 \\
\bottomrule
NUMA &  1 Node/Socket & 1 Node/Socket  \\
\bottomrule
\end{tabularx}
\par
\setlength{\aboverulesep}{0.6ex} 
\setlength{\belowrulesep}{0.9ex} 
\setlength{\extrarowheight}{0pt}
\end{table}

\section{Metric Definitions}
\label{app:metric-definitions}

This section provides formal definitions for the control-flow fidelity metrics summarized in the main paper.

\subsection{BBV Distance and Histogram Metrics}

Let \(B\) be the set of all basic blocks observed in either the training or reference execution for a benchmark. A BBV interval is represented as a sparse vector
\begin{equation}
  x_i = \{x_i(b) : b \in B\},
\end{equation}
where unobserved entries are zero. The self-similarity matrix uses Euclidean distance after normalizing each interval vector to unit \(L_2\) norm,
\begin{equation}
  \hat{x}_i = \frac{x_i}{\|x_i\|_2},
  \qquad
  D(i,j) = \|\hat{x}_i - \hat{x}_j\|_2.
\end{equation}
Equivalently, because both vectors are unit-normalized,
\begin{equation}
  D(i,j) = \sqrt{2 - 2 \cdot \cos(x_i,x_j)}.
\end{equation}
The plotted color value uses a square-root normalization,
\begin{equation}
  C(i,j) = \sqrt{\frac{D(i,j)-D_{\min}}{D_{\max}-D_{\min}}},
\end{equation}
which expands contrast among small distances. The train/reference boundary is drawn as a visible separator and does not occupy data space in the matrix. The colorbar depicts BBV distance; smaller values indicate more similar basic-block mixtures and larger values indicate less similar mixtures. These self-similarity plots preserve execution order in the instruction functional domain rather than wall-clock time. Our matrix generator, \texttt{bbv\_matrix.cpp}, computes these pairwise distances between sparse BBV intervals.

For whole-run BBV histograms, let \(T\) denote the training run and \(R\) denote the reference run. Let \(c_T(b)\) and \(c_R(b)\) be the aggregate dynamic BBV weight of basic block \(b\), and define
\begin{equation}
  B_T = \{b : c_T(b) > 0\}, \qquad
  B_R = \{b : c_R(b) > 0\}.
\end{equation}
The unweighted coverage and accuracy (\autoref{fig:venn}) are
\begin{equation}
  \mathrm{coverage} = \frac{|B_T \cap B_R|}{|B_R|},
  \qquad
  \mathrm{accuracy} = \frac{|B_T \cap B_R|}{|B_T|}.
\end{equation}

Defining totals \(C_T = \sum_b c_T(b)\) and \(C_R = \sum_b c_R(b)\), the event-weighted forms are
\begin{equation}
\begin{aligned}
  \mathrm{weighted\ coverage}
  &= \frac{\sum_{b \in B_T \cap B_R} c_R(b)}{C_R}, \\
  \mathrm{weighted\ accuracy}
  &= \frac{\sum_{b \in B_T \cap B_R} c_T(b)}{C_T}.
\end{aligned}
\end{equation}
For normalized distributions \(p_T(b)=c_T(b)/C_T\) and \(p_R(b)=c_R(b)/C_R\), distribution overlap and \(\mathrm{TVD}\) are
\begin{equation}
\begin{aligned}
  \mathrm{overlap}
  &= \sum_{b \in B_T \cup B_R} \min(p_T(b), p_R(b)), \\
  \mathrm{TVD}
  &= 1 - \mathrm{overlap}.
\end{aligned}
\end{equation}
We also evaluate cosine similarity between whole-run histograms:
\begin{equation}
  \mathrm{cosine}(T,R)
  = \frac{\sum_b c_T(b)c_R(b)}
  {\sqrt{\sum_b c_T(b)^2} \sqrt{\sum_b c_R(b)^2}}.
\end{equation}
Let \(H_R(\alpha)\) be the minimal subset of reference basic blocks, sorted by decreasing \(c_R(b)\), whose cumulative reference execution weight accounts for fraction \(\alpha\) of total reference weight. Using \(\alpha=0.90\), hot-block set coverage and hot-frequency coverage are defined as
\begin{equation}
  \mathrm{hot\ block\ coverage}
  = \frac{|H_R(\alpha) \cap B_T|}{|H_R(\alpha)|},
\end{equation}
and
\begin{equation}
  \mathrm{hot\ frequency\ coverage}
  = \frac{\sum_{b \in H_R(\alpha) \cap B_T} c_R(b)}
  {\sum_{b \in H_R(\alpha)} c_R(b)}.
\end{equation}

\begin{figure}[t]
  \centering
  \includegraphics[width=0.9\columnwidth]{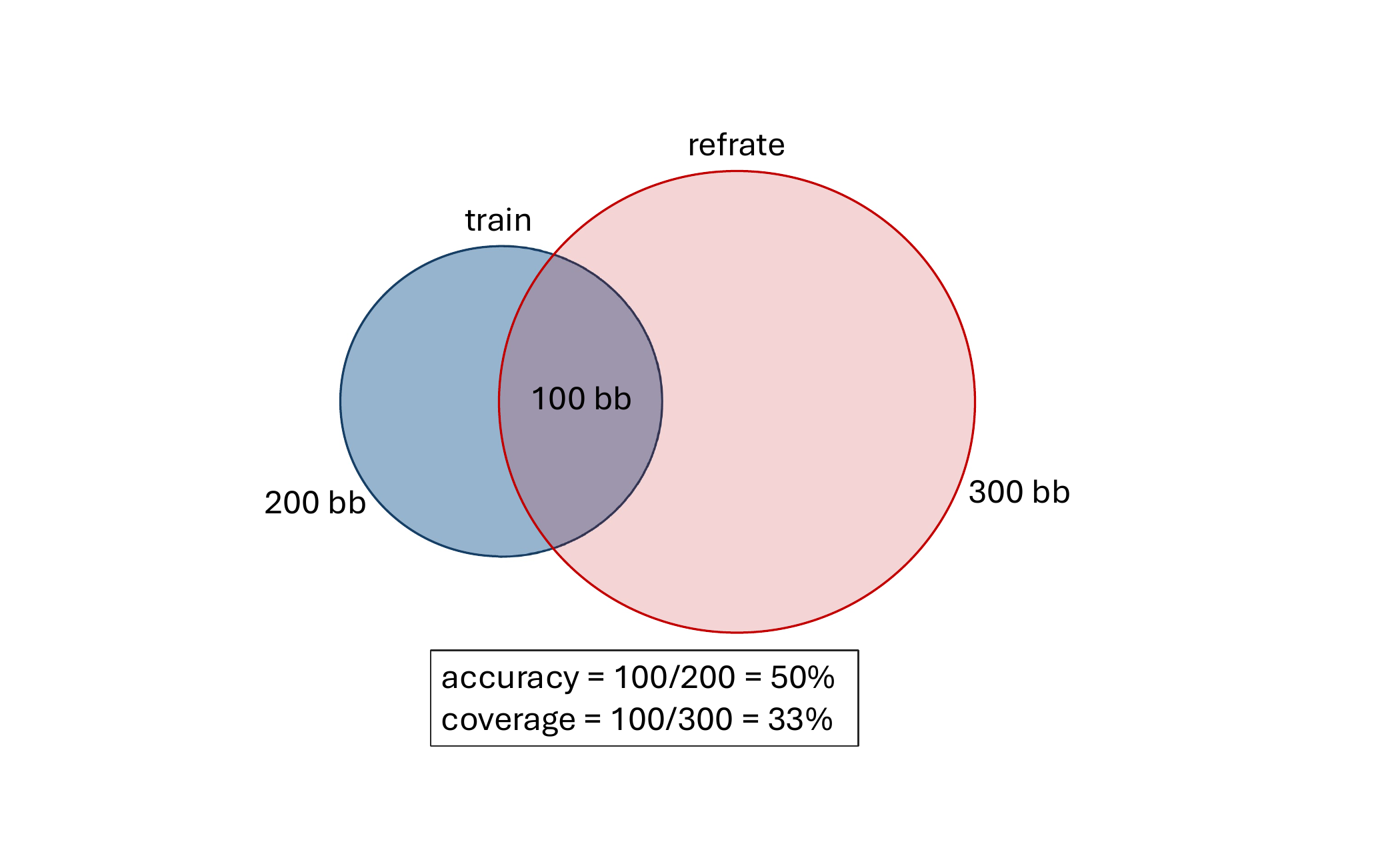}
  \\[-20pt]
  \caption{Coverage and accuracy depicted visually in an example Venn diagram, where \(B_T=200\), \(B_R=300\), and \(|B_T \cap B_R| =100\).}
  \Description{Venn diagram for coverage and accuracy}
  \label{fig:venn}
\end{figure}

\subsection{Branch, Target, and Edge Metrics}

For a static conditional branch PC \(b\), let \(T_b\) and \(N_b\) be dynamic taken and not-taken counts, with total executions \(C_b=T_b+N_b\). The empirical taken probability and branch bias are
\begin{equation}
  p_b = \frac{T_b}{C_b},
  \qquad
  \mathrm{bias}_b = \max(p_b,1-p_b).
\end{equation}
All entropy quantities use base-2 logarithms, with values reported in bits (shannons). A binary branch has a maximum entropy of \(1\) bit when taken and not-taken outcomes are equally probable. A destination distribution over \(k\) equiprobable targets has entropy \(\log_2 k\) bits. Event-weighted quantities, such as \(C_bH(b)\), represent dynamic uncertainty in bit-events. We define the entropy metrics across profile families.

\begin{itemize}[leftmargin=10pt]
\item \textbf{Conditional-Branch Entropy.} Measures taken/not-taken uncertainty at a static branch PC. A value of \(0\) bits indicates an invariant outcome, and \(1\) bit an even split.
\item \textbf{Branch-History Entropy.} Measures remaining taken/not-taken uncertainty after conditioning on a 4-bit global history bucket. The entropy reduction \(\Delta H\) quantifies bits of uncertainty resolved by short history, and \(C_b\Delta H\) represents total dynamic uncertainty reduction in bit-events.
\item \textbf{Branch-Target Entropy.} Measures uncertainty over dynamic destination PCs reached from a branch or call site. Monomorphic sites have \(0\) bits; sites with \(k\) equiprobable targets have \(\log_2 k\) bits.
\item \textbf{Callgraph Target and Caller Entropy.} Target entropy measures callee uncertainty at a callsite, while caller entropy measures incoming caller uncertainty at a callee.
\item \textbf{CFG Successor and Predecessor Entropy.} Successor entropy measures destination uncertainty from a source PC, while predecessor entropy measures incoming source uncertainty for a target PC.
\end{itemize}

Static conditional branch entropy is computed as
\begin{equation}
  H(b) = -p_b\log_2 p_b - (1-p_b)\log_2(1-p_b).
\end{equation}
For a 4-bit global history pattern \(h\), history-conditioned entropy is
\begin{equation}
  H_{\mathrm{hist}}(b) =
    \sum_h \frac{C_{b,h}}{C_b}
    H\!\left(\frac{T_{b,h}}{C_{b,h}}\right),
\end{equation}
and the absolute uncertainty reduction from short global history is
\begin{equation}
  \Delta H(b) = H(b) - H_{\mathrm{hist}}(b).
\end{equation}
When \(H(b)>0\), we evaluate relative uncertainty reduction \(\Delta H(b)/H(b)\) and dynamic reduction \(C_b \Delta H(b)\).

For a branch PC \(b\) and observed target PC \(t\), let \(C_{b,t}\) be dynamic transfer count and \(p_{b,t} = C_{b,t}/C_b\). Target entropy is defined as
\begin{equation}
  H_{\mathrm{target}}(b)
    = -\sum_t p_{b,t}\log_2 p_{b,t}.
\end{equation}

Callgraphs and CFG profiles use a unified weighted directed-edge representation \((s,d,C_{s,d})\) with total transfer count \(C = \sum_{s,d} C_{s,d}\) (\autoref{fig:dynamic-edge-schematic}). Dynamic graph cardinality is measured by unique edges, source endpoints, and destination endpoints:
\begin{equation}
\begin{aligned}
  E &= |\{(s,d): C_{s,d} > 0\}|, \\
  S &= |\{s: \exists d,~~C_{s,d} > 0\}|, \\
  D &= |\{d: \exists s,~C_{s,d} > 0\}|.
\end{aligned}
\end{equation}

\begin{figure}[t]
  \centering
  \includegraphics[width=1.0\linewidth]{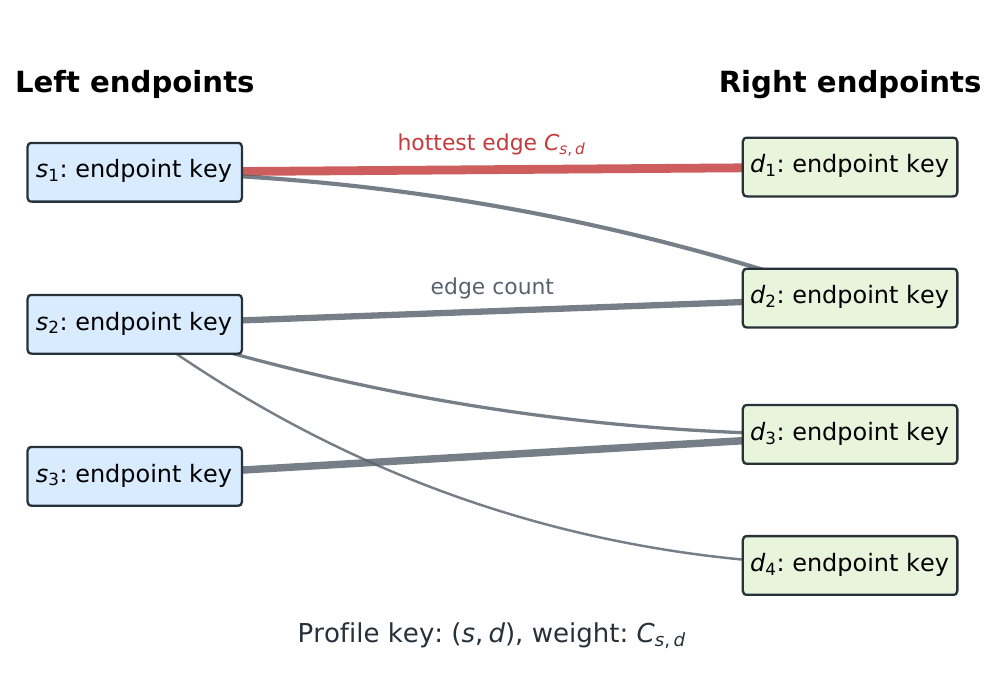}
  \caption{Dynamic edge profiling. The same weighted directed-edge abstraction is used for dynamic call graphs and dynamic CFG edges. For callgraphs, \(s\) is a callsite PC and \(d\) is a dynamic callee target PC. For CFGs, \(s\) is a source PC and \(d\) is a destination PC. Edge thickness represents dynamic execution count \(C_{s,d}\).}
  \label{fig:dynamic-edge-schematic}
  \Description{Schematic diagram showing dynamic edges with varying thickness representing execution counts.}
\end{figure}

To characterize concentration, we rank edges by dynamic execution count. The hottest-edge share is \(\max_{s,d} C_{s,d} / C\), and the top-10 edge share is the fraction of dynamic transfers accounted for by the ten hottest edges.

For a source address \(s\), destination fan-out entropy is
\begin{equation}
  H(s) =
    -\sum_d \frac{C_{s,d}}{C_s}
    \log_2 \left(\frac{C_{s,d}}{C_s}\right),
  \qquad C_s=\sum_d C_{s,d}.
\end{equation}
In callgraphs, this represents callee target entropy. In CFGs, it represents successor entropy. Conversely, incoming-edge entropy measures caller entropy for callees in callgraphs and predecessor entropy for destinations in CFGs.

\section{Conditional Branch Direction Profiles}
\label{app:branch-direction-profiles}

While branch-target event coverage serves as the primary branch-level metric in the main paper, conditional branch-direction profiles provide complementary supporting data. This profile treats each static branch PC as a key and evaluates whether training workloads observe the same branch PCs, cover equivalent branch-event mass, and exhibit similar taken probabilities.

\autoref{tab:cpu2026-branch-direction-summary}, \autoref{tab:cpu2017-branch-direction-summary}, and \autoref{tab:refrate-refspeed-branch-direction-summary} report branch-PC cardinality and fidelity metrics across the benchmark corpus. \(\mathrm{KBr}\) reports observed branch keys in thousands, \(C\) and \(A\) denote static key coverage and accuracy, \(E\) represents dynamic reference branch-event mass covered by train-observed branch PCs, and \(p\mathrm{En}\) denotes reference-event-weighted absolute error in taken probability across common branch PCs.

\begin{table}[t]
\centering
\footnotesize
\setlength{\tabcolsep}{2pt}
\setlength{\aboverulesep}{0pt}
\setlength{\belowrulesep}{0pt}
\caption{CPU2026 train-to-reference conditional-branch direction profile cardinality and fidelity. The upper block compares train to refrate benchmarks; the lower block compares train to single-threaded refspeed benchmarks. KBr T/R reports train/reference branch-PC keys in thousands. C and A report key coverage and accuracy. E reports reference dynamic branch-event coverage by train-observed branch PCs. $p$En reports reference-event-weighted absolute error in taken probability over common branch PCs.}
\label{tab:cpu2026-branch-direction-summary}
\resizebox{\columnwidth}{!}{%
\begin{tabular}{lccccc}
\toprule
Benchmark & KBr T/R & C & A & E & $p$En \\
\midrule
706.stockfish & \keygradient{0.169}{8.55/8.69} & \gradient{0.982} & \gradient{0.998} & \gradient{1.000} & \invgradient{0.012} \\
707.ntest & \keygradient{0.126}{7.45/7.42} & \gradient{0.999} & \gradient{0.996} & \gradient{1.000} & \invgradient{0.022} \\
708.sqlite & \keygradient{0.282}{13.1/13.2} & \gradient{0.987} & \gradient{0.999} & \gradient{0.878} & \invgradient{0.042} \\
709.cactus & \keygradient{0.245}{11.6/11.6} & \gradient{0.999} & \gradient{0.998} & \gradient{1.000} & \invgradient{0.003} \\
710.omnetpp & \keygradient{0.374}{18.3/18.7} & \gradient{0.964} & \gradient{0.984} & \gradient{0.983} & \invgradient{0.027} \\
714.cpython & \keygradient{0.513}{31.2/31.3} & \gradient{0.995} & \gradient{0.999} & \gradient{0.994} & \invgradient{0.053} \\
721.gcc & \keygradient{1.000}{166/192} & \gradient{0.820} & \gradient{0.949} & \gradient{0.998} & \invgradient{0.045} \\
722.palm & \keygradient{0.248}{11.6/11.7} & \gradient{0.992} & \gradient{0.995} & \gradient{0.987} & \invgradient{0.023} \\
723.llvm & \keygradient{0.888}{114/127} & \gradient{0.861} & \gradient{0.958} & \gradient{0.992} & \invgradient{0.027} \\
727.cppcheck & \keygradient{0.626}{45.7/47.7} & \gradient{0.858} & \gradient{0.897} & \gradient{0.946} & \invgradient{0.084} \\
729.abc & \keygradient{0.459}{11.4/25.7} & \gradient{0.419} & \gradient{0.941} & \gradient{0.482} & \invgradient{0.153} \\
731.astcenc & \keygradient{0.162}{8.20/8.48} & \gradient{0.964} & \gradient{0.997} & \gradient{0.999} & \invgradient{0.036} \\
734.vpr & \keygradient{0.519}{32.9/32.0} & \gradient{0.985} & \gradient{0.959} & \gradient{0.998} & \invgradient{0.011} \\
735.gem5 & \keygradient{0.792}{71.2/88.5} & \gradient{0.804} & \gradient{1.000} & \gradient{0.538} & \invgradient{0.051} \\
736.ocio & \keygradient{0.310}{14.5/14.7} & \gradient{0.970} & \gradient{0.986} & \gradient{0.924} & \invgradient{0.104} \\
737.gmsh & \keygradient{0.459}{20.4/25.6} & \gradient{0.660} & \gradient{0.830} & \gradient{0.827} & \invgradient{0.027} \\
748.flightdm & \keygradient{0.332}{15.9/15.9} & \gradient{0.951} & \gradient{0.951} & \gradient{0.997} & \invgradient{0.029} \\
749.fotonik3d & \keygradient{0.135}{7.66/7.66} & \gradient{0.997} & \gradient{0.997} & \gradient{1.000} & \invgradient{0.041} \\
750.sealcrypto & \keygradient{0.192}{9.48/9.48} & \gradient{0.997} & \gradient{0.997} & \gradient{1.000} & \invgradient{0.000} \\
753.ns3 & \keygradient{0.760}{54.0/78.8} & \gradient{0.685} & \gradient{0.999} & \gradient{0.802} & \invgradient{0.035} \\
765.roms & \keygradient{0.291}{13.7/13.7} & \gradient{1.000} & \gradient{1.000} & \gradient{1.000} & \invgradient{0.005} \\
766.femflow & \keygradient{0.428}{22.5/22.9} & \gradient{0.985} & \gradient{0.999} & \gradient{1.000} & \invgradient{0.001} \\
767.nest & \keygradient{0.422}{20.4/22.4} & \gradient{0.898} & \gradient{0.983} & \gradient{0.722} & \invgradient{0.087} \\
772.marian & \keygradient{0.418}{22.2/22.0} & \gradient{0.995} & \gradient{0.984} & \gradient{0.957} & \invgradient{0.005} \\
777.zstd & \keygradient{0.114}{5.85/7.10} & \gradient{0.813} & \gradient{0.987} & \gradient{0.515} & \invgradient{0.056} \\
782.lbm & \keygradient{0.000}{4.63/4.64} & \gradient{0.997} & \gradient{0.998} & \gradient{1.000} & \invgradient{0.000} \\
\midrule
829.abc & \keygradient{0.203}{11.4/9.87} & \gradient{0.829} & \gradient{0.717} & \gradient{0.699} & \invgradient{0.028} \\
834.vpr & \keygradient{0.527}{32.9/33.0} & \gradient{0.989} & \gradient{0.992} & \gradient{0.996} & \invgradient{0.012} \\
835.gem5 & \keygradient{0.770}{71.2/81.8} & \gradient{0.859} & \gradient{0.986} & \gradient{0.553} & \invgradient{0.080} \\
846.minizinc & \keygradient{0.544}{28.1/35.2} & \gradient{0.786} & \gradient{0.983} & \gradient{0.878} & \invgradient{0.080} \\
853.ns3 & \keygradient{0.779}{54.0/84.4} & \gradient{0.637} & \gradient{0.996} & \gradient{0.784} & \invgradient{0.044} \\
\bottomrule
\end{tabular}
}
\end{table}

\begin{table}[t]
\centering
\footnotesize
\setlength{\tabcolsep}{2pt}
\setlength{\aboverulesep}{0pt}
\setlength{\belowrulesep}{0pt}
\caption{CPU2017 train-to-reference conditional-branch direction profile cardinality and fidelity.}
\label{tab:cpu2017-branch-direction-summary}
\resizebox{\columnwidth}{!}{%
\begin{tabular}{lccccc}
\toprule
Benchmark & KBr T/R & C & A & E & $p$En \\
\midrule
500.perlbench & \keygradient{0.519}{20.3/22.1} & \gradient{0.907} & \gradient{0.986} & \gradient{0.994} & \invgradient{0.046} \\
502.gcc & \keygradient{0.992}{80.9/93.2} & \gradient{0.847} & \gradient{0.975} & \gradient{0.992} & \invgradient{0.055} \\
503.bwaves & \keygradient{0.079}{5.79/5.80} & \gradient{0.997} & \gradient{0.998} & \gradient{1.000} & \invgradient{0.003} \\
505.mcf & \keygradient{0.030}{4.98/5.00} & \gradient{0.995} & \gradient{0.999} & \gradient{1.000} & \invgradient{0.024} \\
507.cactuBSSN & \keygradient{0.392}{15.0/15.0} & \gradient{0.999} & \gradient{1.000} & \gradient{1.000} & \invgradient{0.003} \\
508.namd & \keygradient{0.156}{7.32/7.33} & \gradient{0.999} & \gradient{1.000} & \gradient{1.000} & \invgradient{0.000} \\
510.parest & \keygradient{0.483}{18.7/19.8} & \gradient{0.943} & \gradient{0.999} & \gradient{0.999} & \invgradient{0.002} \\
511.povray & \keygradient{0.258}{9.98/9.99} & \gradient{0.998} & \gradient{0.999} & \gradient{1.000} & \invgradient{0.001} \\
519.lbm & \keygradient{0.000}{4.54/4.56} & \gradient{0.993} & \gradient{0.997} & \gradient{1.000} & \invgradient{0.101} \\
520.omnetpp & \keygradient{0.339}{12.8/12.8} & \gradient{0.999} & \gradient{0.999} & \gradient{1.000} & \invgradient{0.009} \\
521.wrf & \keygradient{0.717}{40.4/40.5} & \gradient{0.999} & \gradient{1.000} & \gradient{1.000} & \invgradient{0.003} \\
523.xalancbmk & \keygradient{0.437}{14.5/17.2} & \gradient{0.829} & \gradient{0.985} & \gradient{0.657} & \invgradient{0.094} \\
525.x264 & \keygradient{0.246}{8.87/9.66} & \gradient{0.918} & \gradient{0.999} & \gradient{0.997} & \invgradient{0.017} \\
526.blender & \keygradient{0.433}{17.2/17.1} & \gradient{0.859} & \gradient{0.854} & \gradient{0.998} & \invgradient{0.031} \\
527.cam4 & \keygradient{0.549}{24.0/24.2} & \gradient{0.992} & \gradient{1.000} & \gradient{1.000} & \invgradient{0.003} \\
531.deepsjeng & \keygradient{0.116}{6.49/6.50} & \gradient{0.989} & \gradient{0.991} & \gradient{1.000} & \invgradient{0.024} \\
538.imagick & \keygradient{0.139}{7.17/6.97} & \gradient{0.949} & \gradient{0.922} & \gradient{0.354} & \invgradient{0.002} \\
541.leela & \keygradient{0.138}{6.76/6.95} & \gradient{0.973} & \gradient{1.000} & \gradient{0.999} & \invgradient{0.018} \\
544.nab & \keygradient{0.092}{6.04/6.04} & \gradient{0.996} & \gradient{0.997} & \gradient{1.000} & \invgradient{0.015} \\
548.exchange2 & \keygradient{0.165}{7.53/7.54} & \gradient{0.997} & \gradient{0.999} & \gradient{1.000} & \invgradient{0.019} \\
549.fotonik3d & \keygradient{0.169}{7.62/7.64} & \gradient{0.998} & \gradient{1.000} & \gradient{1.000} & \invgradient{0.016} \\
554.roms & \keygradient{0.268}{10.3/10.3} & \gradient{1.000} & \gradient{0.999} & \gradient{1.000} & \invgradient{0.011} \\
557.xz & \keygradient{0.067}{5.57/5.59} & \gradient{0.995} & \gradient{0.999} & \gradient{1.000} & \invgradient{0.039} \\
\midrule
600.perlbench & \keygradient{0.521}{20.5/22.3} & \gradient{0.908} & \gradient{0.986} & \gradient{0.994} & \invgradient{0.046} \\
602.gcc & \keygradient{1.000}{81.1/95.5} & \gradient{0.833} & \gradient{0.982} & \gradient{0.991} & \invgradient{0.098} \\
605.mcf & \keygradient{0.042}{5.19/5.18} & \gradient{0.996} & \gradient{0.994} & \gradient{1.000} & \invgradient{0.032} \\
620.omnetpp & \keygradient{0.344}{13.0/13.0} & \gradient{0.999} & \gradient{0.999} & \gradient{1.000} & \invgradient{0.009} \\
623.xalancbmk & \keygradient{0.440}{14.7/17.4} & \gradient{0.831} & \gradient{0.985} & \gradient{0.658} & \invgradient{0.094} \\
625.x264 & \keygradient{0.253}{9.09/9.86} & \gradient{0.922} & \gradient{0.999} & \gradient{0.997} & \invgradient{0.017} \\
631.deepsjeng & \keygradient{0.127}{6.70/6.71} & \gradient{0.991} & \gradient{0.993} & \gradient{1.000} & \invgradient{0.023} \\
641.leela & \keygradient{0.147}{6.96/7.15} & \gradient{0.974} & \gradient{1.000} & \gradient{0.999} & \invgradient{0.018} \\
648.exchange2 & \keygradient{0.173}{7.71/7.73} & \gradient{0.997} & \gradient{0.999} & \gradient{1.000} & \invgradient{0.019} \\
657.xz & \keygradient{0.108}{6.36/6.34} & \gradient{0.998} & \gradient{0.995} & \gradient{1.000} & \invgradient{0.052} \\
\bottomrule
\end{tabular}
}
\end{table}

\begin{table}[t]
\centering
\footnotesize
\setlength{\tabcolsep}{2pt}
\setlength{\aboverulesep}{0pt}
\setlength{\belowrulesep}{0pt}
\caption{Refrate-to-refspeed conditional-branch direction profile cardinality and fidelity using the same rate binary.}
\label{tab:refrate-refspeed-branch-direction-summary}
\resizebox{\columnwidth}{!}{%
\begin{tabular}{lccccc}
\toprule
Benchmark & KBr R/S & C & A & E & $p$En \\
\midrule
502/602.gcc & \keygradient{1.000}{93.2/95.4} & \gradient{0.970} & \gradient{0.993} & \gradient{0.998} & \invgradient{0.034} \\
505/605.mcf & \keygradient{0.000}{5.00/4.98} & \gradient{0.998} & \gradient{0.994} & \gradient{1.000} & \invgradient{0.018} \\
557/657.xz & \keygradient{0.039}{5.59/5.59} & \gradient{0.998} & \gradient{0.996} & \gradient{1.000} & \invgradient{0.053} \\
\midrule
729/829.abc & \keygradient{0.232}{25.7/9.87} & \gradient{0.993} & \gradient{0.382} & \gradient{1.000} & \invgradient{0.043} \\
734/834.vpr & \keygradient{0.640}{32.0/33.0} & \gradient{0.963} & \gradient{0.992} & \gradient{0.999} & \invgradient{0.009} \\
735/835.gem5 & \keygradient{0.948}{88.5/81.8} & \gradient{0.939} & \gradient{0.867} & \gradient{0.718} & \invgradient{0.077} \\
753/853.ns3 & \keygradient{0.959}{78.8/84.4} & \gradient{0.889} & \gradient{0.952} & \gradient{0.998} & \invgradient{0.018} \\
\bottomrule
\end{tabular}
}
\end{table}

\section{Branch Profiler Implementation Details}
\label{app:branchprof-details}

The profiler intercepts conditional branch directions from VEX \texttt{Ist\_Exit} statements. For each conditional exit, the tool identifies the static branch PC and inserts instrumentation callbacks on both the guarded exit and fall-through paths. Because VEX can represent conditional branches where the exit target equals the fall-through address, the implementation detects this condition and swaps taken and not-taken accounting accordingly. The tool records branch directions in an address-keyed table, alongside a secondary table recording outcomes conditioned on a 4-bit per-thread global branch history. Rather than constructing a predictor model, this metric measures whether recent global control-flow context resolves branch-outcome uncertainty beyond aggregate bias.

Dynamic edge profiling is integrated into the same instrumentation pass. For conditional exits and block terminators with ordinary, call, or return transfer semantics, the tool records dynamic CFG edges from source to destination PCs. If a block terminator is indirect, the tool records the source-to-target distribution. For block exits with jump kind \texttt{Ijk\_Call}, it additionally records dynamic callgraph edges from caller PC to callee PC. Direct targets are resolved at translation time, whereas indirect destinations are passed to callbacks as runtime IR expressions.

All profile state is stored in in-memory Valgrind \texttt{OSetGen} search trees and serialized at process exit as CSV files. The tool emits five profile families, comprising conditional branch counts, 4-bit history-conditioned branch outcomes, indirect target distributions, CFG edges, and callgraph edges.

\section{Overhead Correlations}
\label{app:overhead-details}

The primary determinant of profiling overhead is the dynamic rate of profiled control-flow events per native second. CFG transfers per native second exhibit a Spearman correlation of \(0.946\) with execution slowdown, followed by callgraph transfers at \(0.914\) and conditional branch events at \(0.862\). Static complexity metrics correlate more moderately; CFG edge-key count, branch-key count, and unique BBV count achieve correlations of approximately \(0.60\). Absolute dynamic event totals alone are weaker predictors because they do not account for native execution duration.

This relationship is evident in the highest-overhead workloads, such as 753.ns3, 735.gem5, 714.cpython, 523.xalancbmk, 500.perlbench, and 727.cppcheck. These workloads combine high control-flow event rates per native second with large static key sets, increasing instrumentation callback frequency and search-tree lookup pressure.

\section{Reproducibility Verification}
\label{app:reproducibility-details}

We collected three independent train and refrate profiles for three difficult
CPU2026 workload case studies: 729.abc, 735.gem5, and 777.zstd. We selected
these targeted outliers because they represent distinct, severe control-flow
fidelity gaps; they establish a measurement-noise floor rather than a random
or suite-wide repeatability sample. Across all within-input repeat comparisons
and five profile families, event coverage is at least \(0.99999998\) and
repeated-run TVD is at most \(1.59 \times 10^{-4}\). These bounds are far
below the corresponding train/refrate gaps, whose TVD ranges from \(0.391\) to
\(0.803\).

\section{Downstream Compiler Optimization Diagnostics and Ablations}
\label{app:pgo-diagnostics-ablation}

To understand how profile fidelity gaps translate to compiler optimization decisions, we conducted two complementary investigations: compiler optimization record diagnostics (comparing transformation decisions between Train-PGO and Ref-PGO builds) and an empirical pass ablation study (disabling individual passes during Train-PGO).

\subsection{Compiler Optimization Decision Diagnostics}
\label{app:compiler-diagnostics}

Comparing optimization diagnostics between Train-PGO and Ref-PGO builds (\autoref{tab:compiler-diagnostic-summary}) reveals concrete transformations enabled by matched reference profiles that are missed under training profiles.

\begin{table*}[t]
\footnotesize
\centering
\caption{Compiler optimization diagnostic comparisons between Train-PGO and Ref-PGO builds on AMD EPYC. Ratios are base runtime over PGO runtime.}
\label{tab:compiler-diagnostic-summary}
\begin{tabularx}{\textwidth}{@{}llrrXX@{}}
\toprule
\textbf{Workload} & \textbf{Compiler} & \textbf{Train/Ref} & \textbf{Ref/Ref} & \textbf{Primary Diagnostic Divergence} & \textbf{Compiler Optimization Finding} \\
\midrule
519.lbm & LLVM 23.1 & 0.955 & 1.412 & \texttt{LBM\_performStreamCollideTRT} is vectorized by Ref-PGO (width 2); Train-PGO reports vectorization not beneficial. & Reference profile count is $10\times$ higher ($3.9\times 10^9$ vs. $3.9\times 10^8$), crossing the vectorizer profitability threshold. \\
\addlinespace
782.lbm & LLVM 23.1 & 1.475 & 1.450 & Both Train-PGO and Ref-PGO vectorize \texttt{LBM\_performStreamCollideTRT} and apply identical loop unrolls. & Control: structural optimization decisions are identical across profiles. \\
\addlinespace
777.zstd & LLVM 23.1 & 0.970 & 1.032 & Ref-PGO promotes two indirect calls in \texttt{ZSTD\_compressBlock\_opt\_generic} to \texttt{ZSTD\_btGetAllMatches\_noDict\_3}. & Train-PGO records zero indirect-call promotions at those callsites. \\
\addlinespace
777.zstd & GCC 16.1 & 0.950 & 1.031 & Ref-PGO independently converts the same two \texttt{getAllMatches} indirect-call sites to direct calls. & Cross-compiler confirmation of profile-dependent callsite devirtualization. \\
\addlinespace
735.gem5 & GCC 16.1 & 0.910 & 1.090 & Ref-PGO produces 223 unique successful indirect-call conversions not performed in Train-PGO. & Broad transformation divergence across simulator core, event queues, and memory hierarchy. \\
\addlinespace
538.imagick & GCC 16.1 & 0.997 & 1.044 & Ref-PGO converts two calls in \texttt{magick/resize.c} to direct calls to \texttt{SincFast}. & Image-filter direct conversion is absent under the training profile. \\
\addlinespace
729.abc & GCC 16.1 & 0.949 & 1.034 & Identical direct conversions; Ref-PGO candidates require whole-program LTO. & The collected diagnostics do not isolate one transformation causing this transfer loss. \\
\addlinespace
766.femflow & GCC 16.1 & 0.712 & 0.636 & Interprocedural scalar replacement (.isra.0) generates a scalar stack-copy loop in \texttt{dealii::operator*}. & A compiler regression, not transfer loss: \texttt{-fno-ipa-sra} restores a $1.156\times$ speedup. \\
\bottomrule
\end{tabularx}
\end{table*}

\para{Loop Vectorization in 519.lbm vs. 782.lbm}
The clearest controlled diagnostic occurs in 519.lbm under LLVM 23.1. In 519.lbm, the reference profile records a dynamic execution count of \(3,899,788,707\) at the primary computational kernel in \texttt{LBM\_performStreamCollideTRT} (\texttt{lbm.c:275}), whereas the training profile records \(389,978,871\). This tenfold profile magnitude difference crosses LLVM's cost-model profitability threshold. LLVM vectorizes the loop with vector width 2 under Ref-PGO, but marks vectorization as not beneficial under Train-PGO. This directly explains the massive runtime gap between Train/Ref (\(0.955\)) and Ref/Ref (\(1.412\)). In CPU2026 782.lbm, both profiles cross the vectorization threshold, producing identical vectorization and loop unrolling decisions that match their nearly identical runtime ratios (\(1.475\) vs. \(1.450\)).

\para{Indirect-Call Promotion in 777.zstd}
In 777.zstd, LLVM Ref-PGO performs profile-guided indirect-call promotion at two critical sites in \texttt{ZSTD\_compressBlock\_opt\_generic} (\texttt{zstd\_opt.c:1123} and \texttt{1275}), converting polymorphic calls directly to \texttt{ZSTD\_btGetAllMatches\_noDict\_3}. The Train-PGO LLVM build records zero promotions at these locations. GCC 16.1 independently confirms this behavior, performing Ref-PGO-only direct conversions at the exact same two \texttt{getAllMatches} locations. This cross-compiler alignment provides direct evidence that missing target event mass in training profiles prevents devirtualization of hot compression routines.

\para{Broad Indirect Conversion Surface in 735.gem5}
In the 735.gem5 benchmark, GCC Ref-PGO produces 1,830 successful indirect-call conversion diagnostics across 474 unique source locations, compared to 1,347 diagnostics across 274 locations in Train-PGO. After normalizing compiler-generated identifiers, Ref-PGO performs 223 unique conversions distributed across the application event loop, cache subsystem, \texttt{pybind11}, and C++ call wrappers, whereas Train-PGO produces only one unique conversion. This broad shift reflects the multi-faceted execution path of the full reference workload.

\para{Compiler-Specific Baseline Regression in 766.femflow}
\label{app:femflow-ipa-sra}
While 766.femflow exhibits low runtime ratios under upstream GCC 16.1 in \autoref{tab:pgo-runtime-ratios}, detailed investigation demonstrates that this degradation is a compiler-specific optimization regression rather than an input profile transfer failure. The issue has been reported to GCC as PR128022 \cite{gcc-pr128022}. Evaluated on the x86-64 AMD EPYC 9965 platform with standard two-pass PGO compilation, base runtime is \(21.8\)~s on train and \(204\)~s on refrate, whereas standard train-PGO increases execution times to \(32.8\)~s (\(0.67\times\)) and \(287\)~s (\(0.71\times\)).

The matched-profile oracle upper bound rules out training-input misrepresentation. A reference-trained GCC PGO binary executes in \(321\)~s on refrate, yielding a Ref/Ref ratio of \(0.64\times\), performing worse than the train-profile binary. This confirms that the slowdown represents an intrinsic compiler regression relative to \texttt{-O3} rather than a profile transfer gap. This finding is reinforced by independent control-flow metrics, where 766.femflow achieves perfect branch-target event coverage (\(E=1.000\)) and a minimal target-distribution TVD of \(0.033\). Furthermore, LLVM 23.1 serves as an architectural control, achieving consistent \(1.036\times\) speedups across all three profiling configurations on the same AMD platform.

Profiling with \texttt{perf} on the train workload localizes the performance loss in GCC. The standard Train-PGO binary spends \(31.6\%\) of sampled cycles in an internal interprocedural scalar replacement (\texttt{.isra.0}) clone of \texttt{dealii::operator*} for \texttt{VectorizedArray<double,8>}, compared to only \(1.9\%\) in the baseline helper. Disassembly reveals that the baseline helper broadcasts the scalar and executes four packed-double \texttt{mulpd} SIMD instructions across the eight vector lanes. In contrast, the PGO-generated clone aligns a stack buffer, copies the vector elements, executes a scalar loop of eight sequential \texttt{mulsd} instructions, and copies the result back to memory. Static binary analysis reveals eight packed SIMD instances and zero scalar instances in the baseline binary, compared to three packed and thirteen scalar instances in Train-PGO, and two packed and fourteen scalar instances in Ref-PGO.

To test whether interprocedural scalar replacement causes the vectorization failure, we recompiled the PGO binary while disabling this pass during profile use (\texttt{-fprofile-use -fno-ipa-sra}). This modification eliminates the \texttt{.isra.0} hotspot from the profile histogram, reducing scalar-times-vector execution to \(0.3\%\) of samples. Execution time drops to \(19.5\)~s on train (\(1.123\times\)) and \(177\)~s on refrate (\(1.156\times\)), converting a severe slowdown into a substantial speedup. As a negative control, disabling interprocedural constant-propagation cloning (\texttt{-fno-ipa-cp-clone}) leaves the scalar clone at \(31.9\%\) of sampled cycles with unchanged regression ratios (\(0.67\times\) and \(0.71\times\)). These ablations confirm that the IPA-SRA pass prevents vectorization under profile guidance. Consequently, 766.femflow serves as a vital scope boundary. High control-flow coverage and low distributional distance indicate low input-transfer risk, but cannot protect against compiler-internal regressions that override vectorization.

\subsection{Optimization Transformation Ablation Study}
\label{app:pgo-ablation}

To determine whether these transfer regressions can be relieved by selectively disabling individual profile-guided compiler passes, we conducted an ablation study across four major outlier workloads (538.imagick, 729.abc, 735.gem5, and 777.zstd) as well as the 766.femflow baseline regression. For each benchmark, we built Train-PGO binaries on AMD EPYC using GCC 16.1 while selectively disabling candidate passes.

\autoref{tab:pgo-ablation-results} details reference input execution times across all eighteen configurations.

\begin{table*}[t]
\footnotesize
\centering
\caption{Ablation evaluation of individual compiler optimization transformations during Train-PGO compilation on AMD EPYC using GCC 16.1. Execution times are measured in seconds on the reference input. \(\Delta_{\mathrm{TrainPGO}}\) is the percentage runtime difference relative to standard Train-PGO; negative values indicate performance recovery.}
\label{tab:pgo-ablation-results}
\begin{tabularx}{\textwidth}{@{}lXrrrrr@{}}
\toprule
\textbf{Workload} & \textbf{Disabled Transformation} & \textbf{Base -O3} & \textbf{Train-PGO} & \textbf{Ablation} & \textbf{\(\Delta_{\mathrm{TrainPGO}}\) (\%)} & \textbf{\(\Delta_{\mathrm{-O3}}\) (\%)} \\
\midrule
538.imagick & Indirect devirt. \& ICF (\texttt{-fno-devirtualize -fno-ipa-icf}) & 254.47 & 255.22 & 260.76 & +2.17 & +2.47 \\
 & Hot/cold partitioning (\texttt{-fno-reorder-blocks-and-partition}) & 254.47 & 255.22 & 343.71 & +34.68 & +35.07 \\
 & Hot-block inlining (\texttt{--param hot-bb-count-fraction=0}) & 254.47 & 255.22 & 342.09 & +34.04 & +34.43 \\
 & Loop unrolling \& peeling (\texttt{-fno-unroll-loops -fno-peel-loops}) & 254.47 & 255.22 & 255.56 & +0.14 & +0.43 \\
\midrule
729.abc & Indirect devirt. \& ICF (\texttt{-fno-devirtualize -fno-ipa-icf}) & 126.78 & 133.62 & 134.57 & +0.71 & +6.15 \\
 & Hot/cold partitioning (\texttt{-fno-reorder-blocks-and-partition}) & 126.78 & 133.62 & 134.86 & +0.92 & +6.37 \\
 & Hot-block inlining (\texttt{--param hot-bb-count-fraction=0}) & 126.78 & 133.62 & 147.95 & +10.72 & +16.70 \\
 & Loop unrolling \& peeling (\texttt{-fno-unroll-loops -fno-peel-loops}) & 126.78 & 133.62 & 135.31 & +1.26 & +6.73 \\
\midrule
735.gem5 & Indirect devirt. \& ICF (\texttt{-fno-devirtualize -fno-ipa-icf}) & 107.42 & 118.00 & 118.50 & +0.42 & +10.31 \\
 & Hot/cold partitioning (\texttt{-fno-reorder-blocks-and-partition}) & 107.42 & 118.00 & 118.44 & +0.38 & +10.26 \\
 & Hot-block inlining (\texttt{--param hot-bb-count-fraction=0}) & 107.42 & 118.00 & 126.04 & +6.81 & +17.33 \\
 & Loop unrolling \& peeling (\texttt{-fno-unroll-loops -fno-peel-loops}) & 107.42 & 118.00 & 116.50 & \textbf{-1.27} & +8.45 \\
\midrule
777.zstd & Indirect devirt. \& ICF (\texttt{-fno-devirtualize -fno-ipa-icf}) & 168.51 & 177.30 & 176.16 & \textbf{-0.64} & +4.54 \\
 & Hot/cold partitioning (\texttt{-fno-reorder-blocks-and-partition}) & 168.51 & 177.30 & 176.10 & \textbf{-0.67} & +4.50 \\
 & Hot-block inlining (\texttt{--param hot-bb-count-fraction=0}) & 168.51 & 177.30 & 198.21 & +11.79 & +17.62 \\
 & Loop unrolling \& peeling (\texttt{-fno-unroll-loops -fno-peel-loops}) & 168.51 & 177.30 & 180.64 & +1.88 & +7.20 \\
\midrule
766.femflow & Interprocedural scalar replacement (\texttt{-fno-ipa-sra}) & 204.00 & 286.60 & 177.00 & \textbf{-38.24} & \textbf{-13.23} \\
 & Interprocedural CP cloning (\texttt{-fno-ipa-cp-clone}) & 204.00 & 286.60 & 286.60 & +0.00 & +40.49 \\
\bottomrule
\end{tabularx}
\end{table*}

\para{Global Optimization Coupling}
Disabling core profile-guided transformations like hot-block inlining or hot/cold block partitioning produces massive additional slowdowns across all workloads. In 538.imagick, disabling partitioning or inlining degrades execution time by over \(34\%\), while in 777.zstd and 729.abc, disabling inlining increases runtime by \(11.8\%\) and \(10.7\%\). These results demonstrate that the compiler fundamentally relies on profile guidance for essential optimizations, and that transfer regressions cannot be cured by selectively disabling global passes.

\para{Loop Unrolling Root Cause in 735.gem5}
The only configuration that recovered performance was disabling profile-guided loop unrolling and peeling in 735.gem5, which yielded a \(1.27\%\) performance recovery, reclaiming roughly one-fifth of the transfer loss. In 735.gem5, the training workload exercises a restricted subset of the application, leaving major architectural subsystems dormant. The profiler over-weights inner loops within the active sub-component, leading the compiler to aggressively unroll and peel loops that do not dominate full reference execution. During the reference run, the bloated loop bodies expand code size, increasing instruction-cache pressure and front-end fetch stalls across the primary event loop.

\para{Pervasive Control-Flow Topology Mismatch}
In workloads like 729.abc and 538.imagick, individual ablations produce negligible change. In these applications, the underlying dynamic callgraph and CFG topologies diverge fundamentally between training and reference executions. Consequently, the compiler's entire optimization plan---spanning register allocation, function placement, and branch alignment\allowbreak---is oriented around execution paths that do not match reference requirements.

\subsection{Experimental Reproduction Instructions}
\label{app:reproduction-instructions}

To enable independent reproduction of the compiler diagnostics and ablation experiments, this subsection details the exact compiler invocation flags and SPEC harness configurations.

\para{Recipe A: Compiler Optimization Diagnostic Dumps}
To collect and compare optimization decisions between Train-PGO and Ref-PGO builds, add diagnostic logging flags during the profile-use compilation step.

For GCC 16.1, compile with optimization info logging enabled:
\begin{Verbatim}[fontsize=\scriptsize]
# Train-PGO build with optimization dump
gcc -O3 -fprofile-use=train.gcda -fopt-info-all=opt_train.txt <src_files>

# Ref-PGO build with optimization dump
gcc -O3 -fprofile-use=ref.gcda -fopt-info-all=opt_ref.txt <src_files>

# Compare optimization differences
diff -u opt_train.txt opt_ref.txt > pgo_pass_diff.txt
\end{Verbatim}
Filter \texttt{pgo\_pass\_diff.txt} for keywords such as \texttt{indirect call}, \texttt{inlined}, \texttt{loop vectorized}, and \texttt{cold partition}.

For LLVM 23.1, compile with optimization records and remark diagnostics enabled:
\begin{Verbatim}[fontsize=\scriptsize]
# Generate YAML optimization records and compiler remarks
clang -O3 -fprofile-use=train.profdata -fsave-optimization-record \
      -Rpass="inline|pgo|indirect-call-promotion" \
      -Rpass-missed="inline|pgo" \
      -Rpass-analysis="inline|pgo" <src_files>
\end{Verbatim}

\para{Recipe B: Optimization Feature Ablations}
To isolate individual profile-guided compiler transformations during Train-PGO compilation, configure the SPEC harness with targeted flags in the benchmark configuration file (\texttt{.cfg}):

\begin{itemize}[leftmargin=10pt]
\item \textbf{Experiment 1 (Disable Indirect Devirtualization and ICF):}
Set \texttt{OPTIMIZE} to \texttt{-fno-devirtualize} \texttt{-fno-ipa-icf} in both pass 1 and pass 2 (or in \texttt{PASS2\_FLAGS}).
\item \textbf{Experiment 2 (Disable Hot/Cold Partitioning):}
Set \texttt{PASS2\_FLAGS} to \texttt{-fno-reorder-blocks-and-partition}.
\item \textbf{Experiment 3 (Disable Hot-Block PGO Inlining):}
Set \texttt{PASS2\_FLAGS} to \texttt{-{}-param} \texttt{hot-bb-count-fraction=0}.
\item \textbf{Experiment 4 (Disable Loop Unrolling/Peeling):}
Set \texttt{PASS2\_FLAGS} to \texttt{-fno-unroll-loops} \texttt{-fno-peel-loops}.
\end{itemize}

Execute the benchmark under the standard SPEC rate harness across three iterations:
\begin{Verbatim}[fontsize=\scriptsize]
runcpu --config=<config_file>.cfg --action=run --copies=1 \
       --iterations=3 --noreportable <benchmark_name>
\end{Verbatim}

\section{Statistical Methodology and Interpretive Guide for Profile Correlations}
\label{app:statistical-methodology}

This section details the statistical formulations, interpretive guide, and methodological takeaways governing the correlation analysis between control-flow profile event mass and downstream PGO transfer in \autoref{sec:pgo-coverage-correlation} and \autoref{tab:pgo-profile-correlations}.

\subsection{What \autoref{tab:pgo-profile-correlations} Compares}

Each row in \autoref{tab:pgo-profile-correlations} evaluates the relationship between two fundamental variables across \(n\) benchmark executions:
\begin{itemize}[leftmargin=11pt]
\item \textbf{Missing Profile Event Mass (\(X = 1 - E\)).} Quantifies the fraction of dynamic reference execution events unobserved during the training run. A value of \(0.0\) indicates complete profile event coverage, while \(1.0\) indicates that the training profile missed all dynamic reference events.
\item \textbf{PGO Transfer Gap (\(Y = 100 \times (\mathrm{Ref/Ref} - \mathrm{Train/Ref})\)).} Measures the percentage runtime speedup forfeited by compiling under the training profile instead of an ideal reference-trained oracle profile.
\end{itemize}

\subsection{Interpretive Guide to Statistical Metrics}

To evaluate this relationship across different compiler heuristics, \autoref{tab:pgo-profile-correlations} reports four complementary statistical measures:

\begin{enumerate}[leftmargin=14pt]
\item \textbf{Pearson Correlation (\(r\)).} Measures the strength and direction of a straight-line linear relationship between missing profile mass and performance loss. For GCC, \(r=0.72\) to \(0.76\), demonstrating a strong linear association between missing profile events and transfer loss. For LLVM, linear \(r=0.15\) to \(0.22\) is weaker because LLVM's cost models employ discrete threshold cutoffs rather than continuous linear weighting.
\item \textbf{95\% Confidence Interval (Fisher's \(z\)-Transform).} Accounts for sample size (\(n=47\) or \(n=45\)) and bounded correlation skew by mapping \(r\) to an unbounded normal distribution via \(z = \operatorname{artanh}(r)\). For GCC branch targets, the interval \([0.609, 0.861]\) is strictly above zero. For LLVM, the interval crosses zero due to leverage points from threshold-sensitive workloads.
\item \textbf{Spearman Rank Correlation (\(\mathrm{Rank}~r\)).} Evaluates monotonic ordering based on relative benchmark rankings rather than raw linear values, making it robust against step-function thresholds and extreme outliers. While LLVM exhibits low linear correlation, its rank correlation is strong (\(\mathrm{Rank}~r = 0.497\) to \(0.640\)), comparable to GCC (\(\mathrm{Rank}~r = 0.428\) to \(0.584\)). This indicates that missing control-flow mass is strongly associated with the largest PGO transfer gaps across both compiler ecosystems, providing a practical screening signal when interpreted alongside distributional distance.
\item \textbf{Coefficient of Determination (\(R^2\)).} Quantifies the proportion of total variance in the PGO transfer gap that is explained by the linear fit of missing profile mass. In GCC, missing control-flow mass explains \(52\%\) to \(58\%\) of the total variance across all 47 benchmarks, with the remaining variance governed by microarchitectural factors such as cache misses, prefetching, and instruction mix.
\end{enumerate}

\subsection{Formal Mathematical Formulations}

Let \(n\) denote the sample size. For each benchmark \(i \in \{1, \dots,\allowbreak n\}\), define \(x_i = 1 - E_i\) and \(y_i = 100(\mathrm{Ref/Ref}_i - \mathrm{Train/Ref}_i)\). The Pearson correlation coefficient is
\begin{equation}
  r = \frac{\sum_{i=1}^n (x_i - \bar{x})(y_i - \bar{y})}{\sqrt{\sum_{i=1}^n (x_i - \bar{x})^2 \sum_{i=1}^n (y_i - \bar{y})^2}}.
\end{equation}
Applying Fisher's \(z\)-transformation,
\begin{equation}
  z = \operatorname{artanh}(r) = \frac{1}{2} \ln \left( \frac{1+r}{1-r} \right),
  \qquad
  \mathrm{SE}_z = \frac{1}{\sqrt{n-3}},
\end{equation}
the two-sided \(95\%\) confidence bounds are
\begin{equation}
  r_{\mathrm{lower}} = \tanh(z - 1.96 \cdot \mathrm{SE}_z),
  \qquad
  r_{\mathrm{upper}} = \tanh(z + 1.96 \cdot \mathrm{SE}_z).
\end{equation}
Let \(R(x_i)\) and \(R(y_i)\) be the fractional ranks of \(x_i\) and \(y_i\). The Spearman rank correlation is
\begin{equation}
  r_s = \frac{\sum_{i=1}^n (R(x_i) - \bar{R}_x)(R(y_i) - \bar{R}_y)}{\sqrt{\sum_{i=1}^n (R(x_i) - \bar{R}_x)^2 \sum_{i=1}^n (R(y_i) - \bar{R}_y)^2}}.
\end{equation}

\subsection{Methodological Takeaways}

Three overarching takeaways emerge from this statistical analysis:
\begin{itemize}[leftmargin=11pt]
\item In \textbf{GCC}, missing control-flow event mass has a strong linear association with PGO transfer loss (\(r=0.72\) to \(0.76\), \(R^2=52\%\) to \(58\%\)).
\item In \textbf{LLVM}, missing profile mass strongly orders the worst-affected benchmarks (\(\mathrm{Rank}~r \approx 0.64\)), but discrete optimization cost thresholds produce step-function runtime drops that weaken a simple straight-line fit.
\item Across both compilers, \textbf{control-flow fidelity provides a statistically supported risk signal} for PGO transfer loss. While \(95\%\) dynamic event coverage serves as a conservative empirical screening heuristic in this corpus, coverage must be assessed jointly with distributional evidence (\(\mathrm{TVD}\) and cosine similarity); no coverage threshold in this study certifies a reduced workload or guarantees the absence of PGO regression.
\end{itemize}

\section{Paired-Execution BBV Visualizations}
\label{app:bbv-visualizations}

\autoref{fig:bbv_perf1}, \autoref{fig:bbv_perf4}, and \autoref{fig:bbv_refrate_refspeed} provide a visual complement to the aggregate BBV fidelity metrics in the main paper. Each plot concatenates training intervals before reference intervals in retired-instruction order, separated by a red boundary marker (the thin white gap around it is not data); diagonal quadrants show within-input recurrence and off-diagonal quadrants show cross-input similarity.

Colors encode pairwise BBV distance (\autoref{app:metric-definitions}), where lighter cells indicate closer interval mixtures and darker cells indicate greater divergence. These plots show whether a mismatch is localized to a phase or persists across execution, serving as interpretive aids alongside the quantitative fidelity metrics in the main paper.


\begin{figure*}[t]
    \centering 
    \caption{BBV Recurrence between train and single-threaded refrate/refspeed, SPEC CPU 2026}
    \label{fig:bbv_perf1}
    
    \begin{tabular}{@{} p{0.32\textwidth} p{0.32\textwidth} p{0.32\textwidth} @{}}

        \\[+10pt]
        \begin{subfigure}[t]{\linewidth}
            \includegraphics[width=\linewidth]{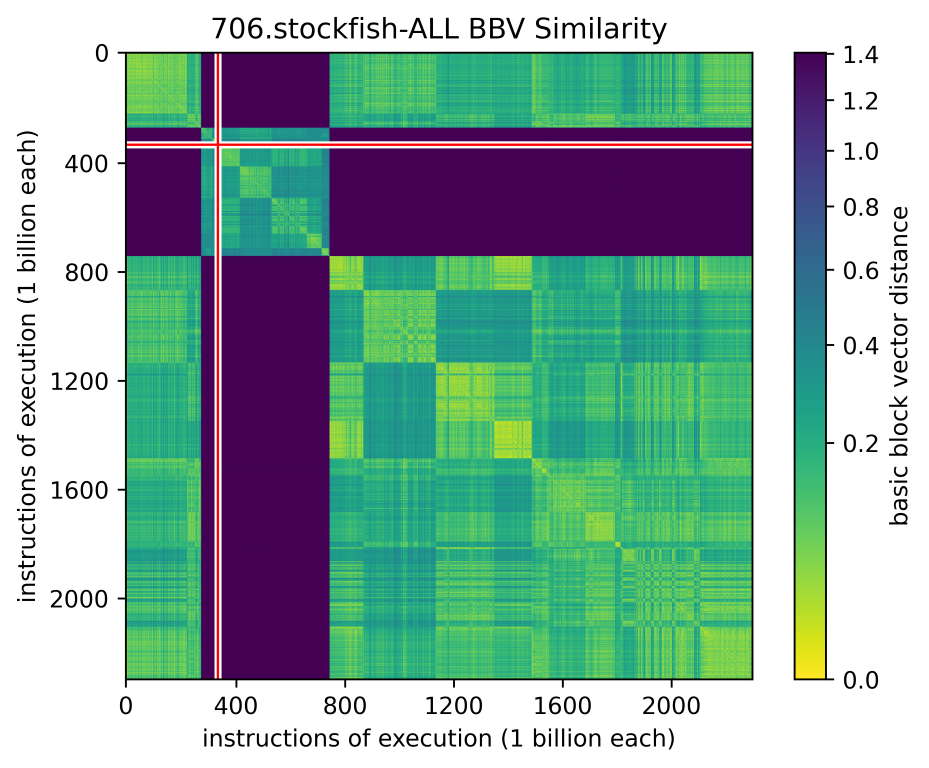}
            \label{fig:bbv_706}
        \end{subfigure}
        &
        \begin{subfigure}[t]{\linewidth}
            \includegraphics[width=\linewidth]{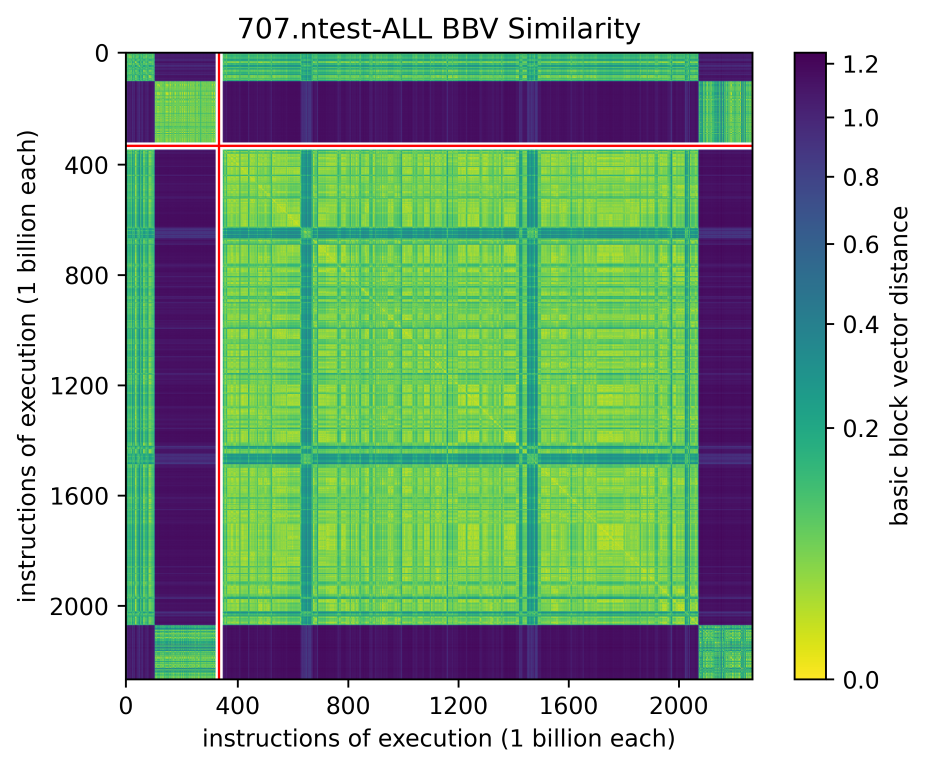}
            \label{fig:bbv_707}
        \end{subfigure}
        &
        \begin{subfigure}[t]{\linewidth}
            \includegraphics[width=\linewidth]{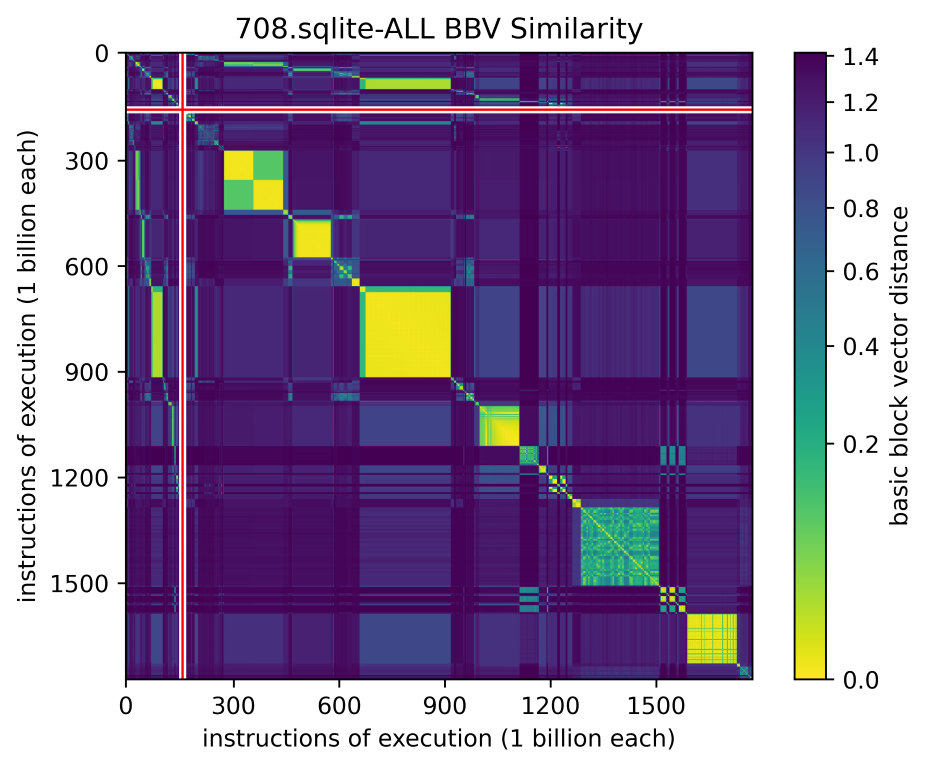}
            \label{fig:bbv_708}
        \end{subfigure}
        \\[+5pt]

        \begin{subfigure}[t]{\linewidth}
            \includegraphics[width=\linewidth]{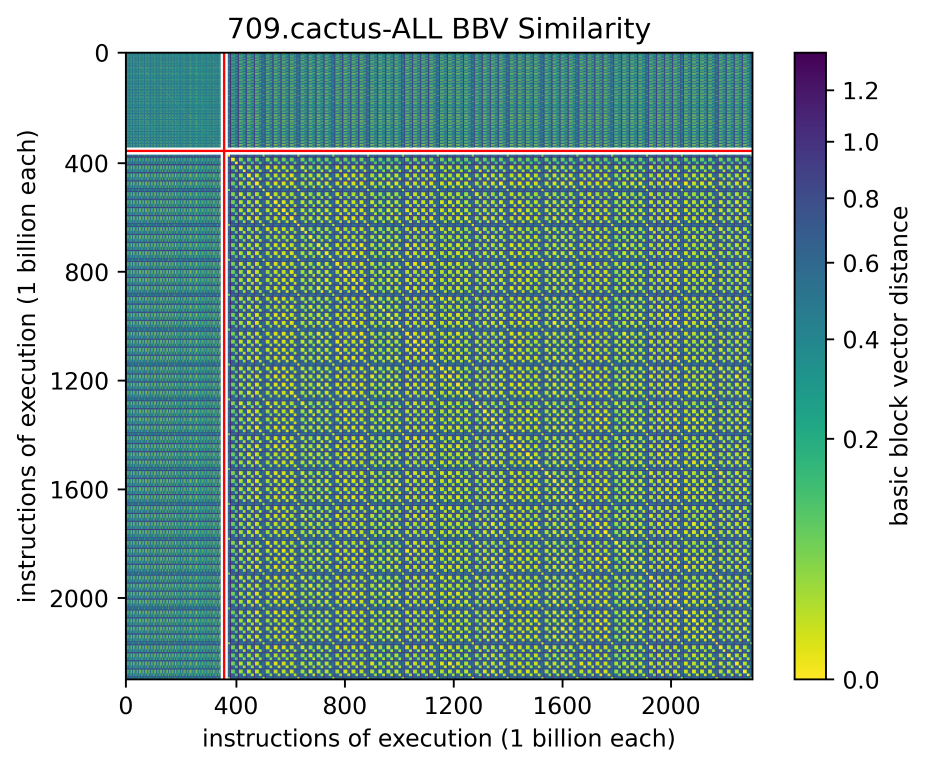}
            \label{fig:bbv_709}
        \end{subfigure}
        &
        \begin{subfigure}[t]{\linewidth}
            \includegraphics[width=\linewidth]{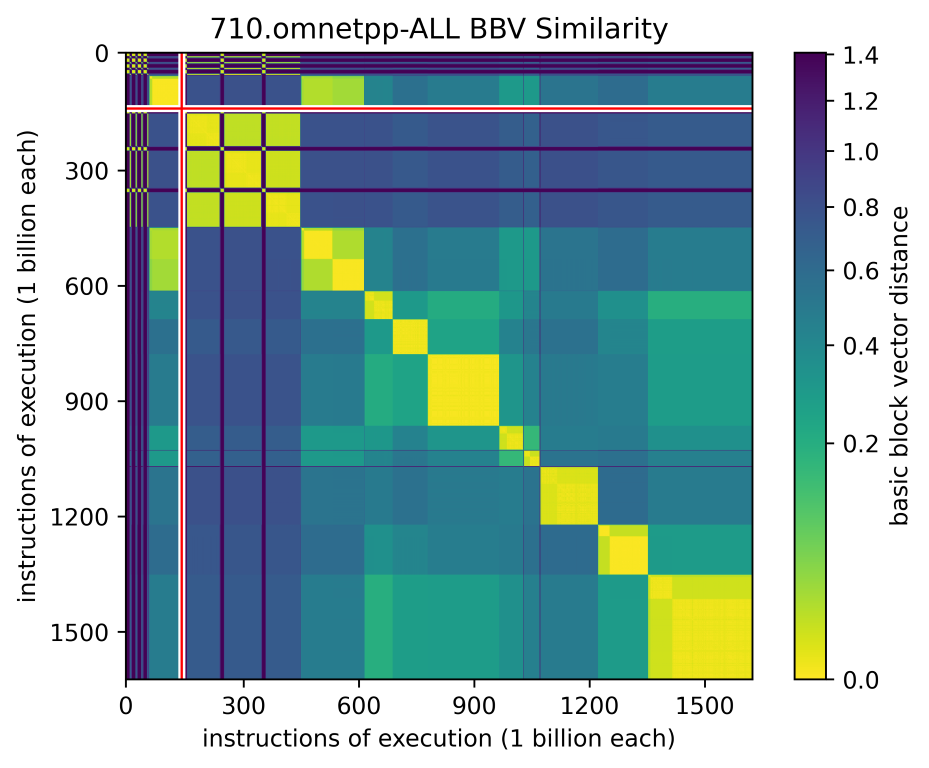}
            \label{fig:bbv_710}
        \end{subfigure}
        &
        \begin{subfigure}[t]{\linewidth}
            \includegraphics[width=\linewidth]{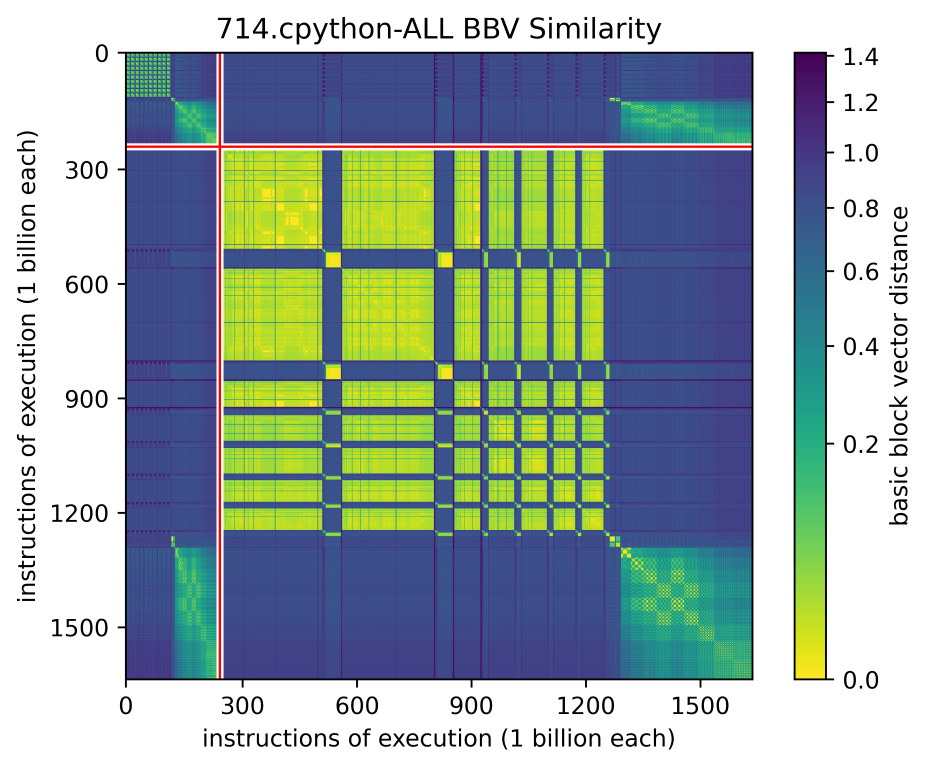}
            \label{fig:bbv_714}
        \end{subfigure}
        \\[+5pt]
        
        \begin{subfigure}[t]{\linewidth}
            \includegraphics[width=\linewidth]{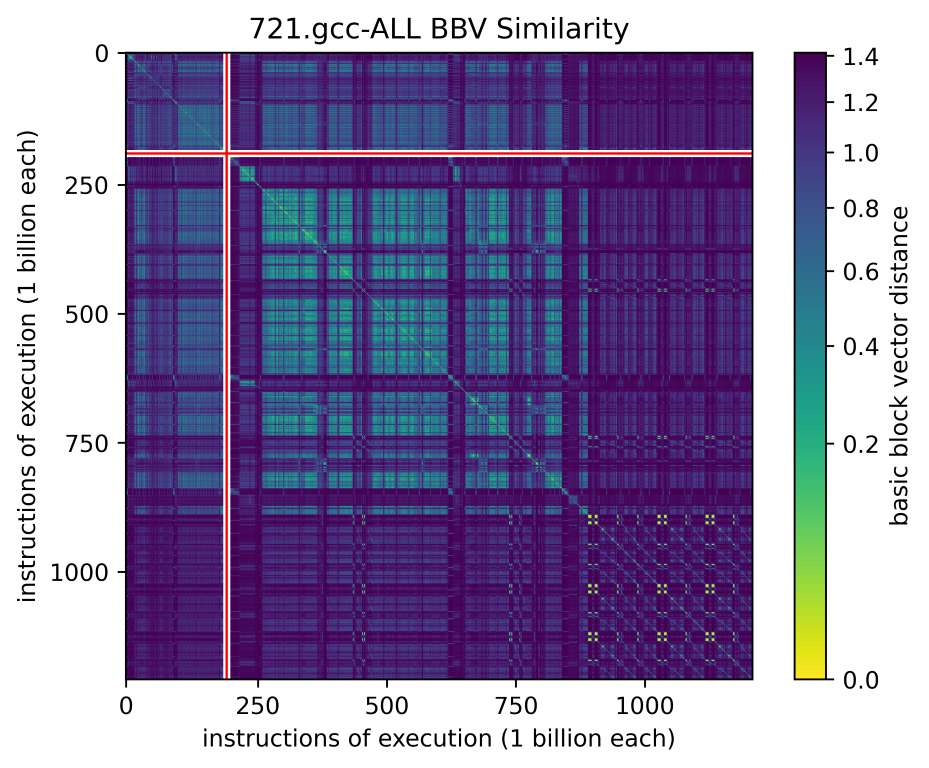}
            \label{fig:bbv_721}
        \end{subfigure}
        &
        \begin{subfigure}[t]{\linewidth}
            \includegraphics[width=\linewidth]{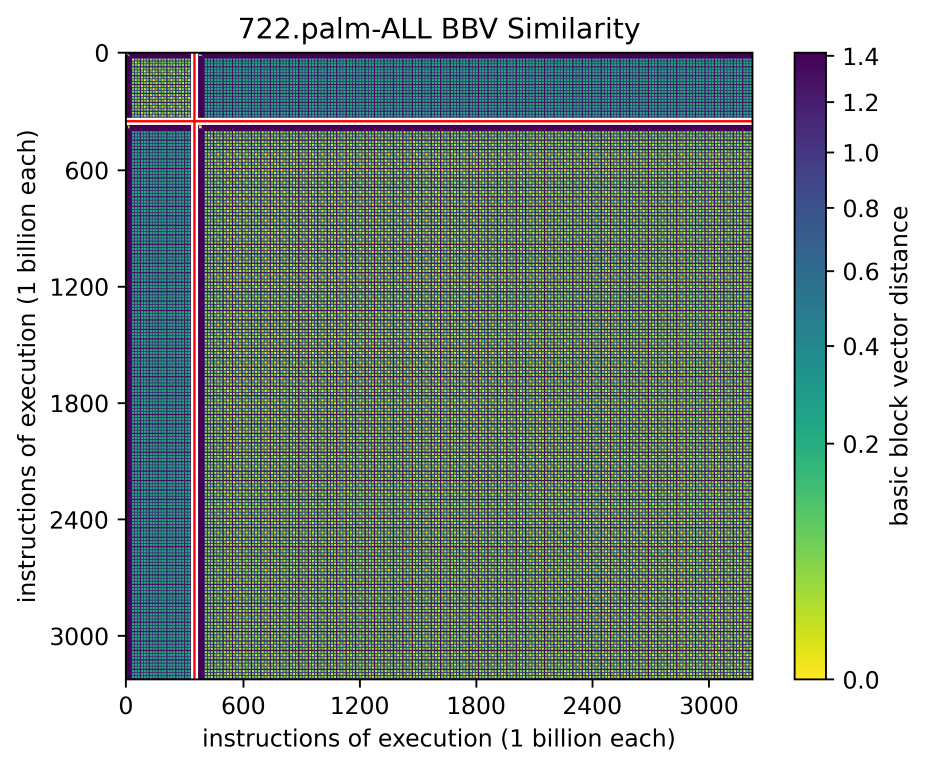}
            \label{fig:bbv_722}
        \end{subfigure}
        &
        \begin{subfigure}[t]{\linewidth}
            \includegraphics[width=\linewidth]{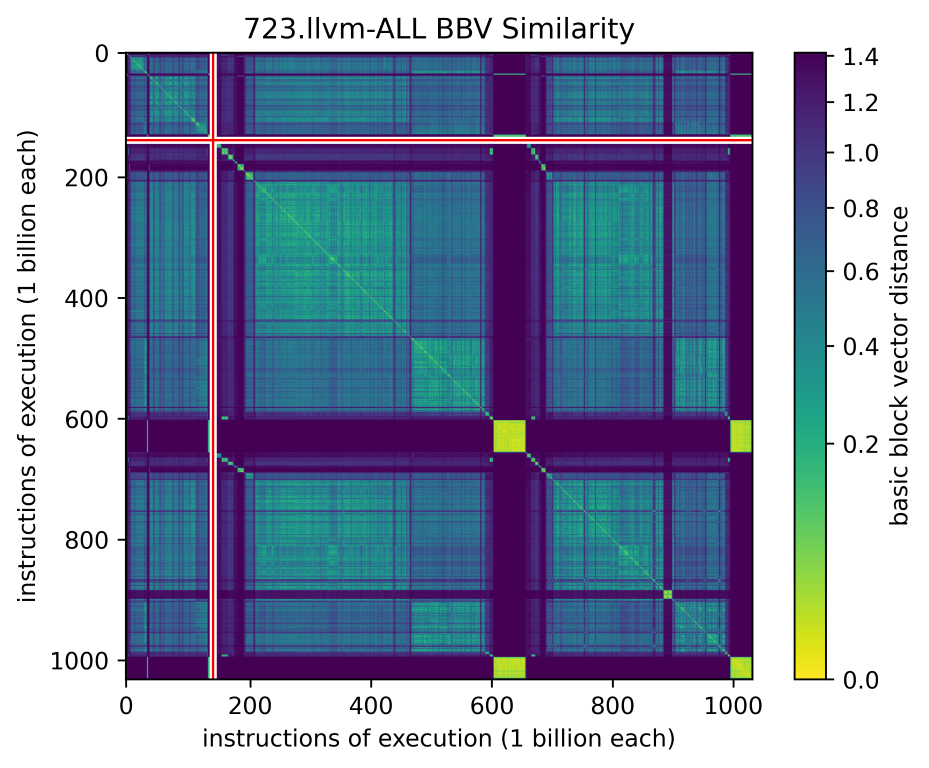}
            \label{fig:bbv_723}
        \end{subfigure}
        \\[+5pt]
        
        \begin{subfigure}[t]{\linewidth}
            \includegraphics[width=\linewidth]{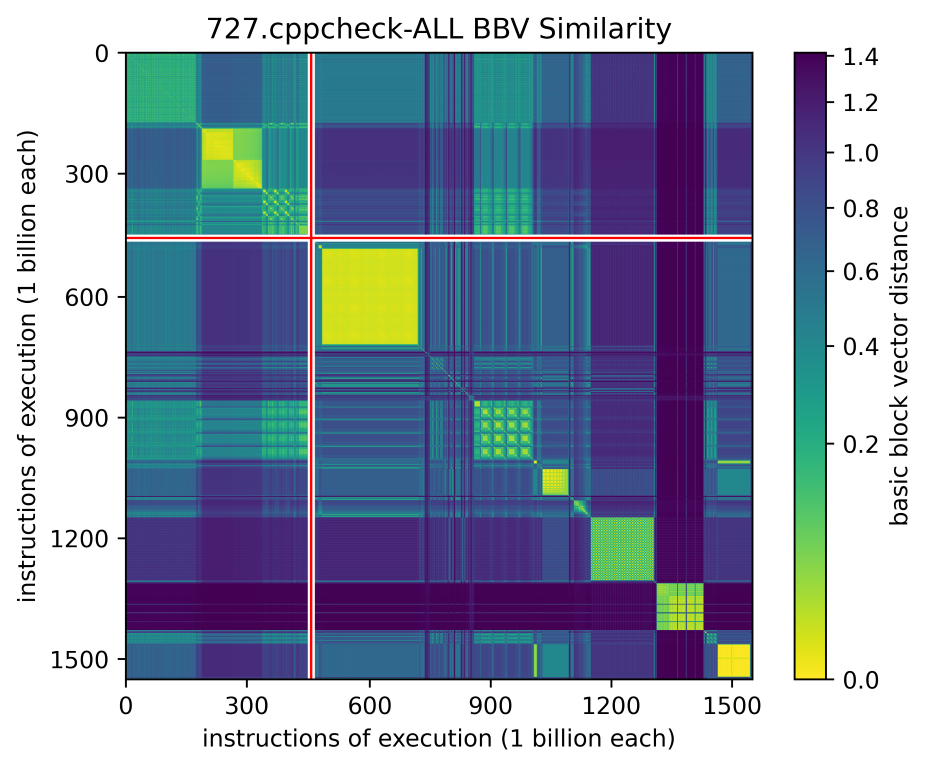}
            \label{fig:bbv_727}
        \end{subfigure}
        &
        \begin{subfigure}[t]{\linewidth}
            \includegraphics[width=\linewidth]{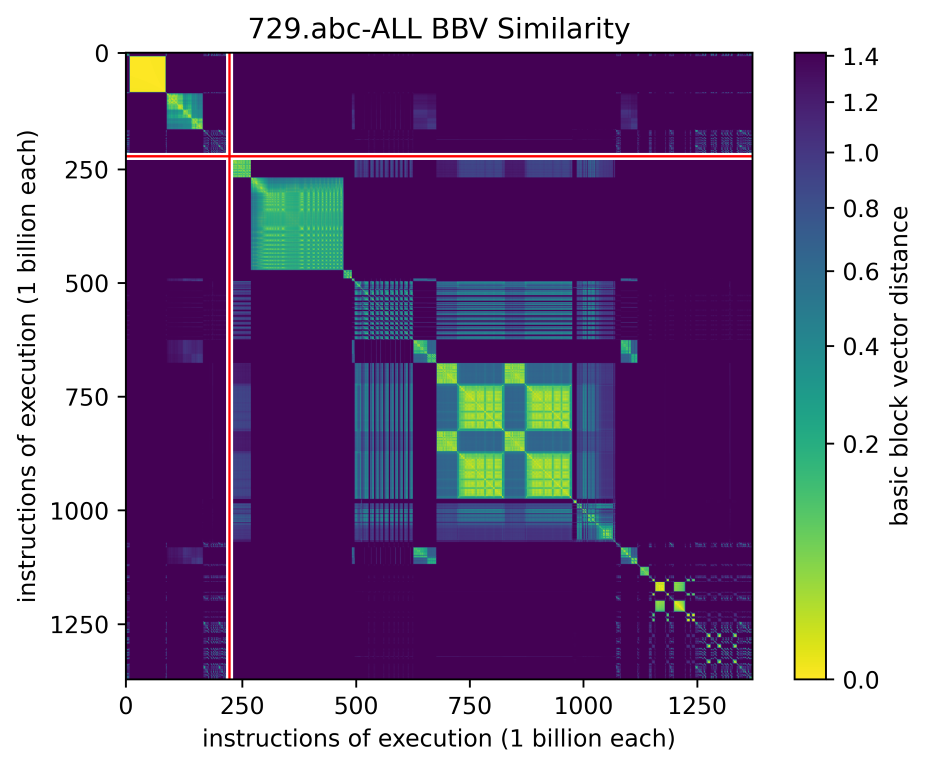}
            \label{fig:bbv_729}
        \end{subfigure}
        &
        \begin{subfigure}[t]{\linewidth}
            \includegraphics[width=\linewidth]{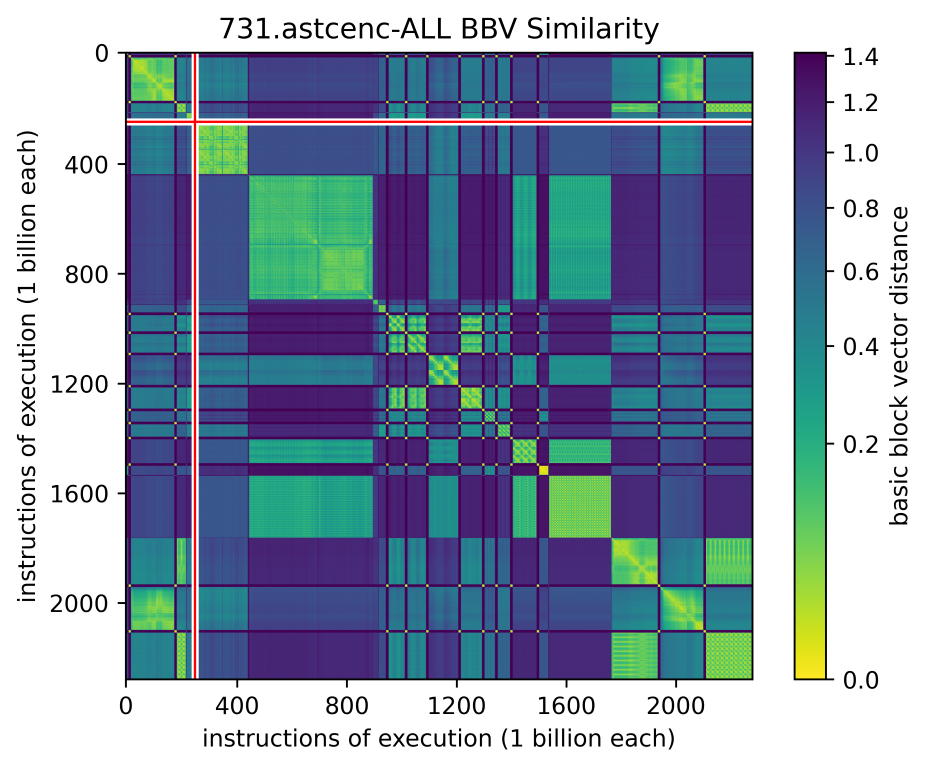}
            \label{fig:bbv_731}
        \end{subfigure}
        \\[+5pt]
    \end{tabular} 
    \Description{Grid of basic-block-vector (BBV) recurrence matrices for SPEC CPU2026 benchmarks. Each panel plots Euclidean BBV distance between train and reference execution intervals, with a boundary marker separating the train and reference runs.}
\end{figure*}

\begin{figure*}[t]
    \centering 
    \ContinuedFloat
    \label{fig:bbv_perf2}
    \begin{tabularx}{\textwidth}{@{} *{3}{C} @{}}

        \begin{subfigure}[b]{\linewidth}
            \includegraphics[width=\linewidth]{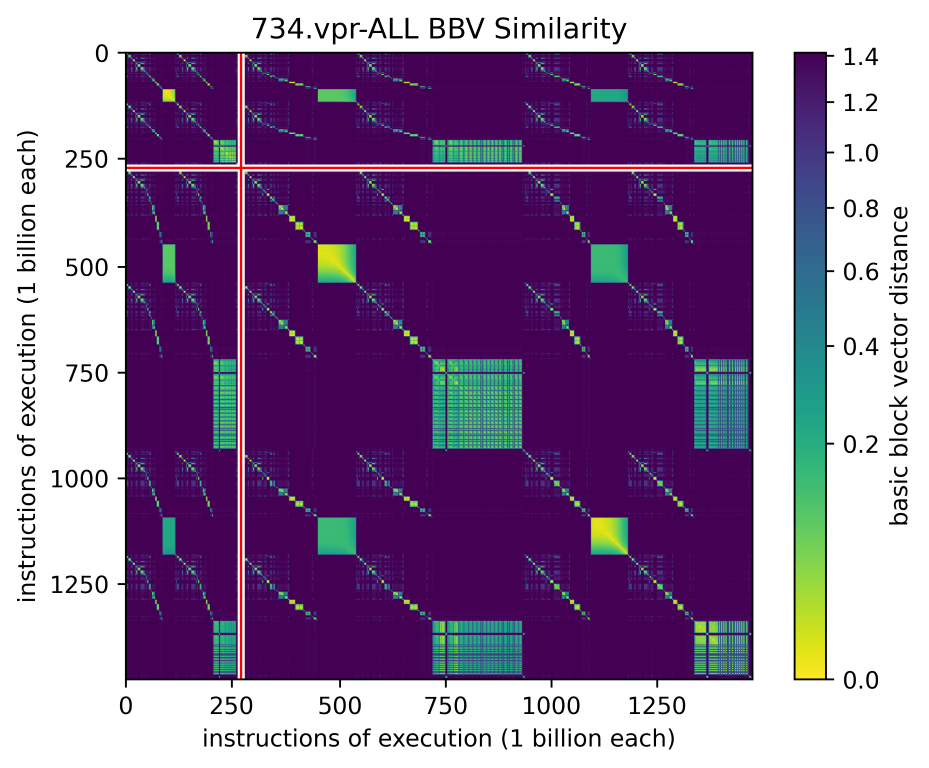}
            \label{fig:bbv_734}
        \end{subfigure}
        &
        \begin{subfigure}[b]{\linewidth}
            \includegraphics[width=\linewidth]{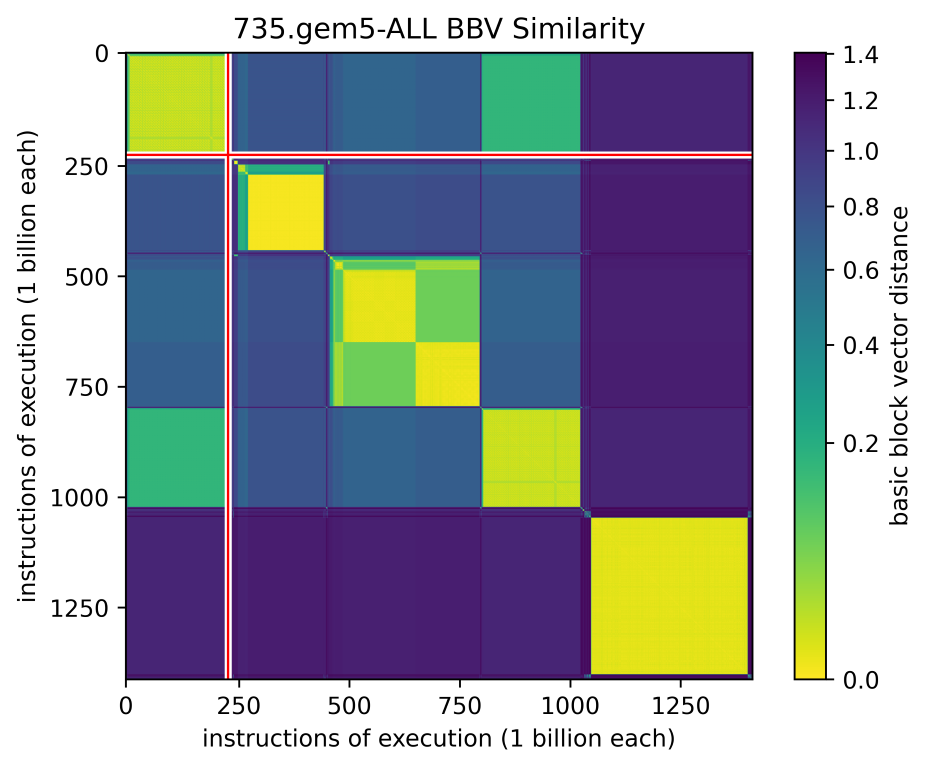}
            \label{fig:bbv_735}
        \end{subfigure}
        &
        \begin{subfigure}[b]{\linewidth}
            \includegraphics[width=\linewidth]{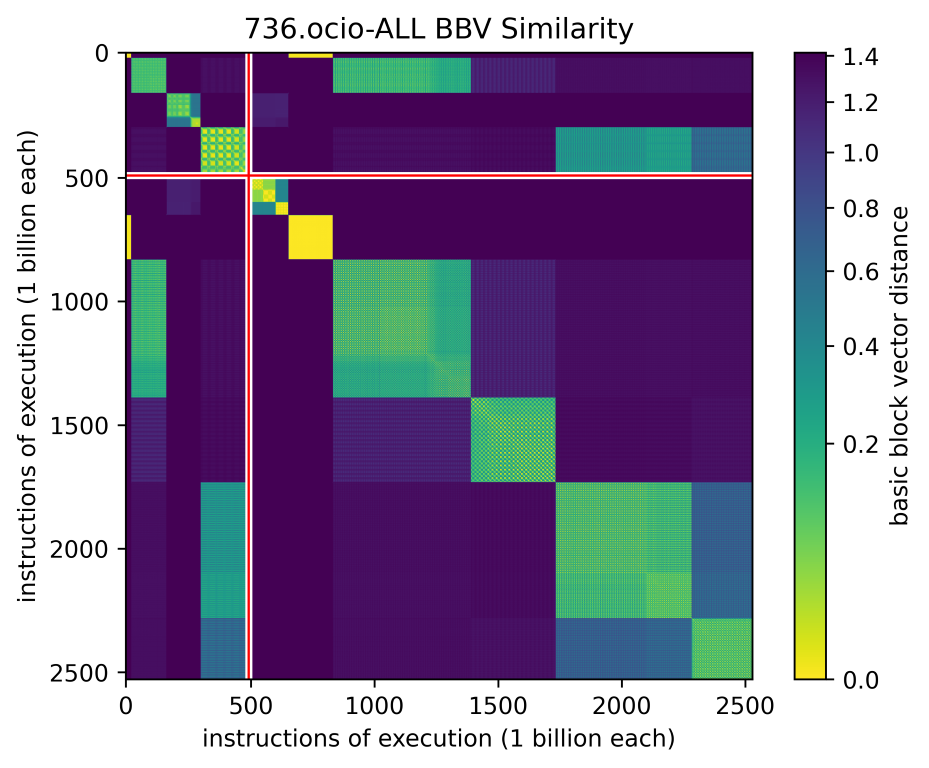}
            \label{fig:bbv_736}
        \end{subfigure}
        \\[+5pt]

        \begin{subfigure}[b]{\linewidth}
            \includegraphics[width=\linewidth]{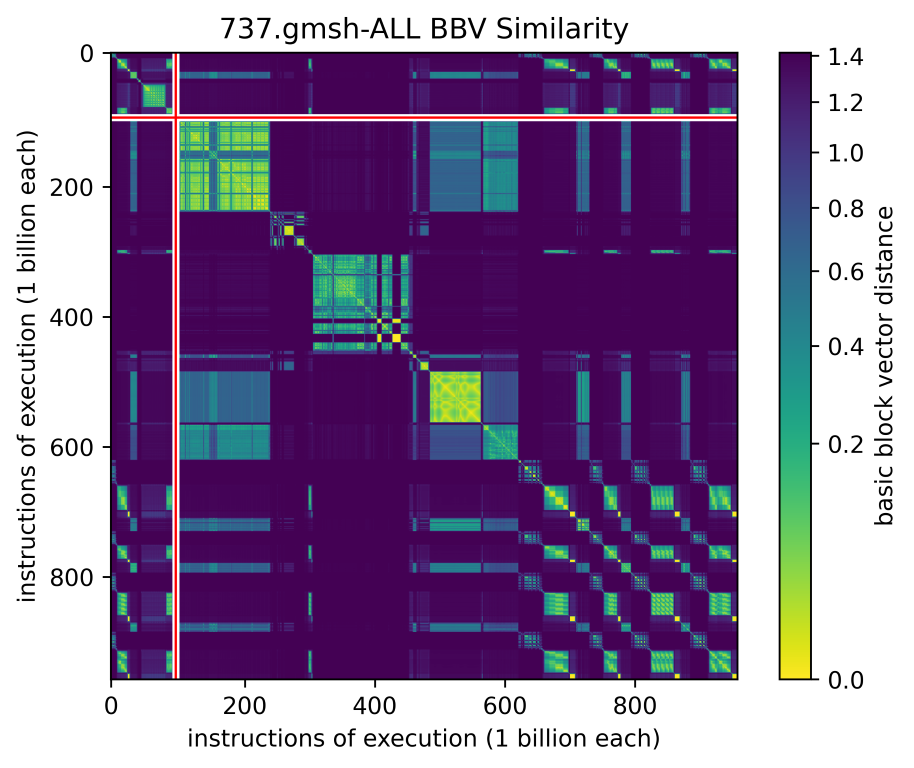}
            \label{fig:bbv_737}
        \end{subfigure}
        &
        \begin{subfigure}[b]{\linewidth}
            \includegraphics[width=\linewidth]{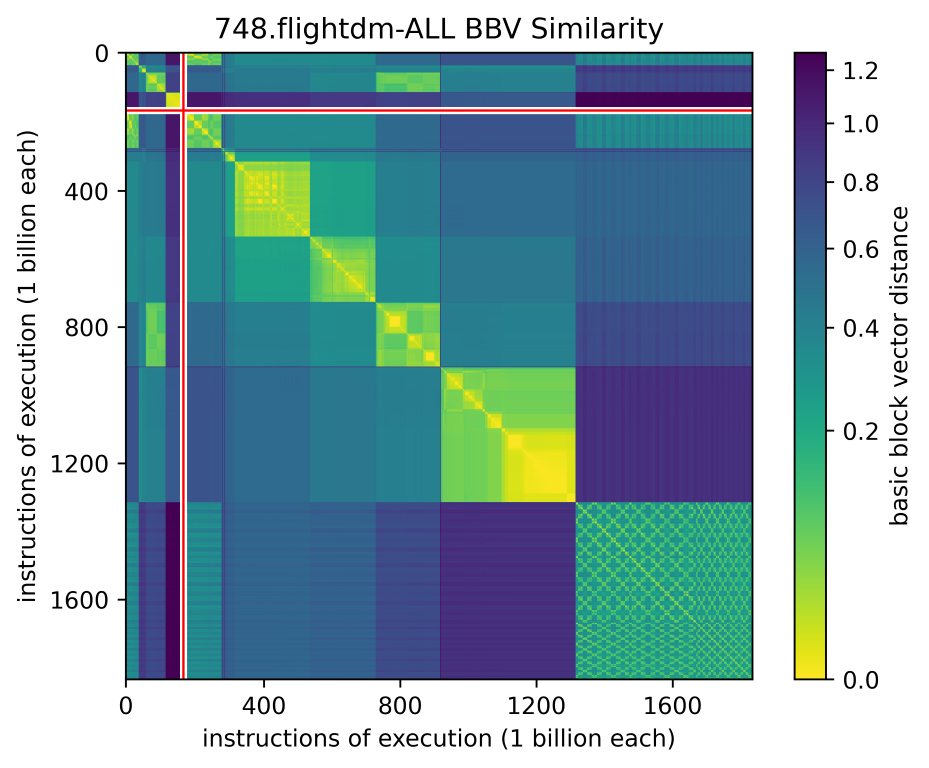}
            \label{fig:bbv_748}
        \end{subfigure}
        &
        \begin{subfigure}[b]{\linewidth}
            \includegraphics[width=\linewidth]{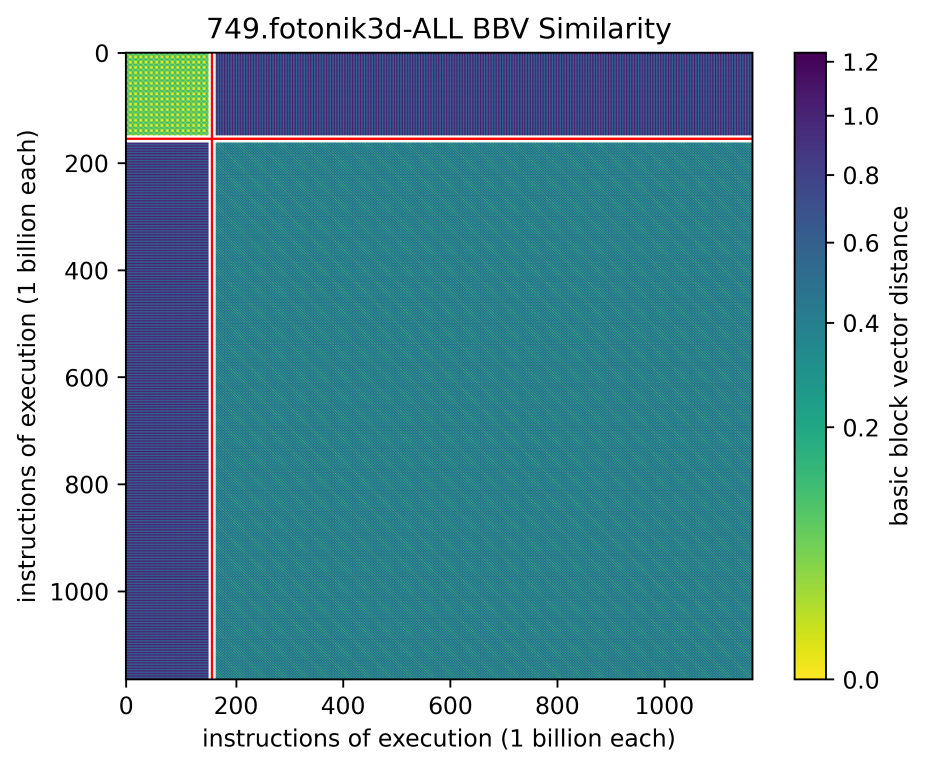}
            \label{fig:bbv_749}
        \end{subfigure}
        \\[+5pt]
        
        \begin{subfigure}[b]{\linewidth}
            \includegraphics[width=\linewidth]{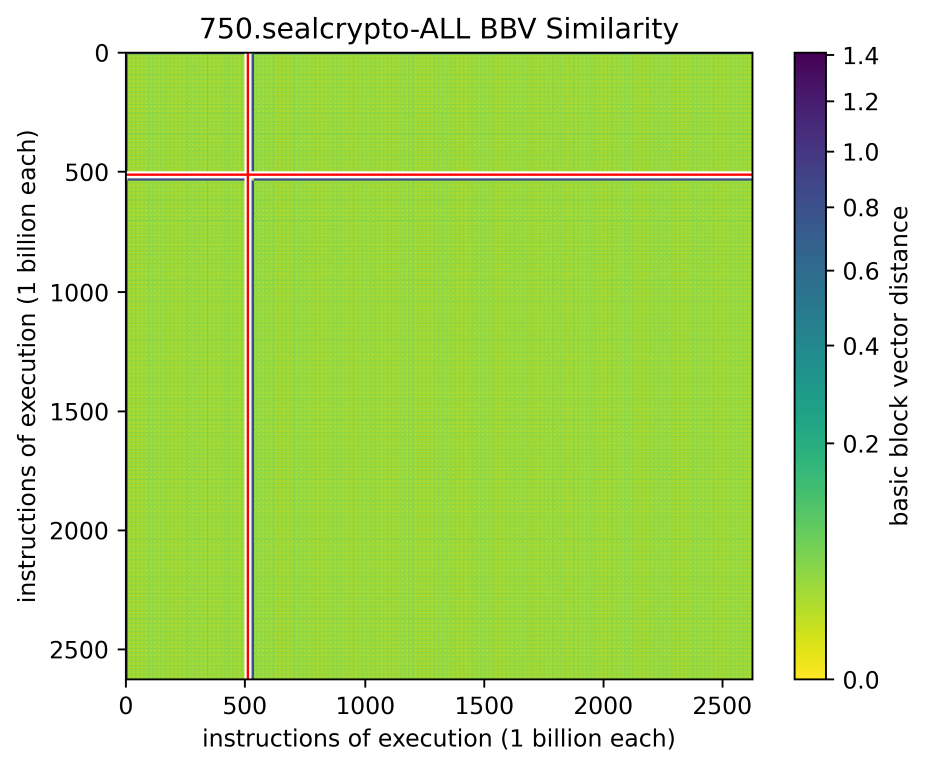}
            \label{fig:bbv_750}
        \end{subfigure}
        &
        \begin{subfigure}[b]{\linewidth}
            \includegraphics[width=\linewidth]{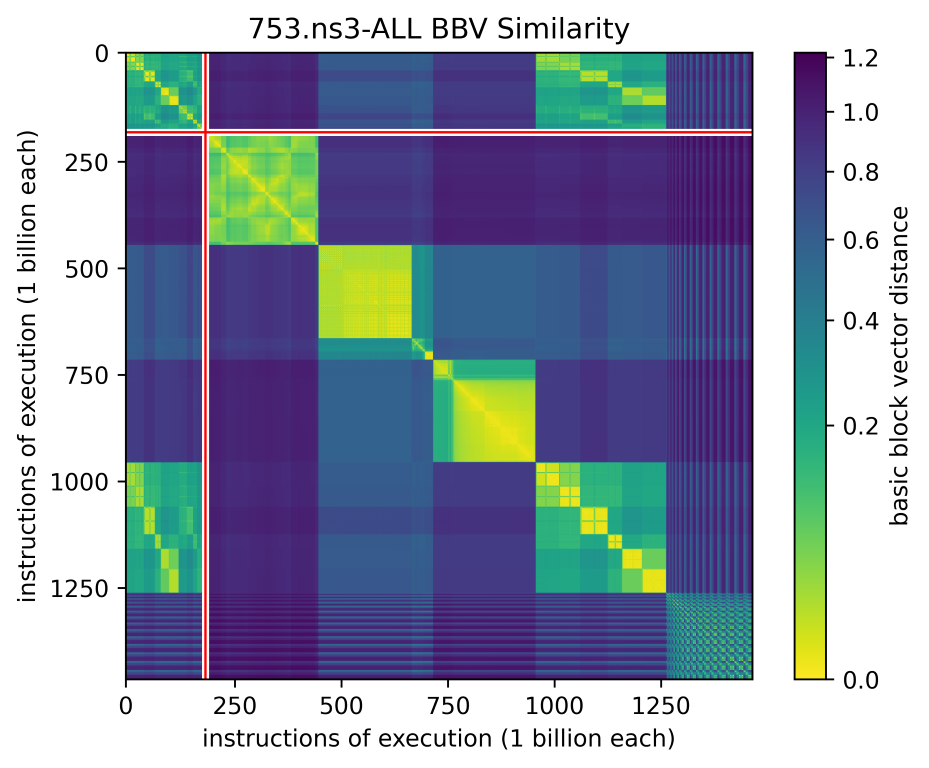}
            \label{fig:bbv_753}
        \end{subfigure}
        &
        \begin{subfigure}[b]{\linewidth}
            \includegraphics[width=\linewidth]{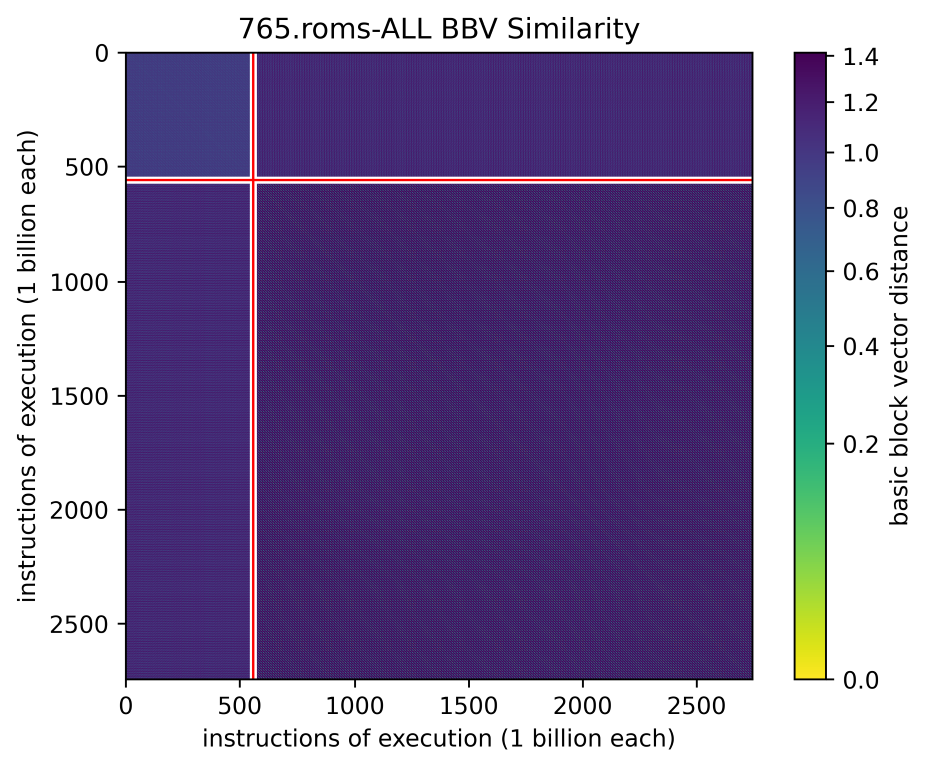}
            \label{fig:bbv_765}
        \end{subfigure}
        \\[+5pt]
        
        \begin{subfigure}[b]{\linewidth}
            \includegraphics[width=\linewidth]{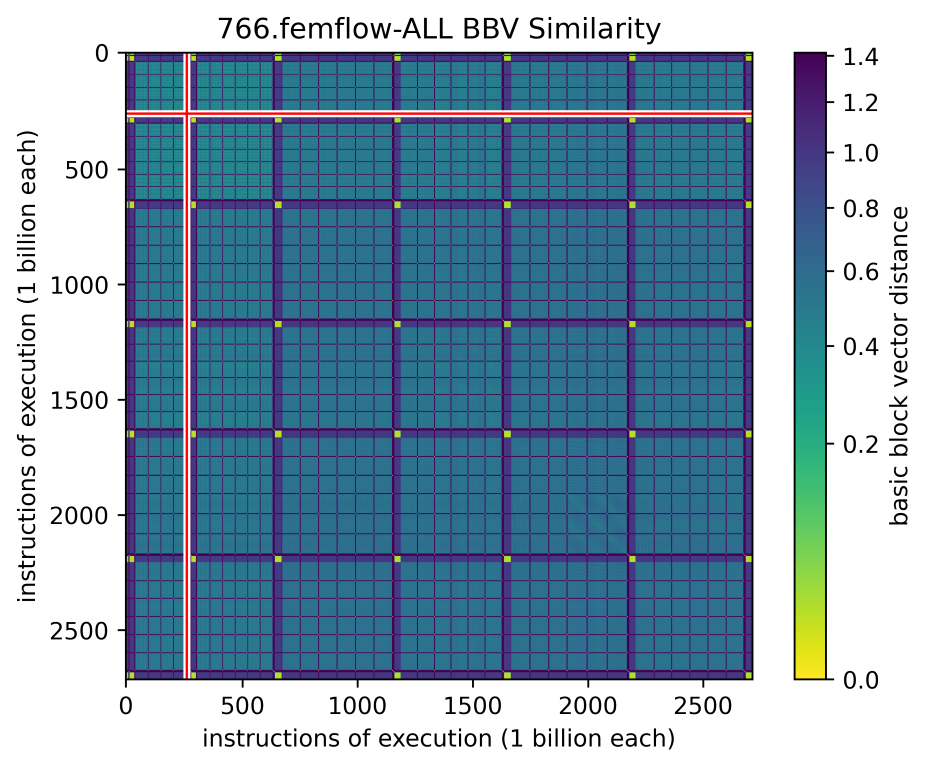}
            \label{fig:bbv_766}
        \end{subfigure}
        &
        \begin{subfigure}[b]{\linewidth}
            \includegraphics[width=\linewidth]{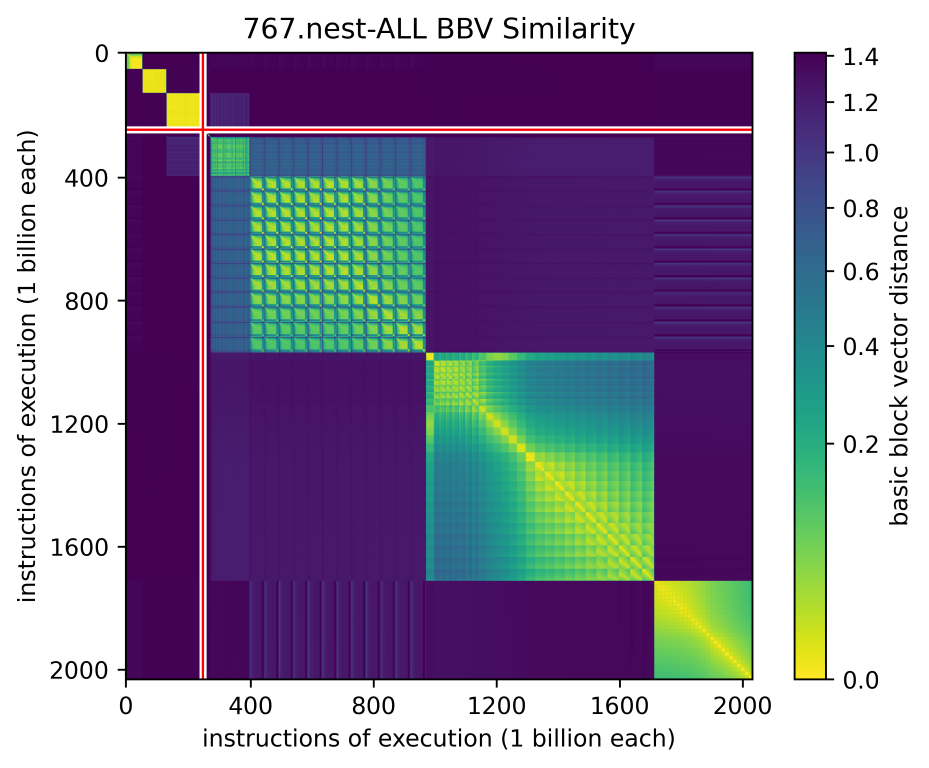}
            \label{fig:bbv_767}
        \end{subfigure}
        &
        \begin{subfigure}[b]{\linewidth}
            \includegraphics[width=\linewidth]{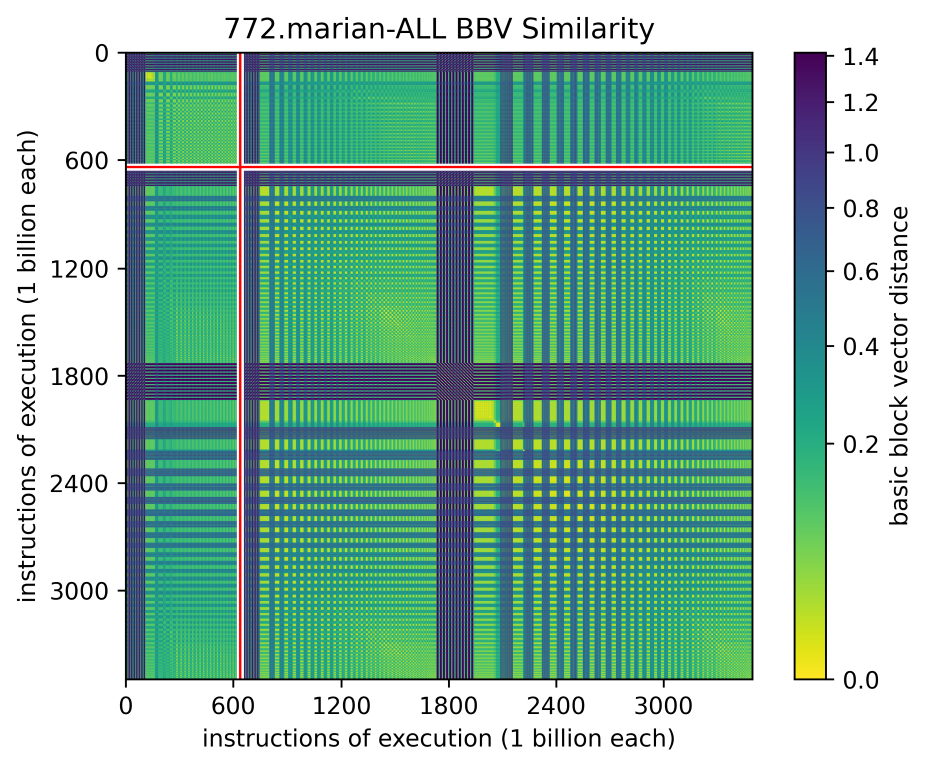}
            \label{fig:bbv_772}
        \end{subfigure}
        \\[+5pt]
        
    \end{tabularx} 
    
    \Description{Grid of basic-block-vector (BBV) recurrence matrices for SPEC CPU2026 benchmarks. Each panel plots Euclidean BBV distance between train and reference execution intervals, with a boundary marker separating the train and reference runs.}
\end{figure*}

\begin{figure*}[t]
    \centering 
    \ContinuedFloat

    \label{fig:bbv_perf3}
    
    \begin{tabularx}{\textwidth}{@{} *{3}{C} @{}}

        \begin{subfigure}[b]{\linewidth}
            \includegraphics[width=\linewidth]{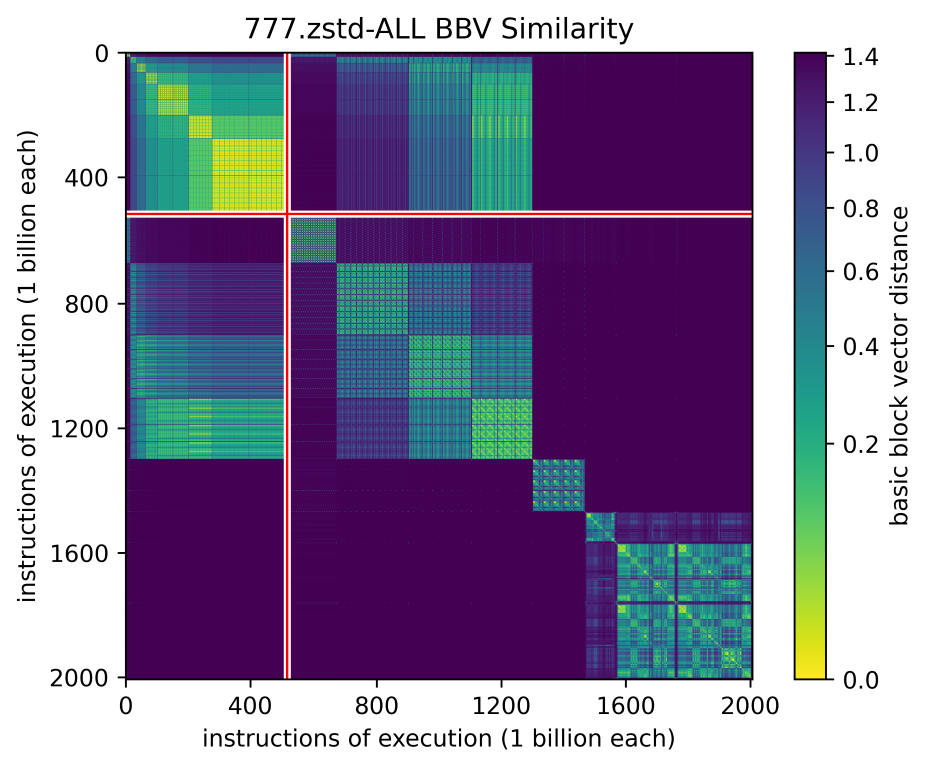}
            \label{fig:bbv_777}
        \end{subfigure}
        &
        \begin{subfigure}[b]{\linewidth}
            \includegraphics[width=\linewidth]{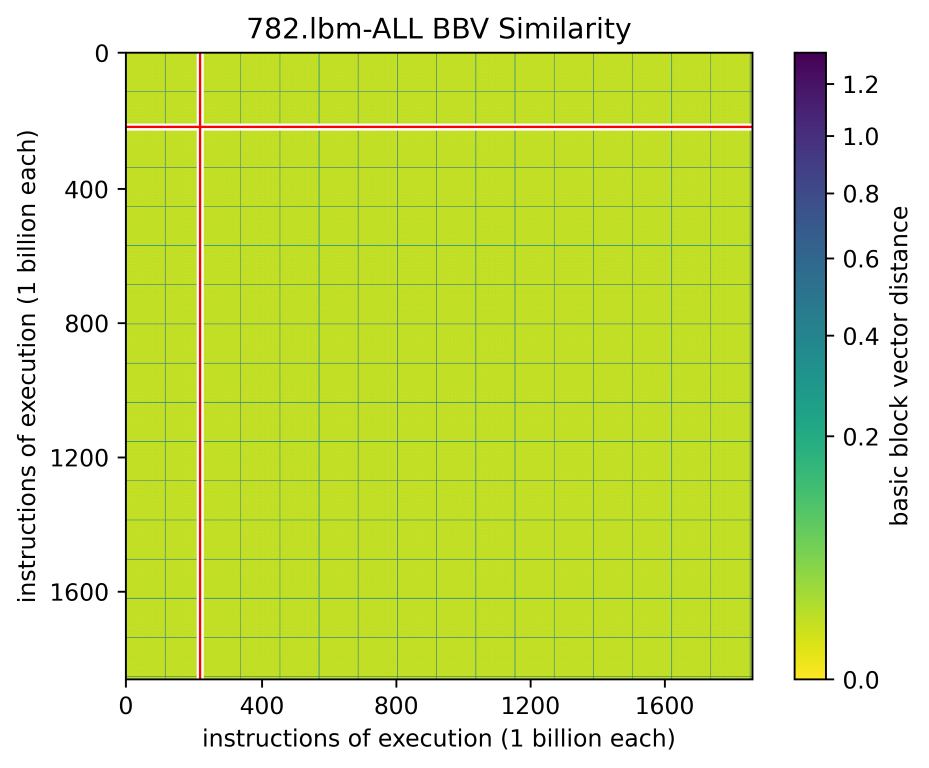}
            \label{fig:bbv_782}
        \end{subfigure}
        &
        \begin{subfigure}[b]{\linewidth}
            \includegraphics[width=\linewidth]{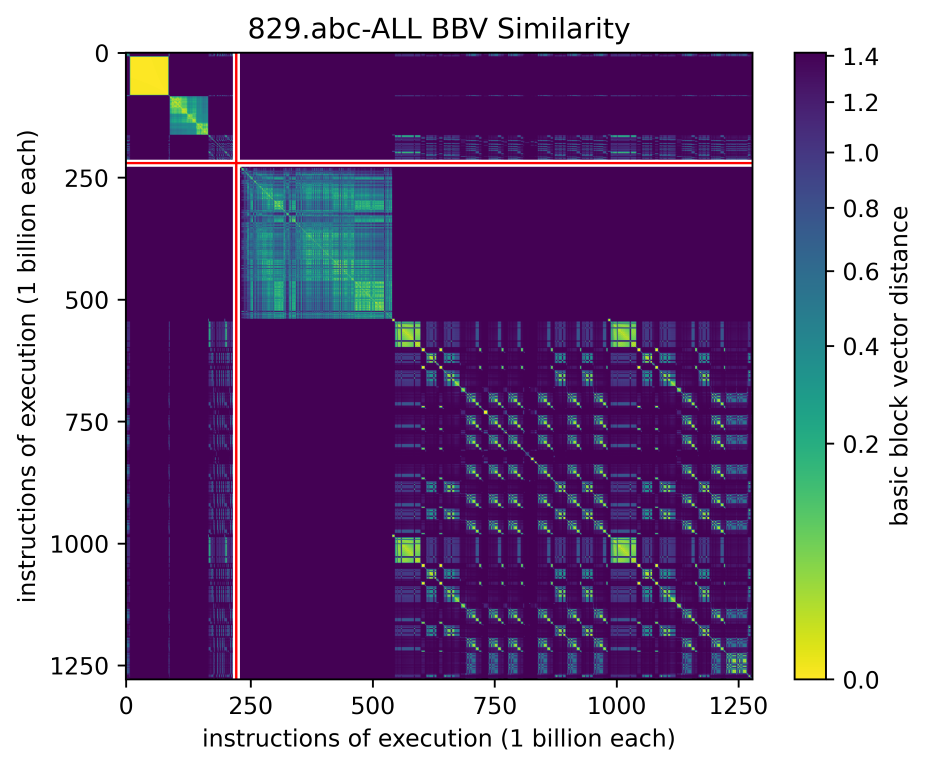}
            \label{fig:bbv_829}
        \end{subfigure}
        \\[+1pt]

        \begin{subfigure}[b]{\linewidth}
            \includegraphics[width=\linewidth]{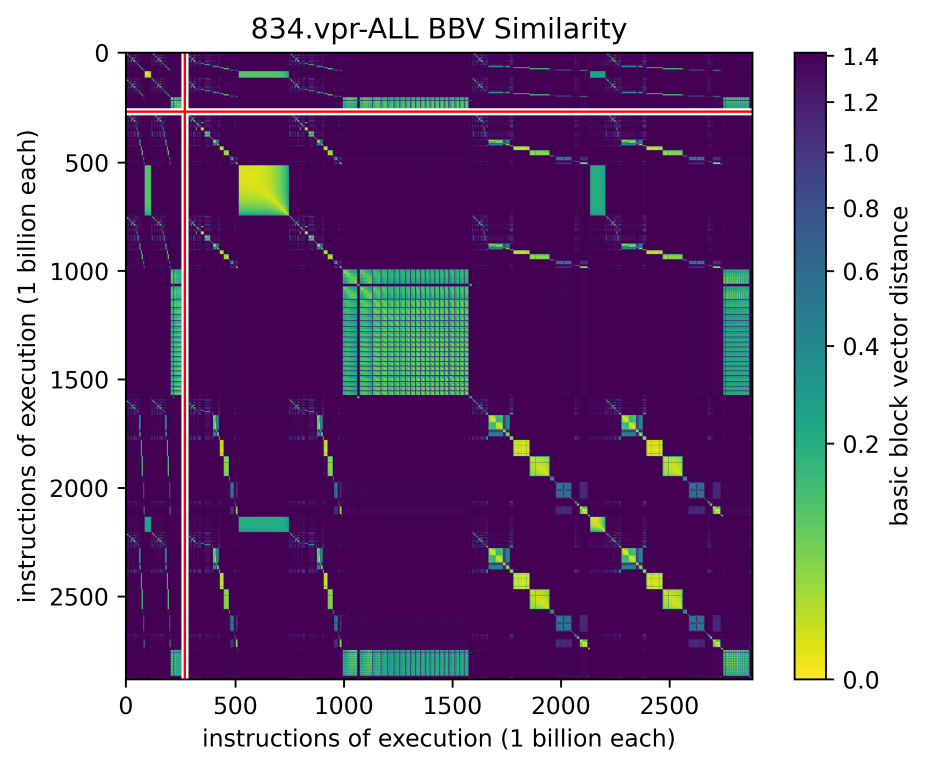}
            \label{fig:bbv_834}
        \end{subfigure}
        &
        \begin{subfigure}[b]{\linewidth}
            \includegraphics[width=\linewidth]{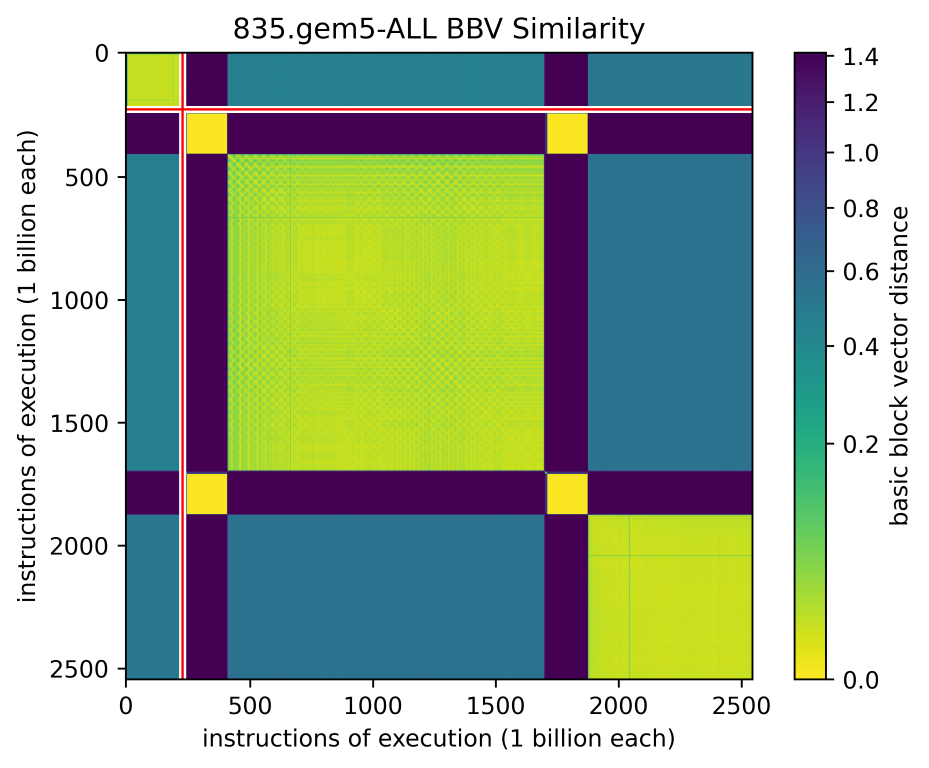}
            \label{fig:bbv_835}
        \end{subfigure}
        &
        \begin{subfigure}[b]{\linewidth}
            \includegraphics[width=\linewidth]{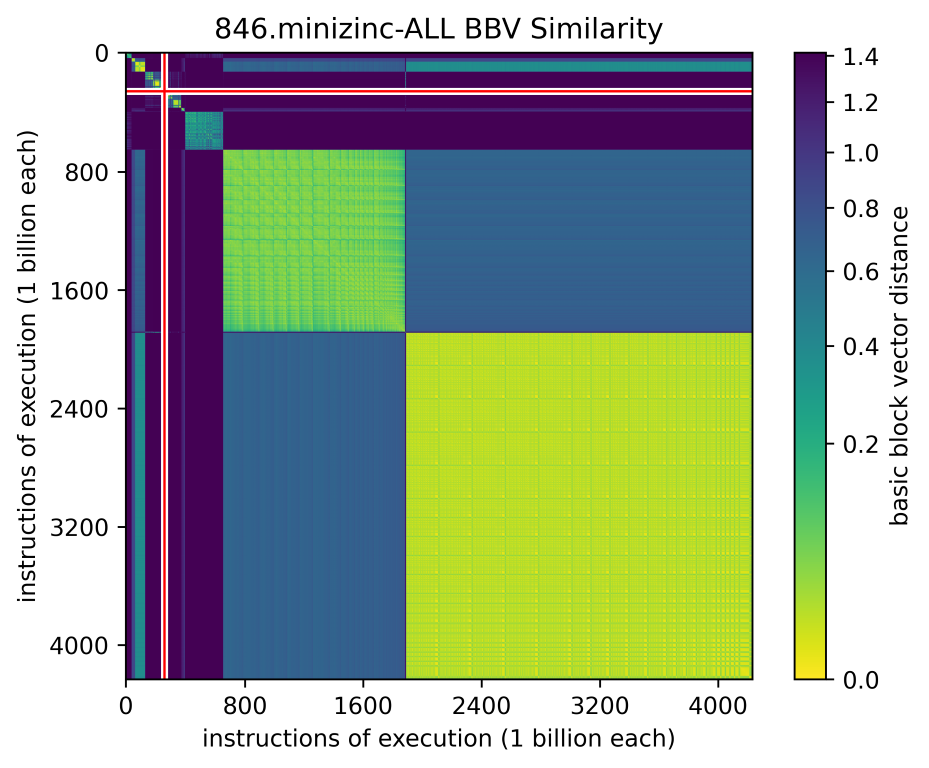}
            \label{fig:bbv_846}
        \end{subfigure}
        \\[+1pt]

        \begin{subfigure}[b]{\linewidth}
            \includegraphics[width=\linewidth]{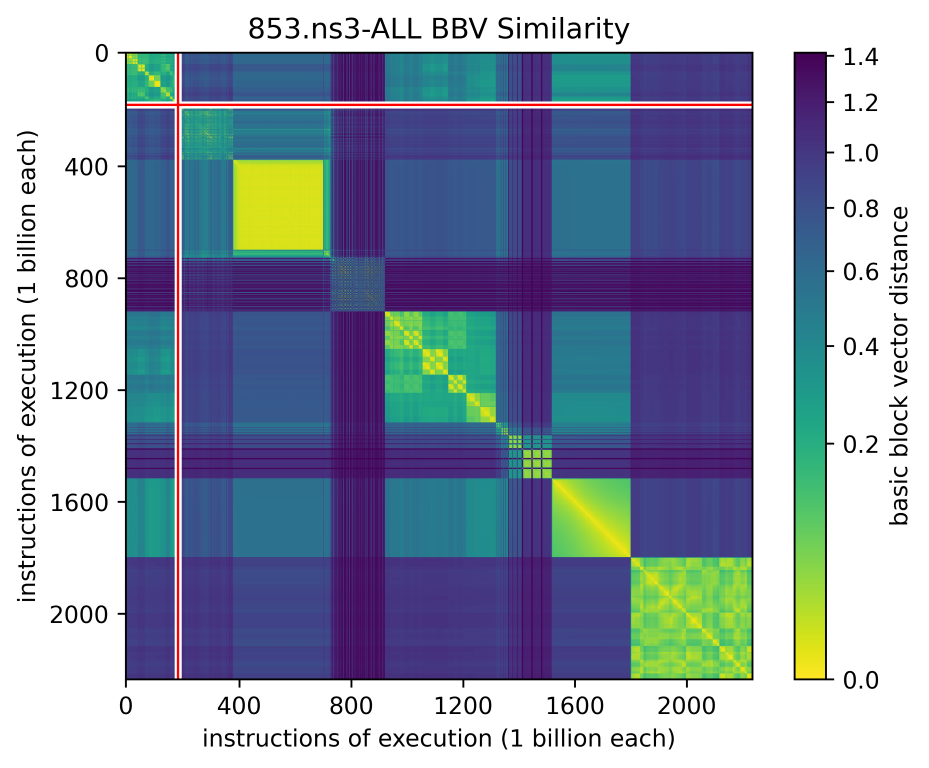}
            \label{fig:bbv_853}
        \end{subfigure}
        \\
    \end{tabularx} 

    \addtocounter{figure}{1}
    \caption{BBV Recurrence between train and single-threaded refrate/refspeed, SPEC CPU 2017}
    \label{fig:bbv_perf4}
    \begin{tabularx}{\textwidth}{@{} *{3}{C} @{}}
        \begin{subfigure}[b]{\linewidth}
            \includegraphics[width=\linewidth]{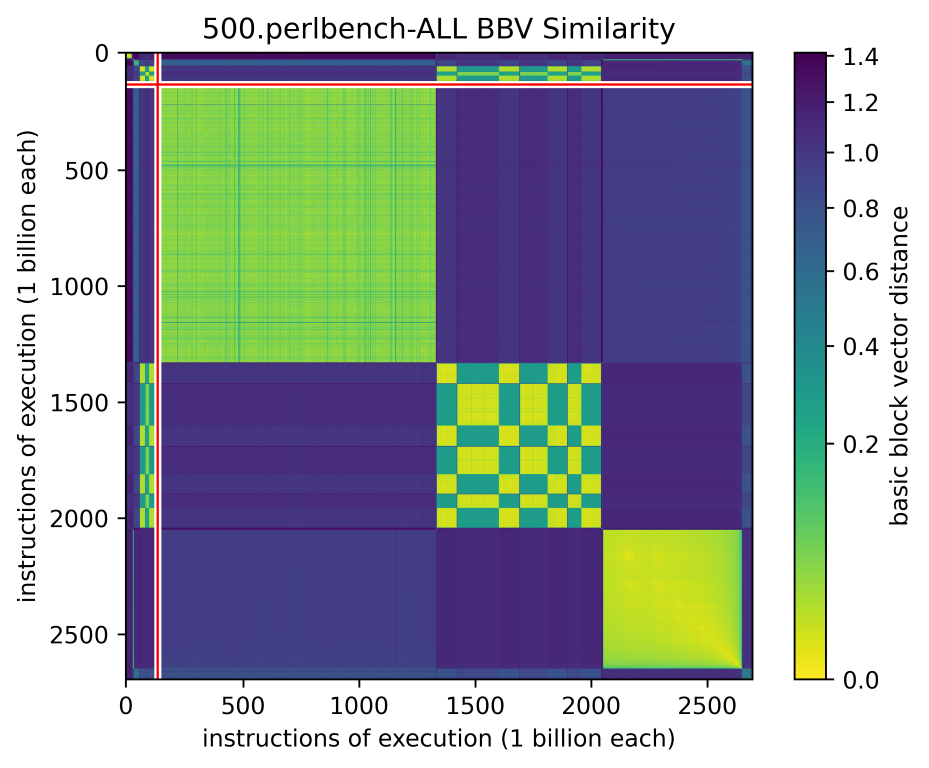}
            \label{fig:bbv_500}
        \end{subfigure}
        &
        \begin{subfigure}[b]{\linewidth}
            \includegraphics[width=\linewidth]{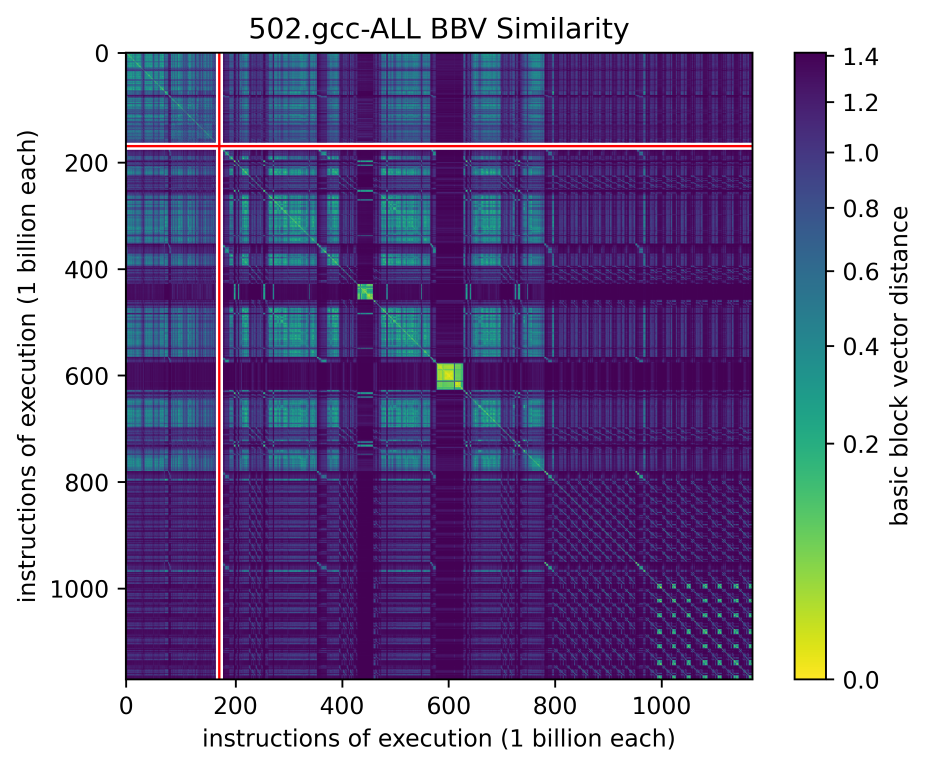}
            \label{fig:bbv_502}
        \end{subfigure}
        &
        \begin{subfigure}[b]{\linewidth}
            \includegraphics[width=\linewidth]{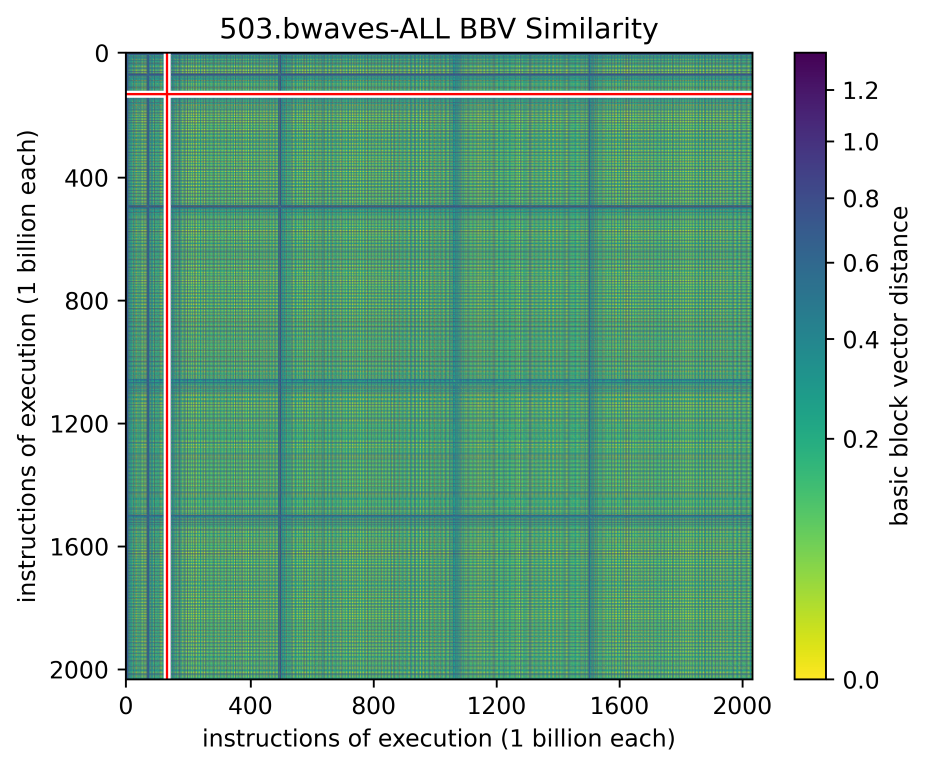}
            \label{fig:bbv_503}
        \end{subfigure}
    \end{tabularx}
    \Description{Grid of basic-block-vector (BBV) recurrence matrices for SPEC CPU2026 benchmarks. Each panel plots Euclidean BBV distance between train and reference execution intervals, with a boundary marker separating the train and reference runs.}
\end{figure*}

\begin{figure*}[t]
    \centering
    \ContinuedFloat
    \label{fig:bbv_perf5}
    \begin{tabularx}{\textwidth}{@{} *{3}{C} @{}}
        \begin{subfigure}[b]{\linewidth}
            \includegraphics[width=\linewidth]{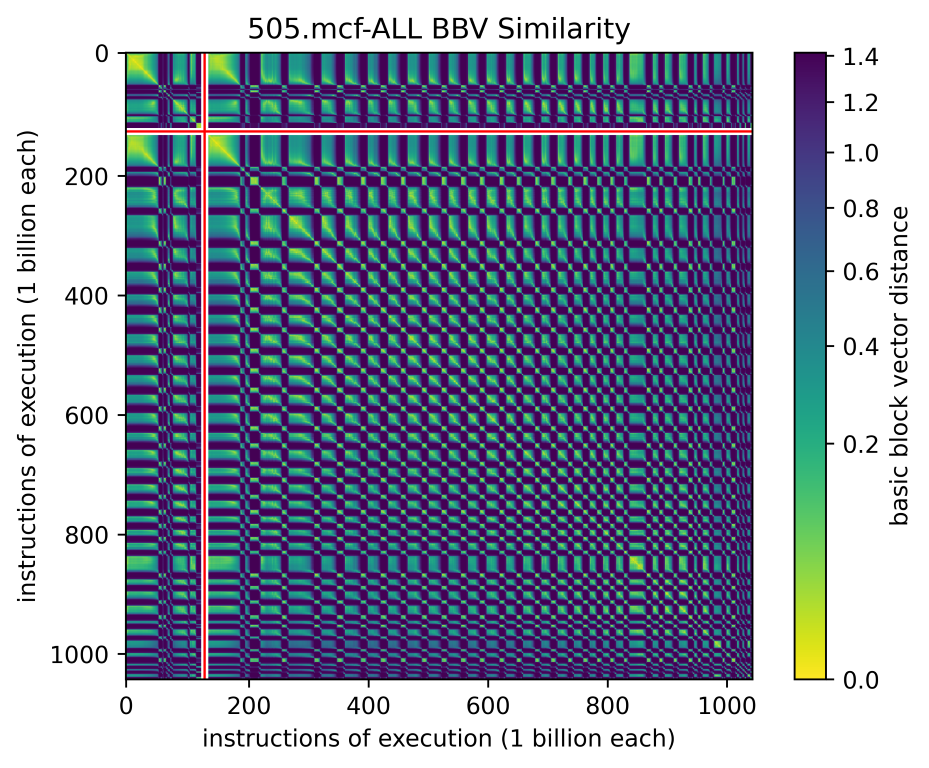}
            \label{fig:bbv_505}
        \end{subfigure}
        &
        \begin{subfigure}[b]{\linewidth}
            \includegraphics[width=\linewidth]{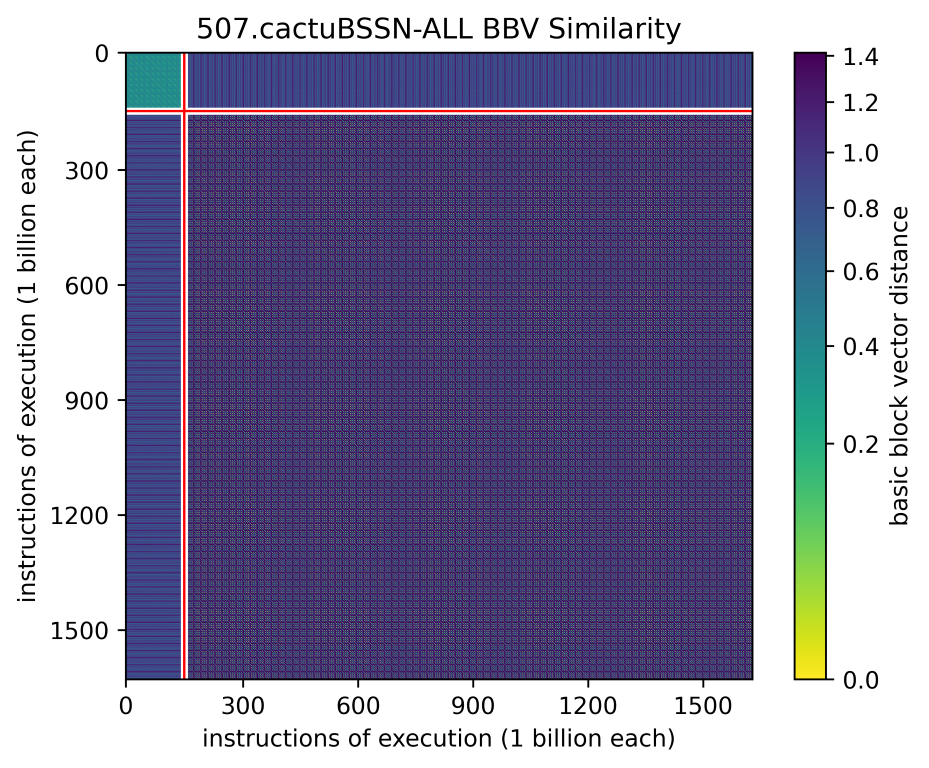}
            \label{fig:bbv_507}
        \end{subfigure}
        &
        \begin{subfigure}[b]{\linewidth}
            \includegraphics[width=\linewidth]{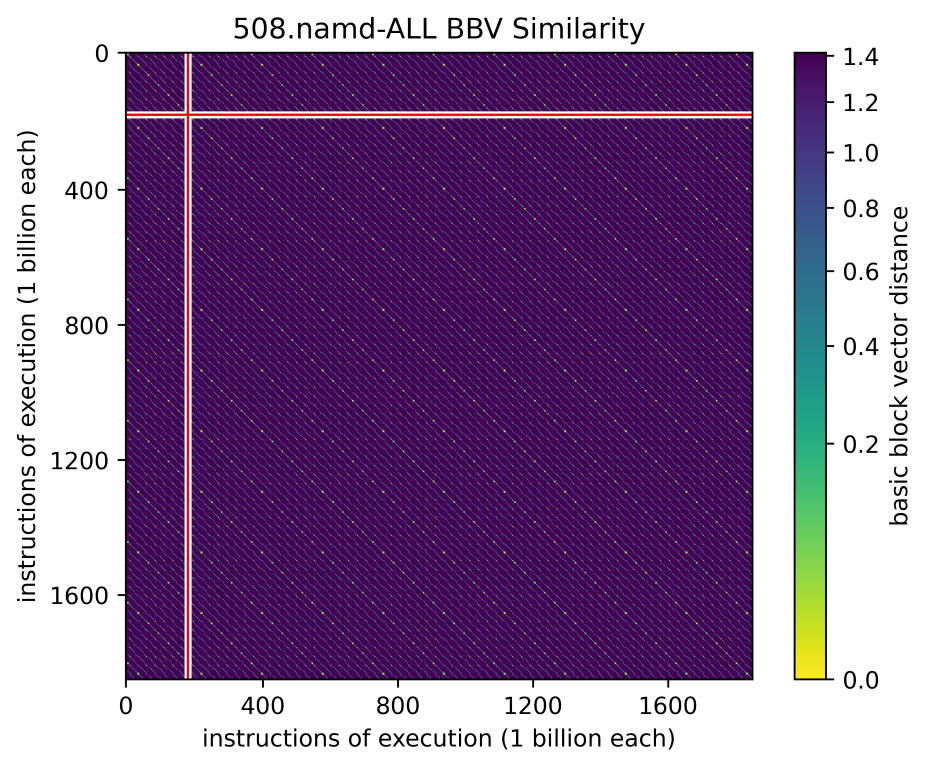}
            \label{fig:bbv_508}
        \end{subfigure}
        \\[+5pt]

        \begin{subfigure}[b]{\linewidth}
            \includegraphics[width=\linewidth]{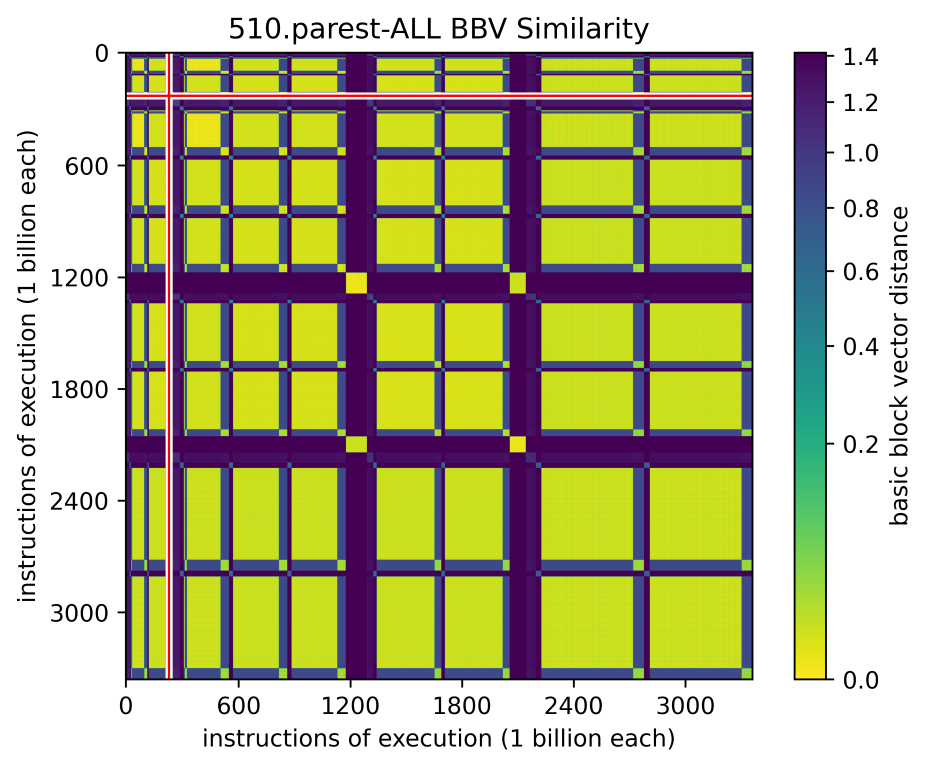}
            \label{fig:bbv_510}
        \end{subfigure}
        &
        \begin{subfigure}[b]{\linewidth}
            \includegraphics[width=\linewidth]{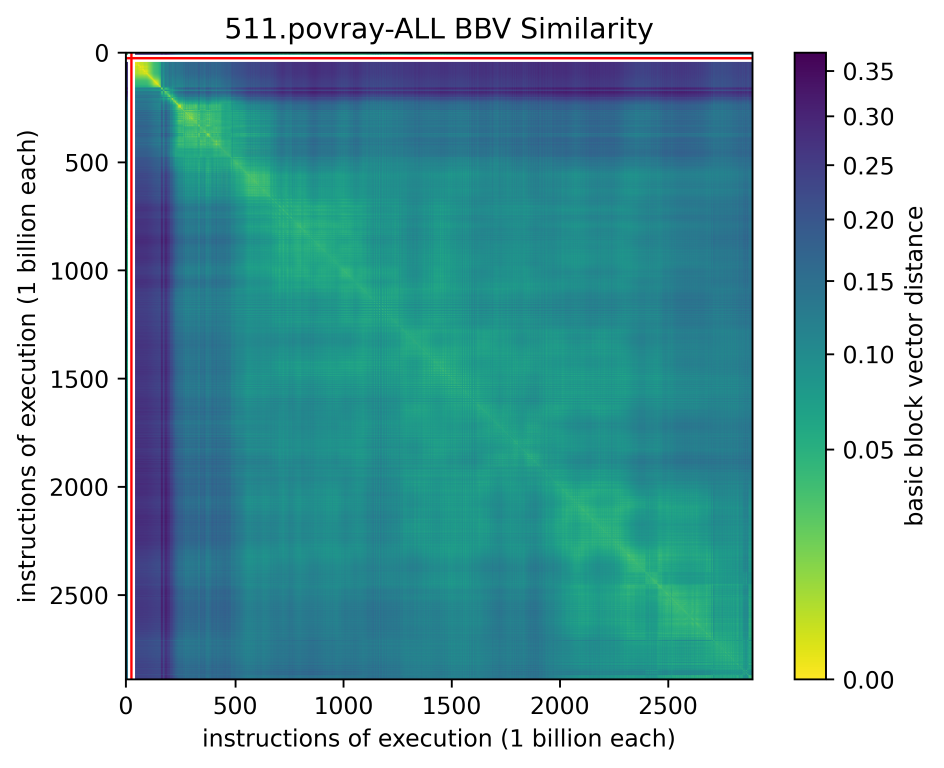}
            \label{fig:bbv_511}
        \end{subfigure}
        &
        \begin{subfigure}[b]{\linewidth}
            \includegraphics[width=\linewidth]{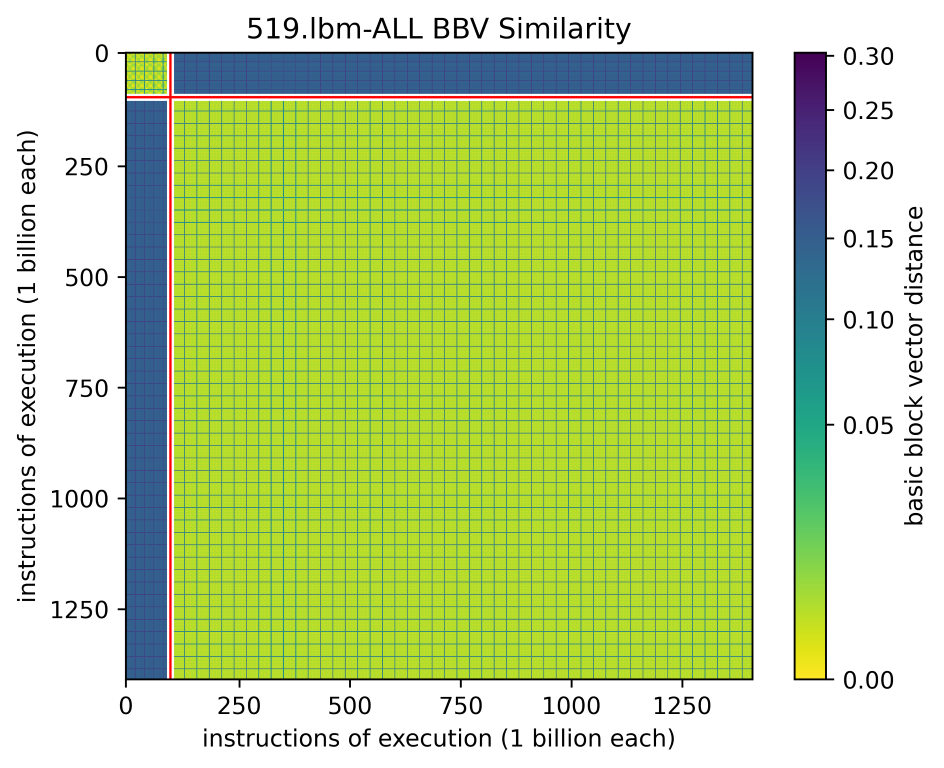}
            \label{fig:bbv_519}
        \end{subfigure}
        \\[+5pt]

        \begin{subfigure}[b]{\linewidth}
            \includegraphics[width=\linewidth]{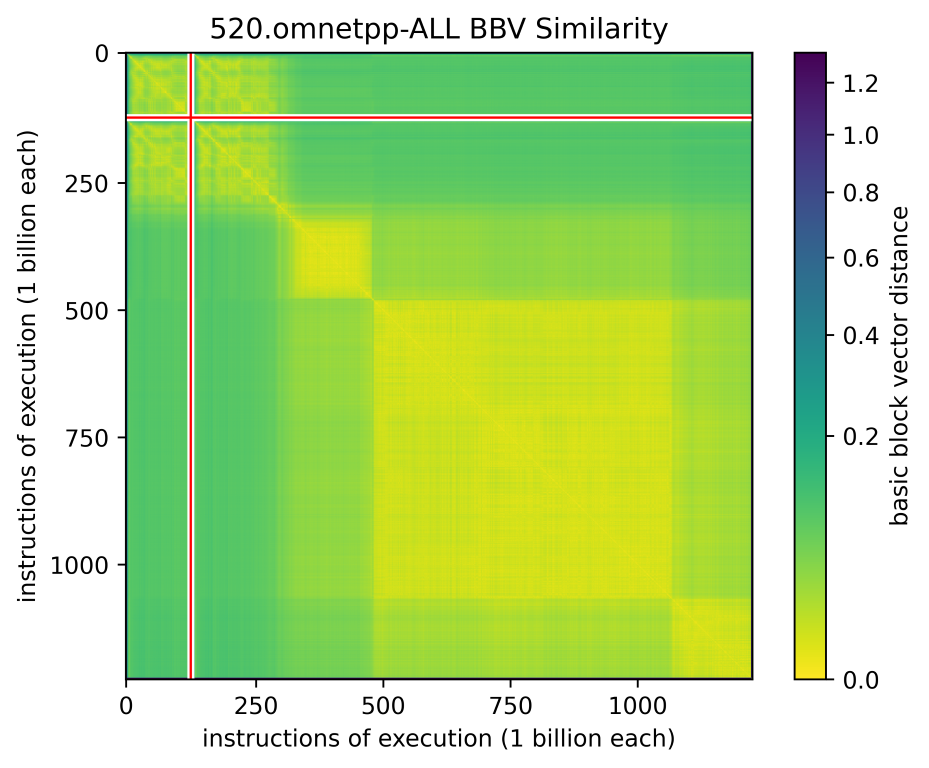}
            \label{fig:bbv_520}
        \end{subfigure}
        &
        \begin{subfigure}[b]{\linewidth}
            \includegraphics[width=\linewidth]{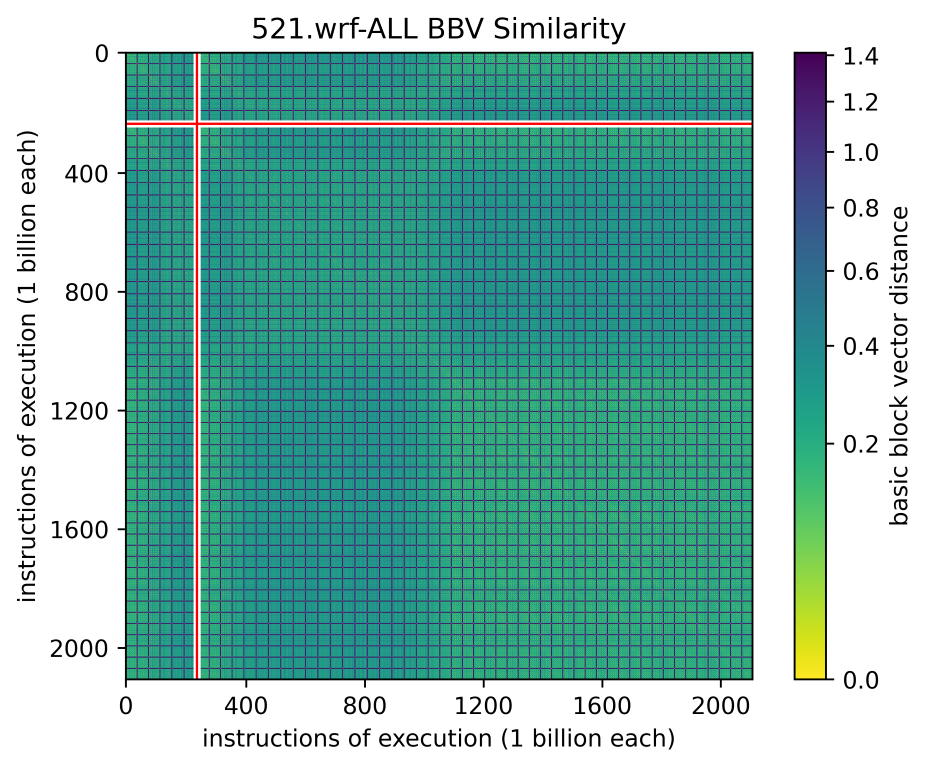}
            \label{fig:bbv_521}
        \end{subfigure}
        &
        \begin{subfigure}[b]{\linewidth}
            \includegraphics[width=\linewidth]{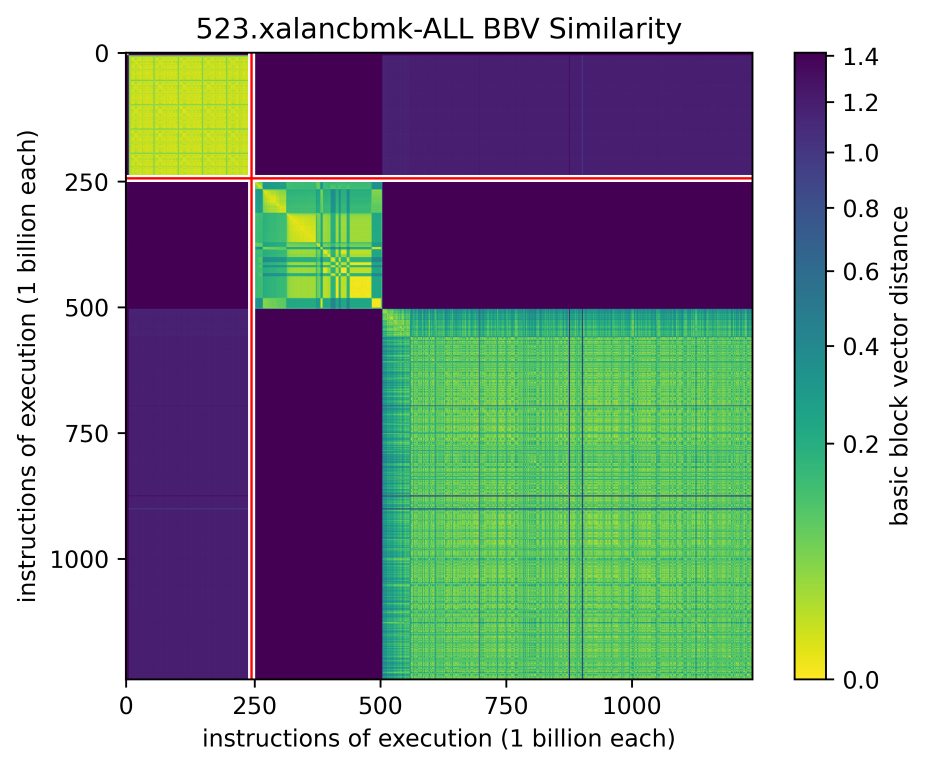}
            \label{fig:bbv_523}
        \end{subfigure}
        \\[+5pt]

        \begin{subfigure}[b]{\linewidth}
            \includegraphics[width=\linewidth]{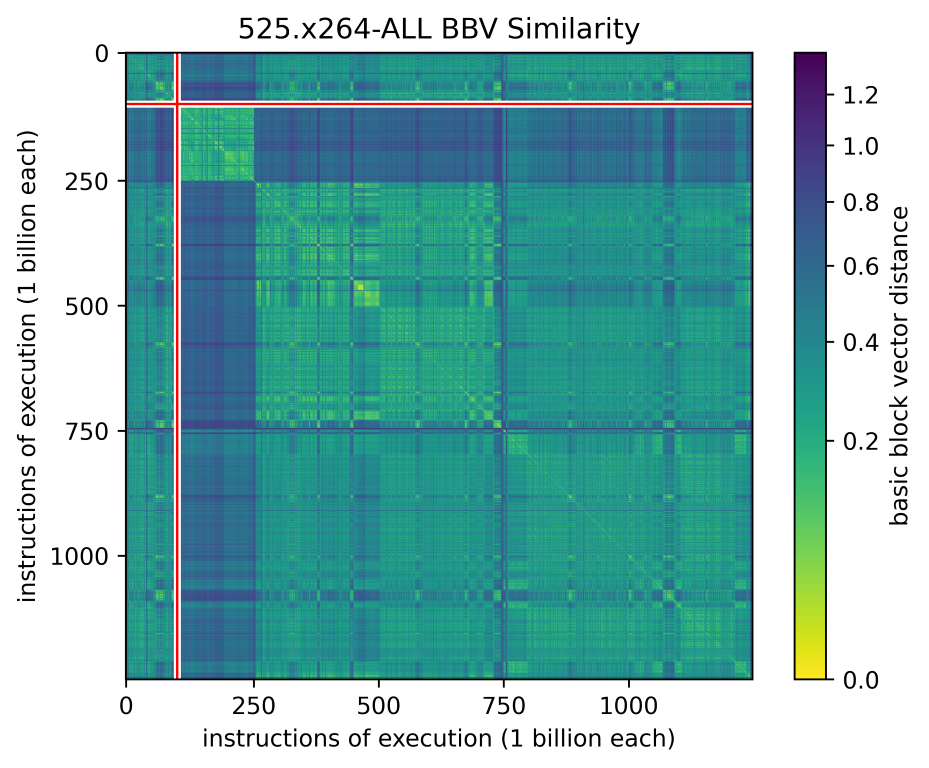}
            \label{fig:bbv_525}
        \end{subfigure}
        &
        \begin{subfigure}[b]{\linewidth}
            \includegraphics[width=\linewidth]{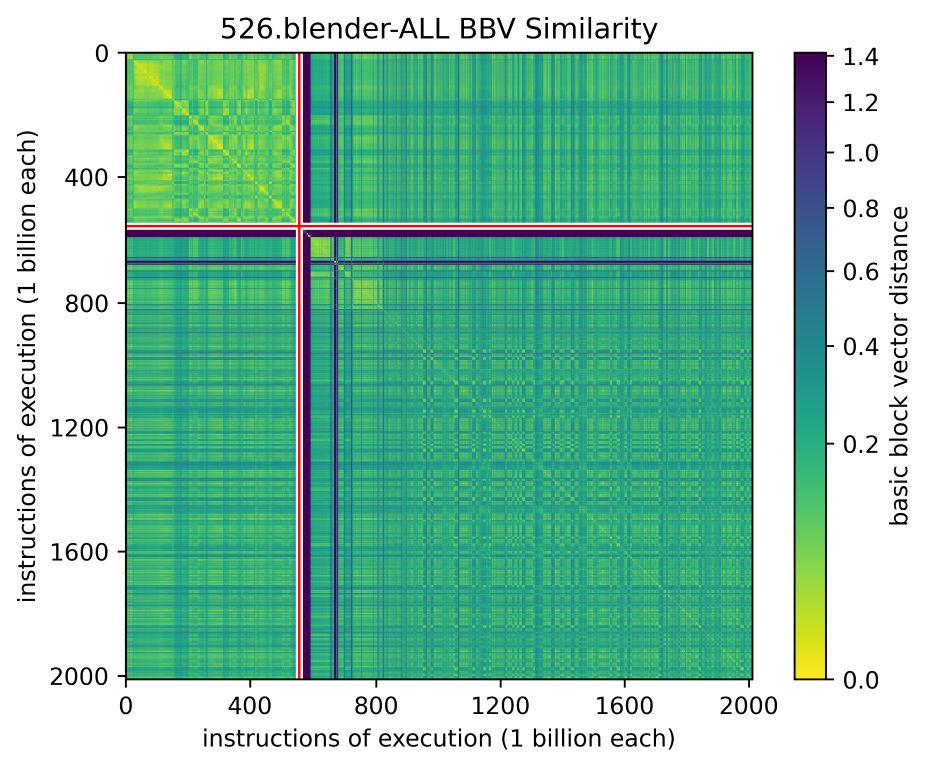}
            \label{fig:bbv_526}
        \end{subfigure}
        &
        \begin{subfigure}[b]{\linewidth}
            \includegraphics[width=\linewidth]{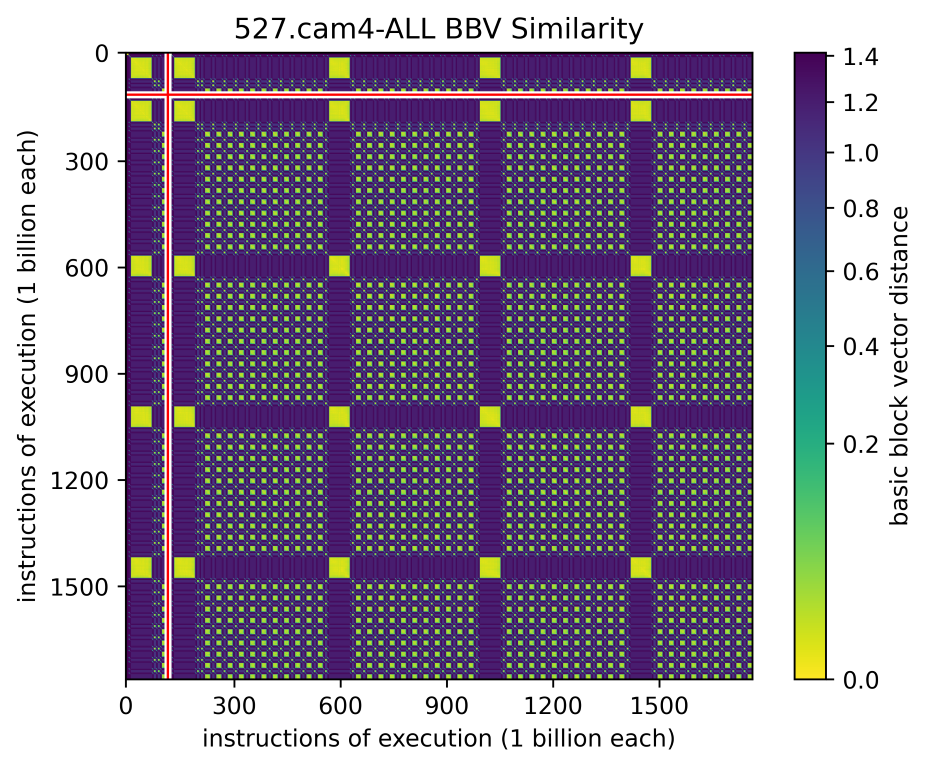}
            \label{fig:bbv_527}
        \end{subfigure}
    \end{tabularx}
    \Description{Grid of basic-block-vector (BBV) recurrence matrices for SPEC CPU2017 benchmarks. Each panel plots Euclidean BBV distance between train and reference execution intervals, with a boundary marker separating the train and reference runs.}
\end{figure*}

\begin{figure*}[t]
    \centering
    \ContinuedFloat
    \label{fig:bbv_perf6}
    \begin{tabularx}{\textwidth}{@{} *{3}{C} @{}}
        \begin{subfigure}[b]{\linewidth}
            \includegraphics[width=\linewidth]{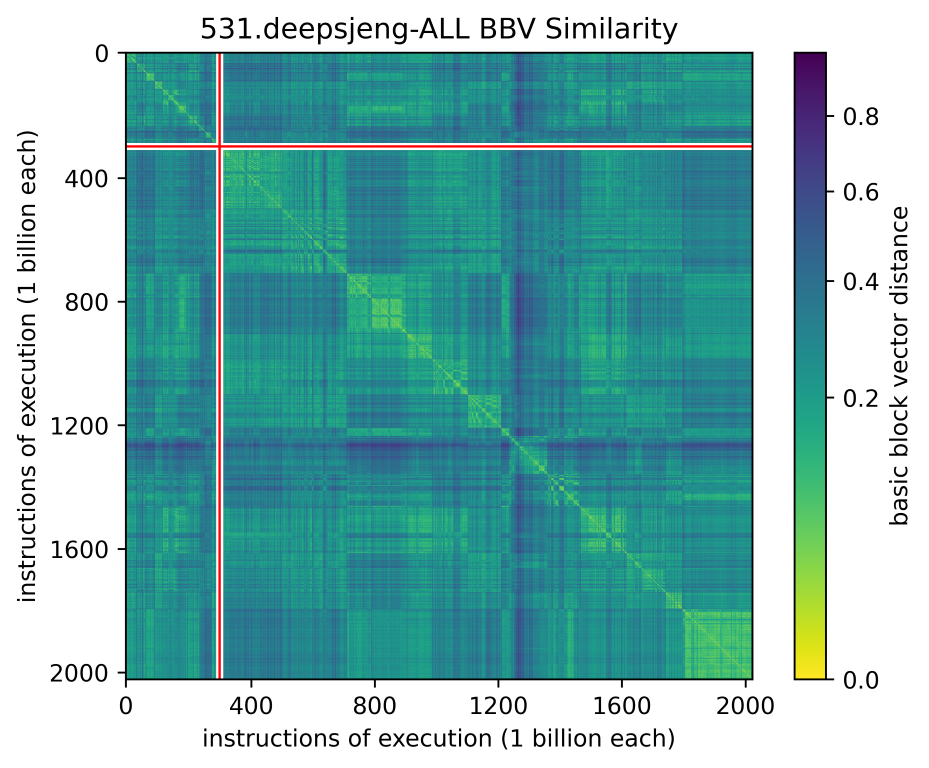}
            \label{fig:bbv_531}
        \end{subfigure}
        &
        \begin{subfigure}[b]{\linewidth}
            \includegraphics[width=\linewidth]{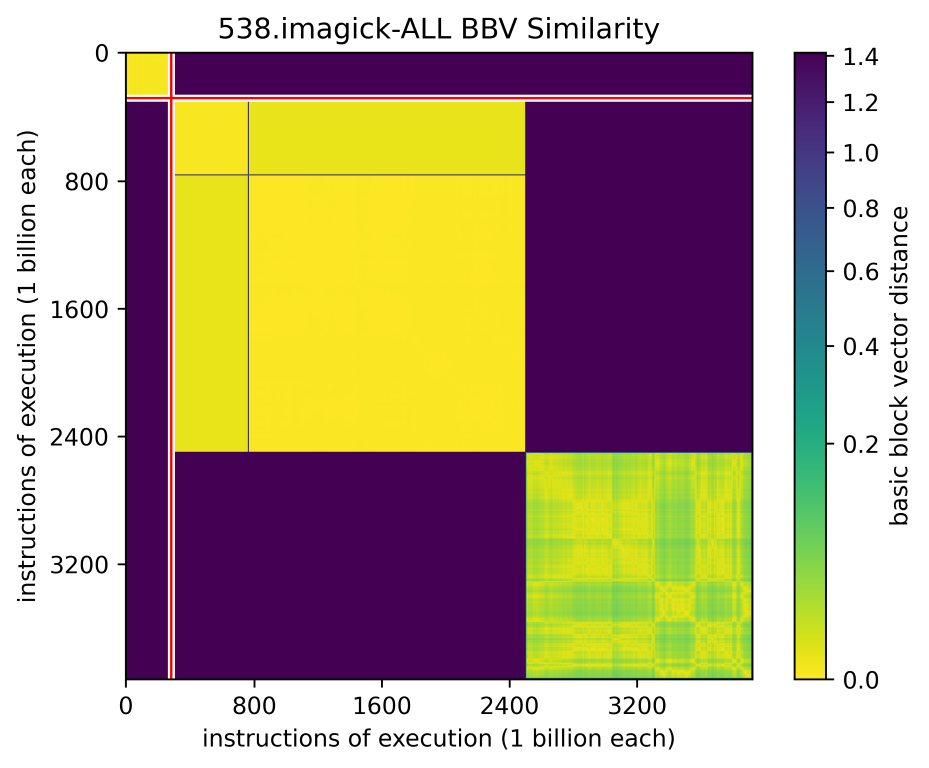}
            \label{fig:bbv_538}
        \end{subfigure}
        &
        \begin{subfigure}[b]{\linewidth}
            \includegraphics[width=\linewidth]{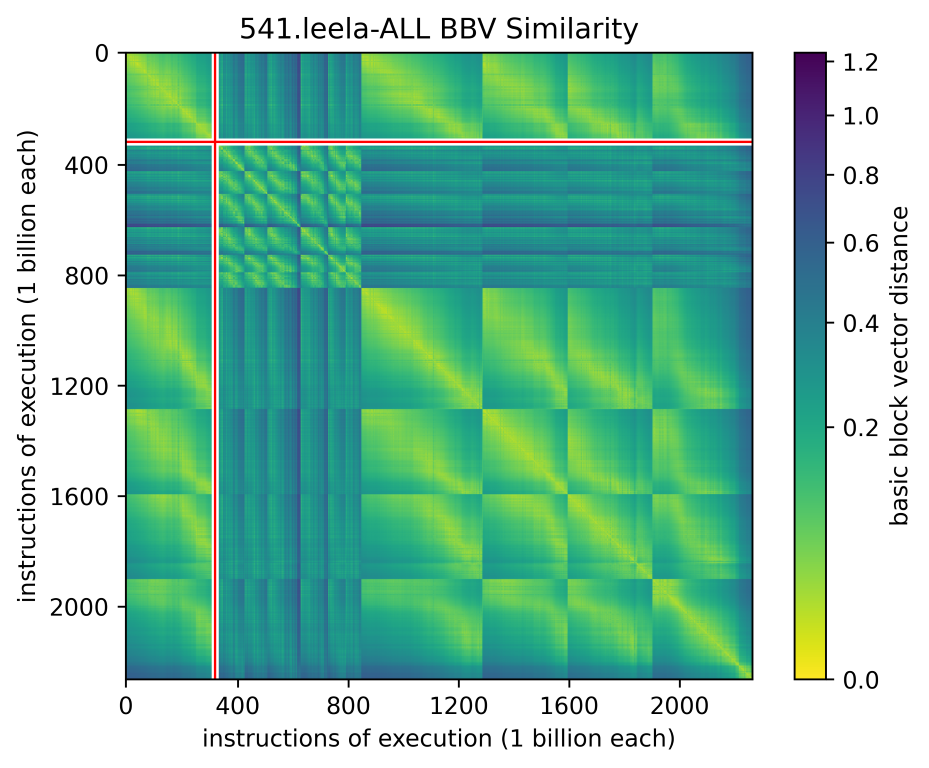}
            \label{fig:bbv_541}
        \end{subfigure}
        \\[+5pt]

        \begin{subfigure}[b]{\linewidth}
            \includegraphics[width=\linewidth]{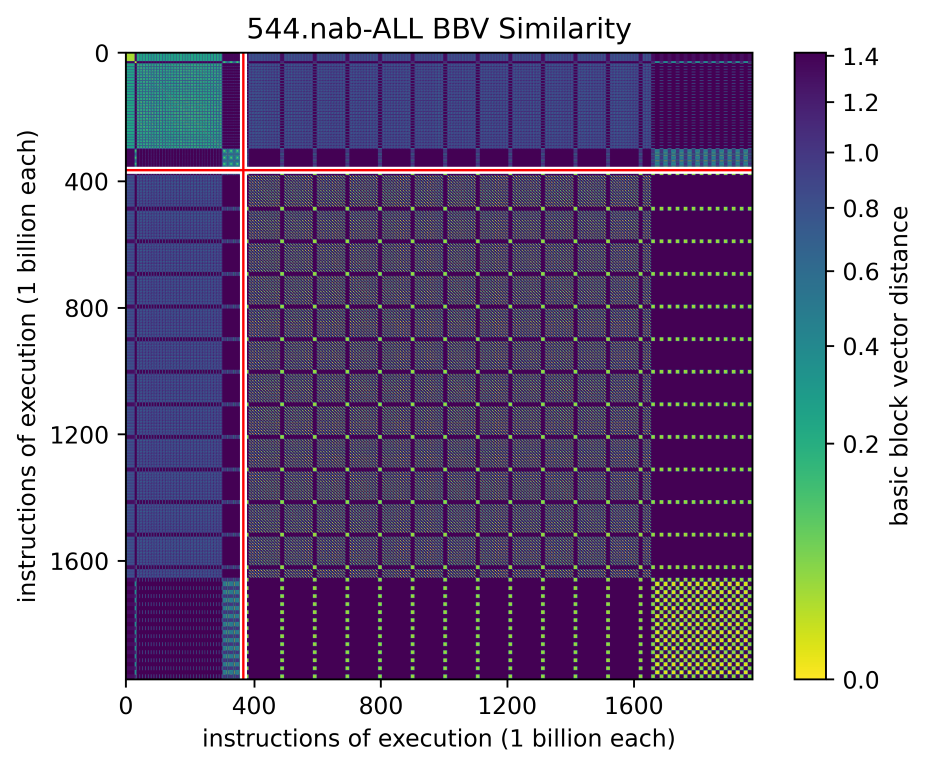}
            \label{fig:bbv_544}
        \end{subfigure}
        &
        \begin{subfigure}[b]{\linewidth}
            \includegraphics[width=\linewidth]{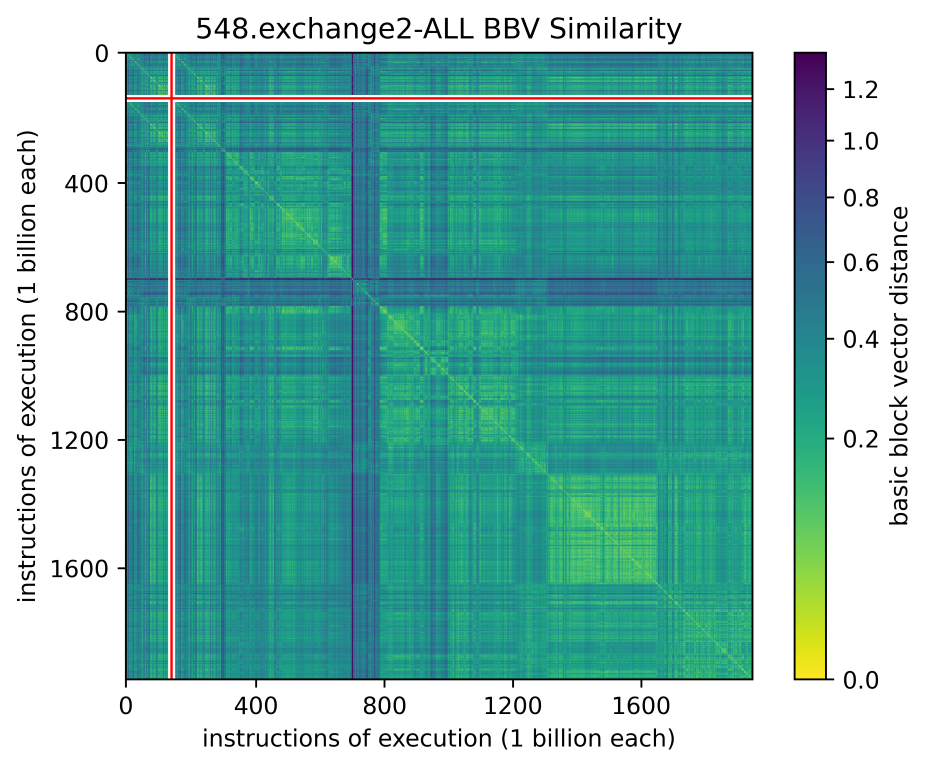}
            \label{fig:bbv_548}
        \end{subfigure}
        &
        \begin{subfigure}[b]{\linewidth}
            \includegraphics[width=\linewidth]{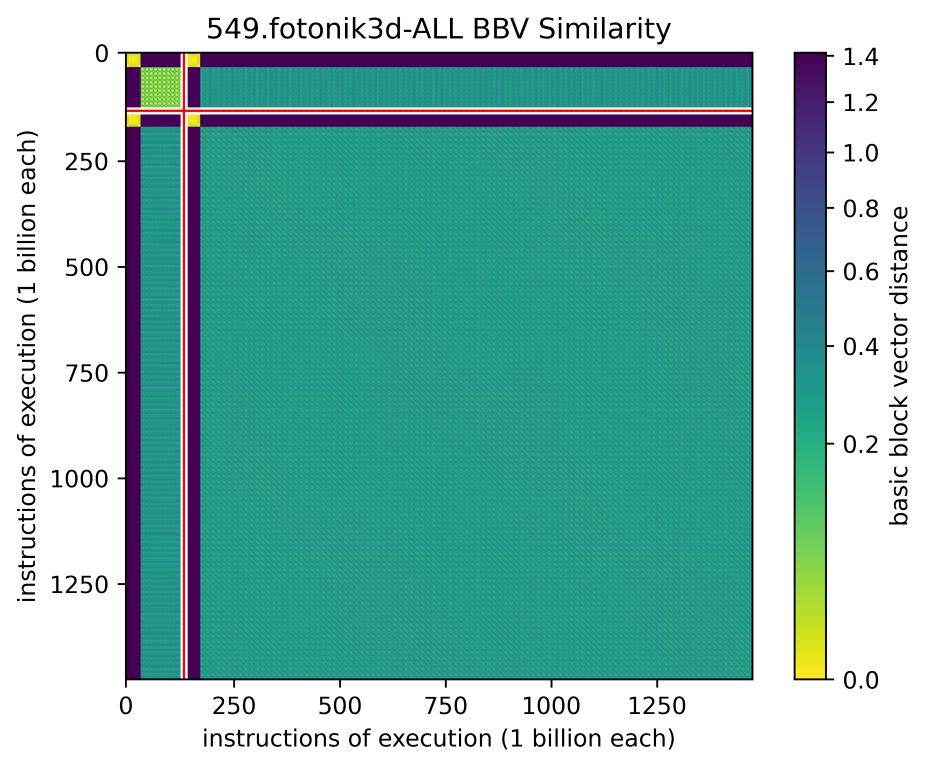}
            \label{fig:bbv_549}
        \end{subfigure}
        \\[+5pt]

        \begin{subfigure}[b]{\linewidth}
            \includegraphics[width=\linewidth]{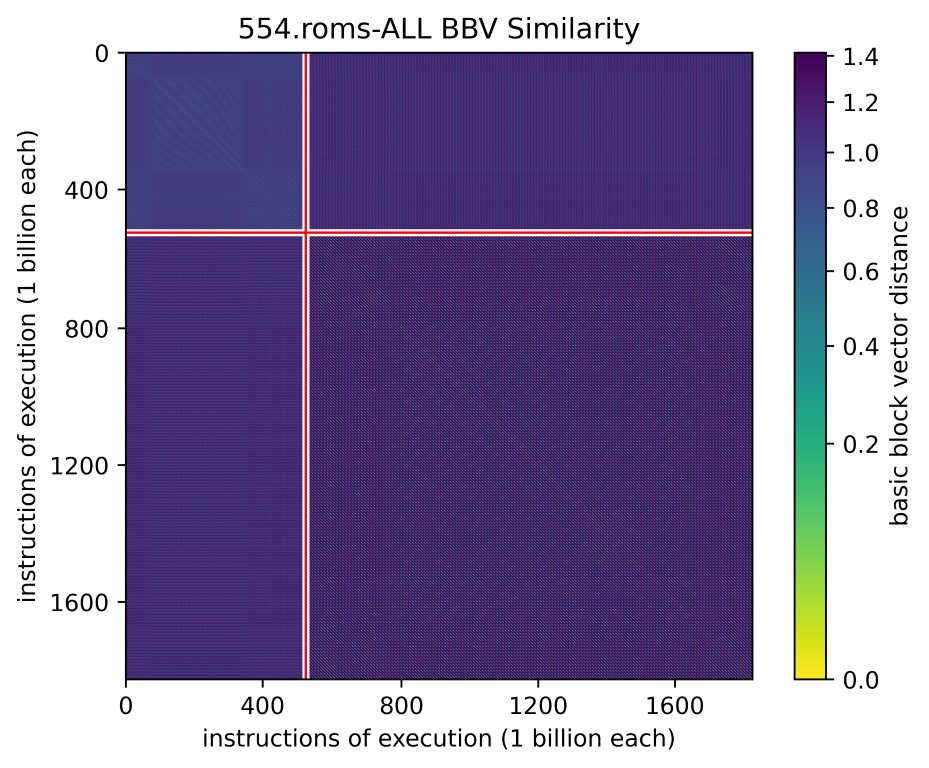}
            \label{fig:bbv_554}
        \end{subfigure}
        &
        \begin{subfigure}[b]{\linewidth}
            \includegraphics[width=\linewidth]{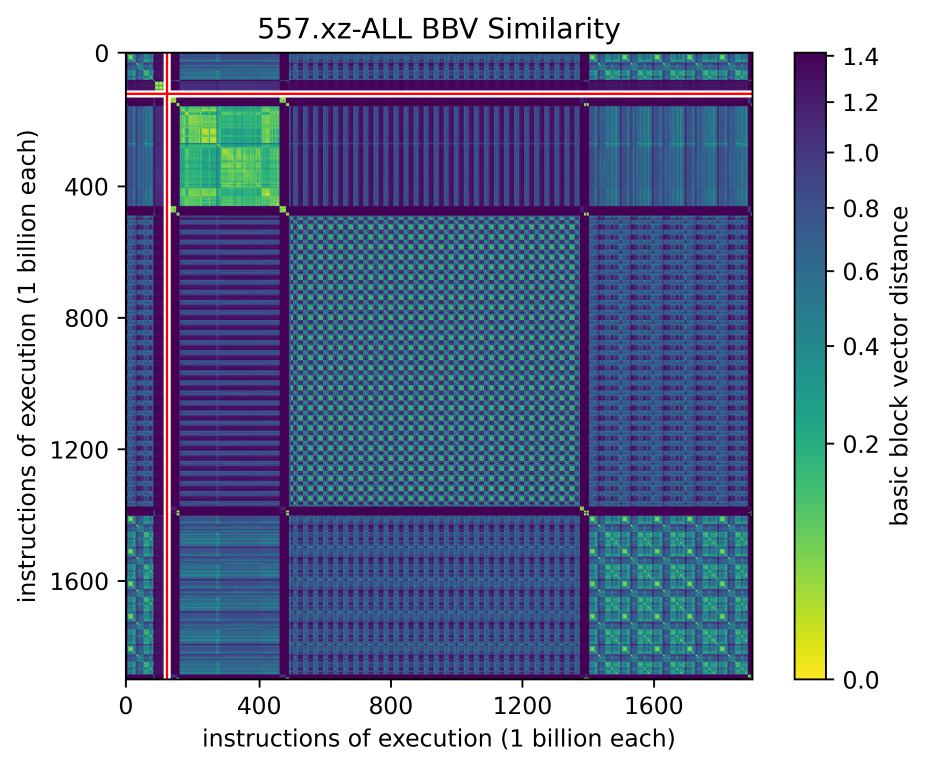}
            \label{fig:bbv_557}
        \end{subfigure}
        &
        \begin{subfigure}[b]{\linewidth}
            \includegraphics[width=\linewidth]{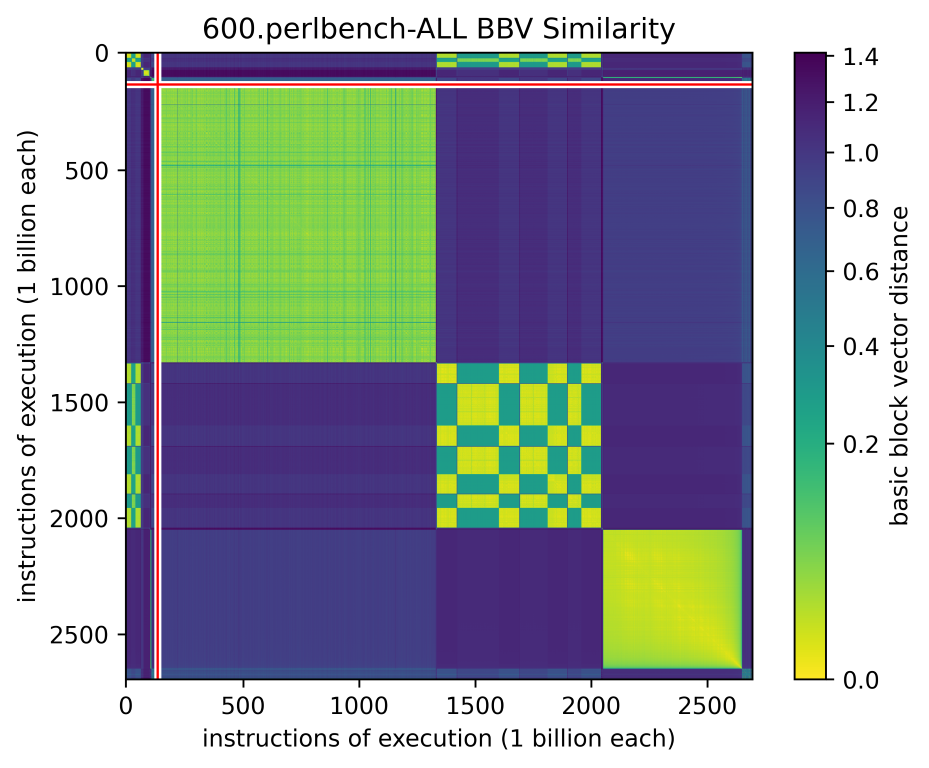}
            \label{fig:bbv_600}
        \end{subfigure}
    \end{tabularx}
    \Description{Grid of basic-block-vector (BBV) recurrence matrices for SPEC CPU2017 benchmarks. Each panel plots Euclidean BBV distance between train and reference execution intervals, with a boundary marker separating the train and reference runs.}
\end{figure*}

\begin{figure*}[t]
    \centering
    \ContinuedFloat
    \label{fig:bbv_perf7}
    \begin{tabularx}{\textwidth}{@{} *{3}{C} @{}}
        \begin{subfigure}[b]{\linewidth}
            \includegraphics[width=\linewidth]{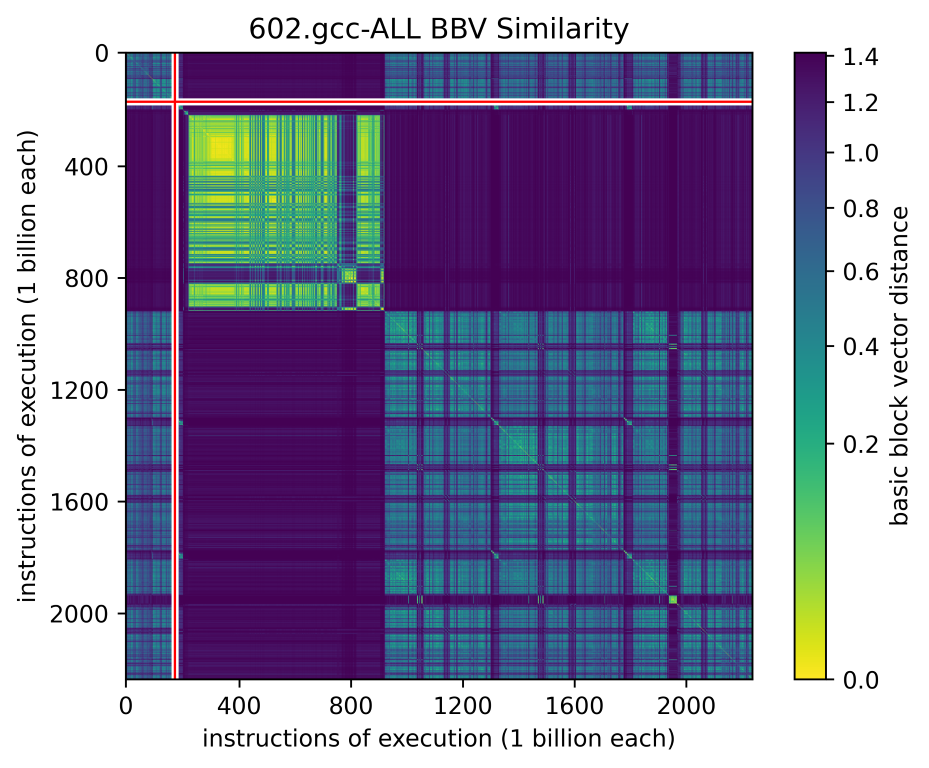}
            \label{fig:bbv_602}
        \end{subfigure}
        &
        \begin{subfigure}[b]{\linewidth}
            \includegraphics[width=\linewidth]{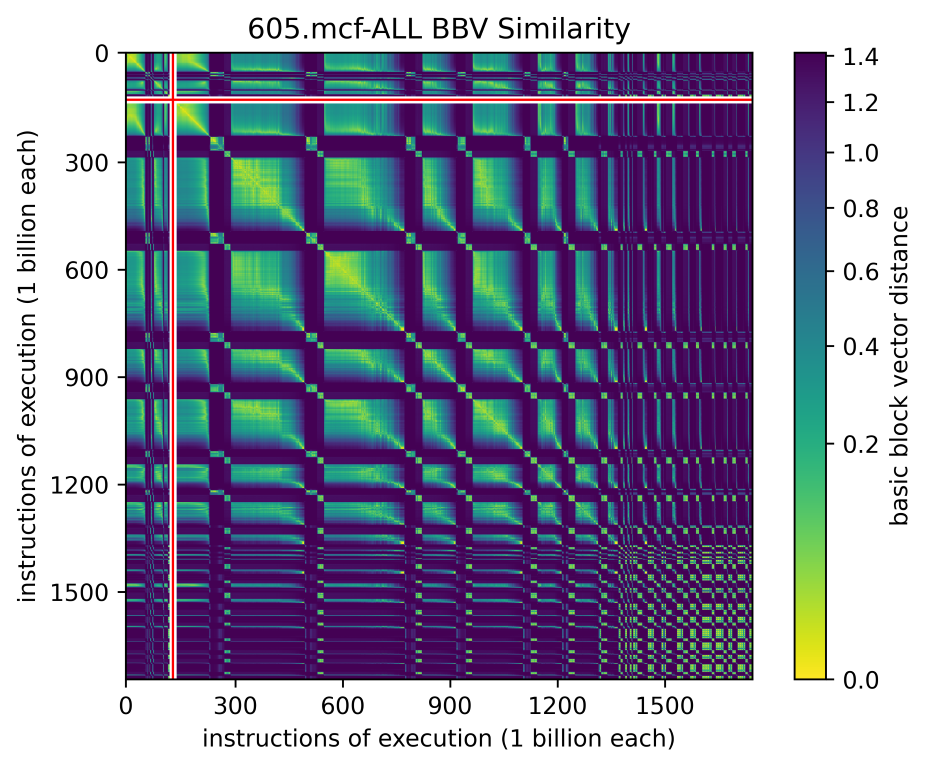}
            \label{fig:bbv_605}
        \end{subfigure}
        &
        \begin{subfigure}[b]{\linewidth}
            \includegraphics[width=\linewidth]{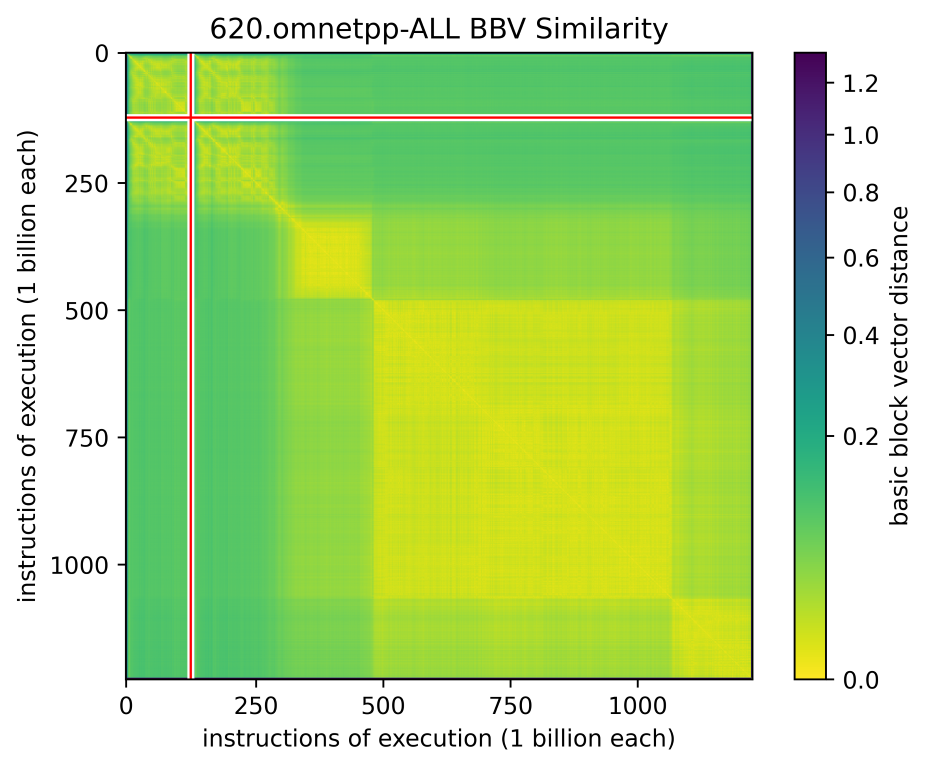}
            \label{fig:bbv_620}
        \end{subfigure}
        \\[+5pt]

        \begin{subfigure}[b]{\linewidth}
            \includegraphics[width=\linewidth]{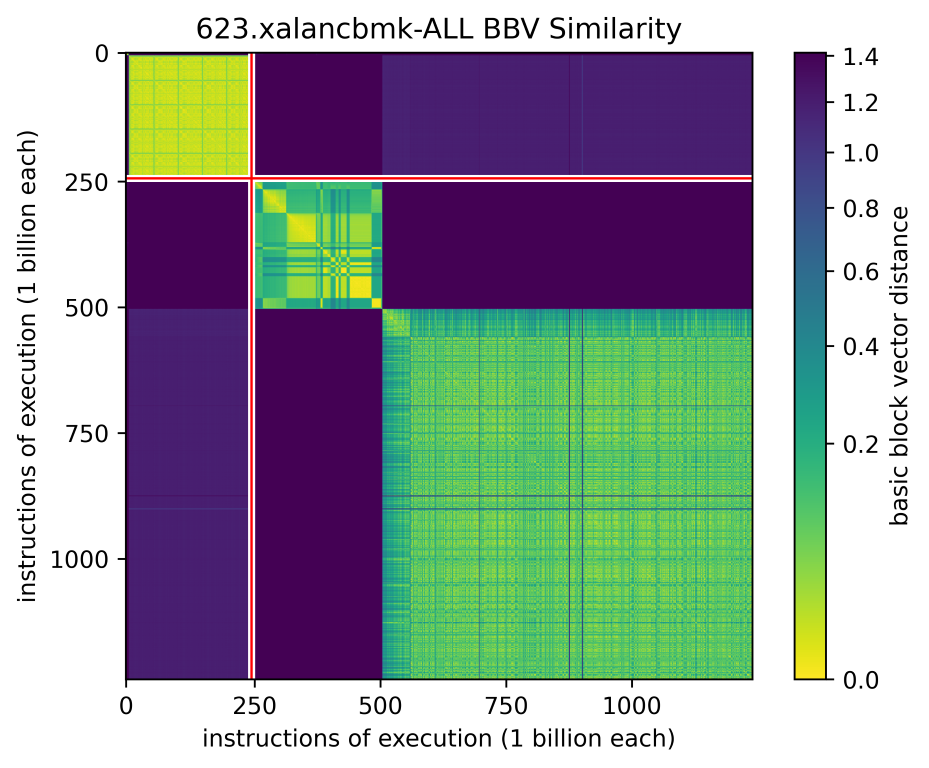}
            \label{fig:bbv_623}
        \end{subfigure}
        &
        \begin{subfigure}[b]{\linewidth}
            \includegraphics[width=\linewidth]{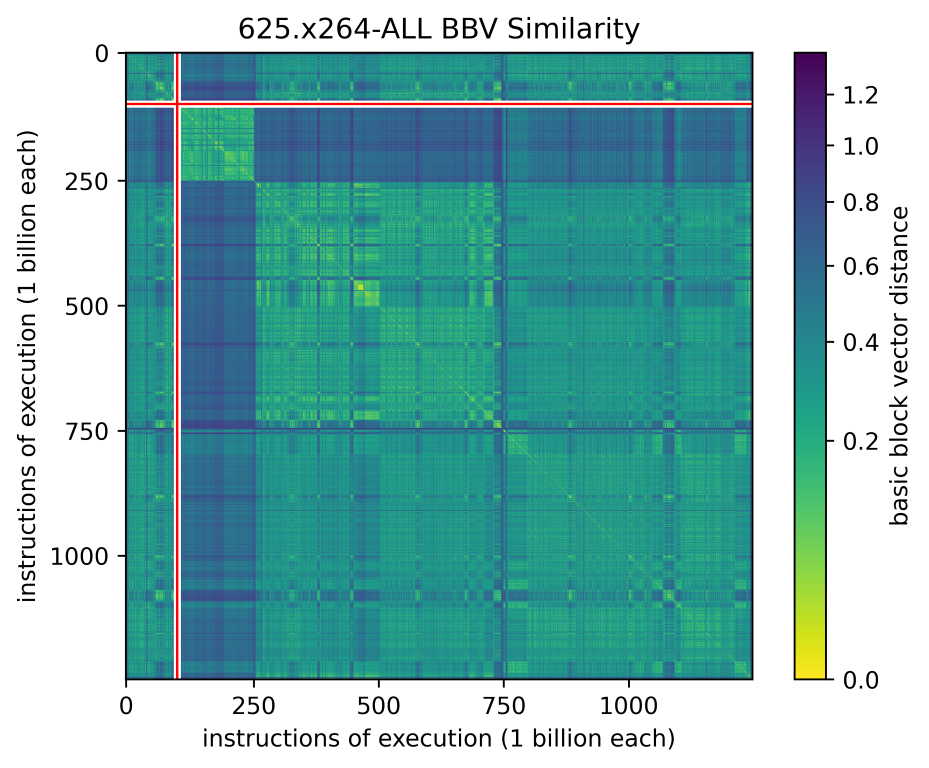}
            \label{fig:bbv_625}
        \end{subfigure}
        &
        \begin{subfigure}[b]{\linewidth}
            \includegraphics[width=\linewidth]{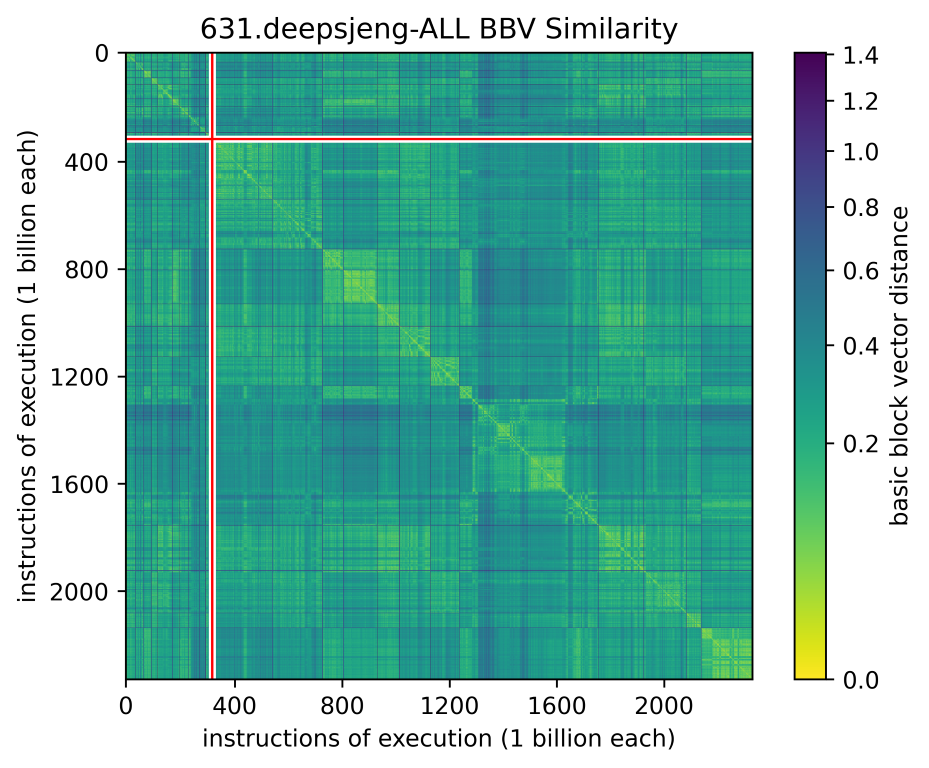}
            \label{fig:bbv_631}
        \end{subfigure}
        \\[+5pt]

        \begin{subfigure}[b]{\linewidth}
            \includegraphics[width=\linewidth]{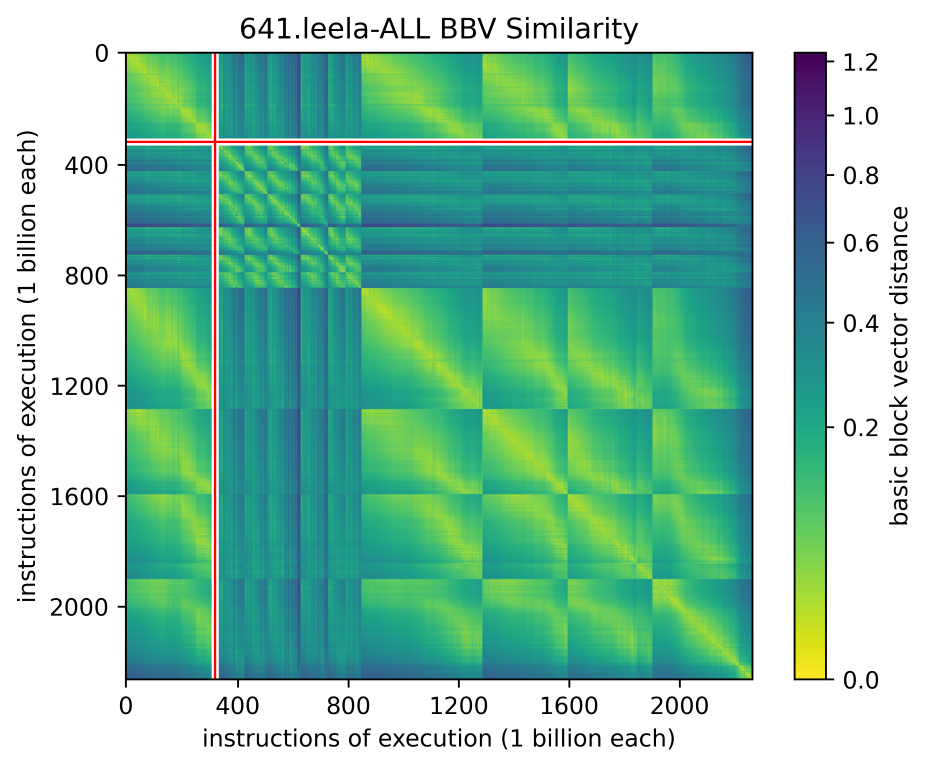}
            \label{fig:bbv_641}
        \end{subfigure}
        &
        \begin{subfigure}[b]{\linewidth}
            \includegraphics[width=\linewidth]{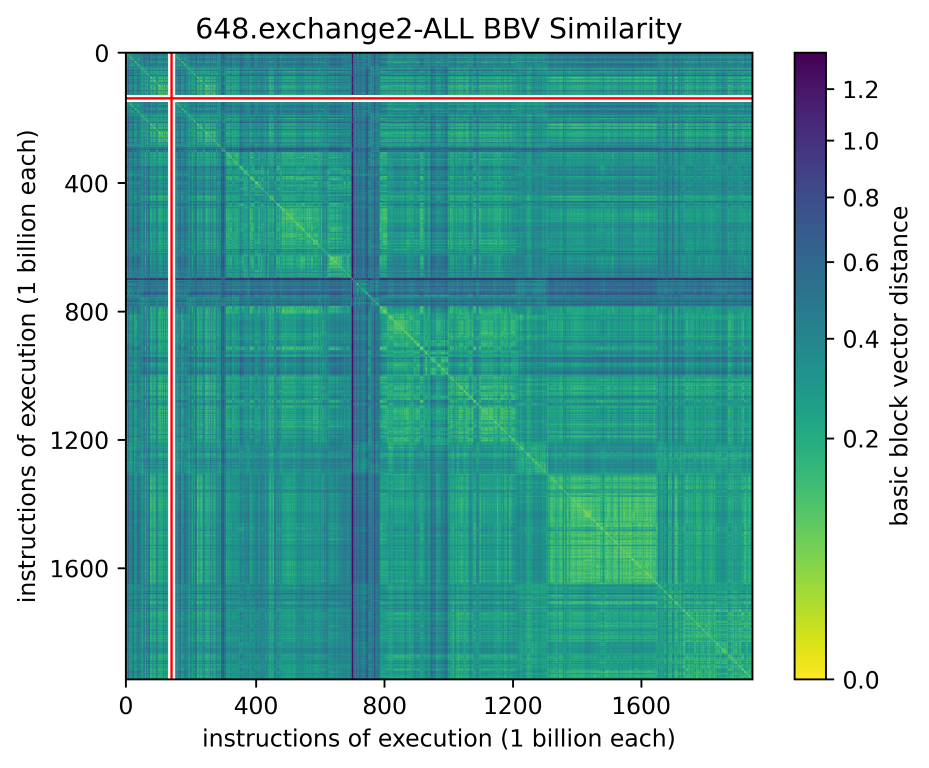}
            \label{fig:bbv_648}
        \end{subfigure}
        &
        \begin{subfigure}[b]{\linewidth}
            \includegraphics[width=\linewidth]{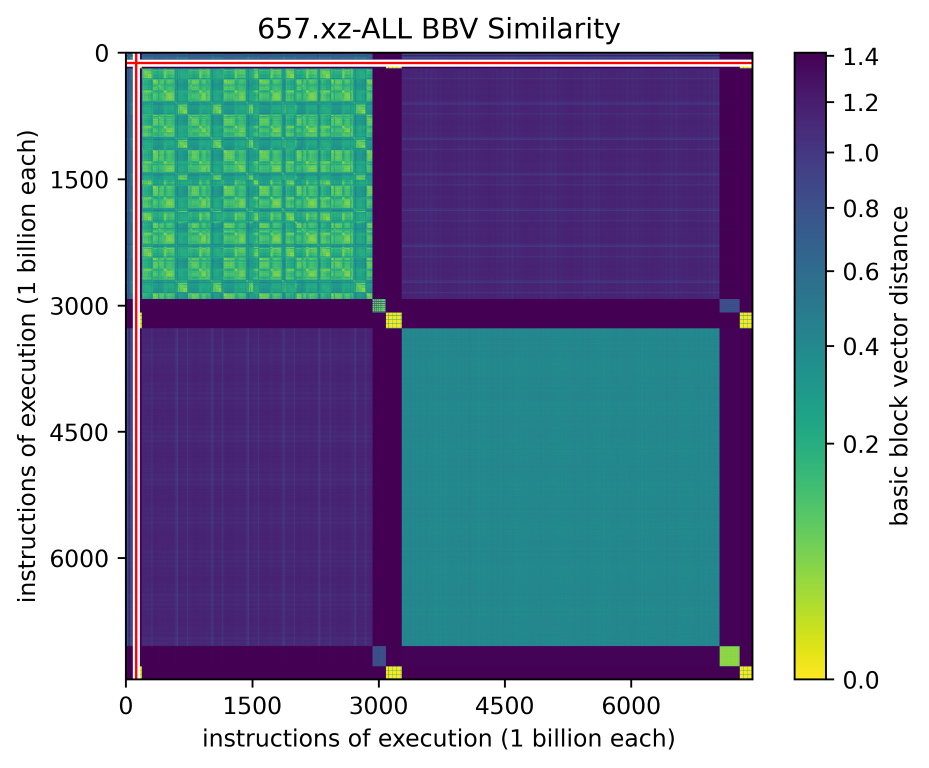}
            \label{fig:bbv_657}
        \end{subfigure}
    \end{tabularx}
    \Description{Grid of basic-block-vector (BBV) recurrence matrices for SPEC CPU2017 benchmarks. Each panel plots Euclidean BBV distance between train and reference execution intervals, with a boundary marker separating the train and reference runs.}
\end{figure*}

\clearpage
\begin{figure*}[p]
    \addtocounter{figure}{-1}
    \captionsetup{justification=raggedright,singlelinecheck=false}
    \caption{BBV recurrence between refrate and refspeed workloads using the same rate binary. These seven non-aliased workload pairs complement the train-to-reference comparisons in \autoref{fig:bbv_perf1} and \autoref{fig:bbv_perf4}. The first row contains CPU2017 pairs and the remaining rows contain CPU2026 pairs. The red marker separates refrate from refspeed; differences in the off-diagonal quadrants reveal phase changes between the two reference workloads. CPU2017 benchmarks whose official refspeed workload aliases refrate are omitted because they do not provide a distinct comparison.}
    \label{fig:bbv_refrate_refspeed}

    \centering
    \begin{tabularx}{\textwidth}{@{} *{3}{C} @{}}
        \\[+5pt]
        \begin{subfigure}[b]{\linewidth}
            \includegraphics[width=\linewidth]{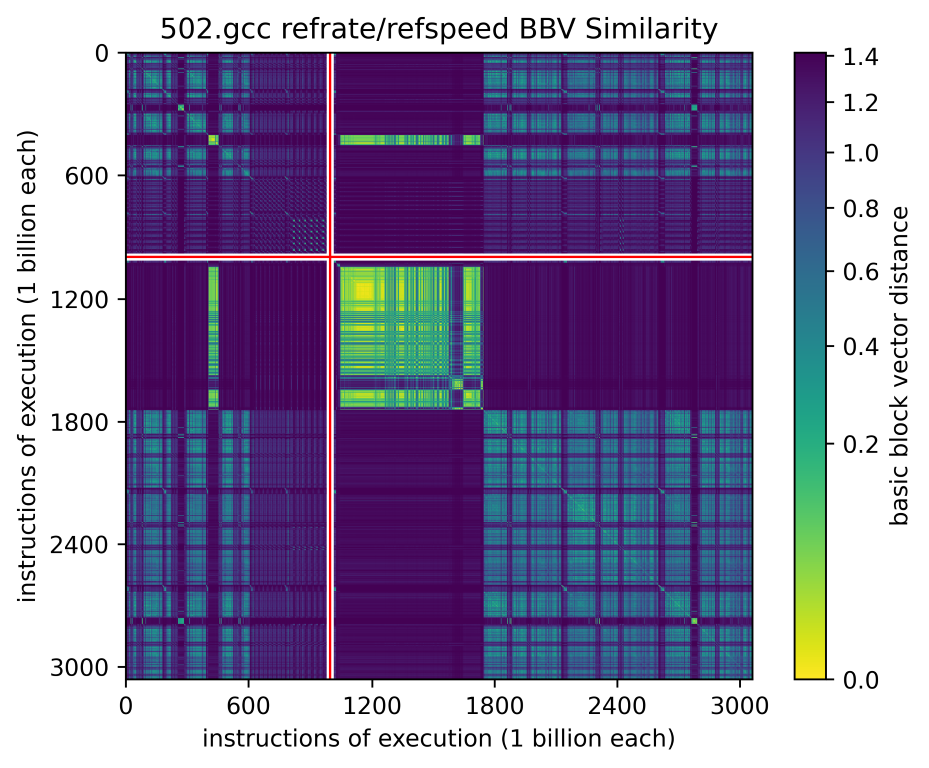}
            \label{fig:bbv_rate_speed_502}
        \end{subfigure}
        &
        \begin{subfigure}[b]{\linewidth}
            \includegraphics[width=\linewidth]{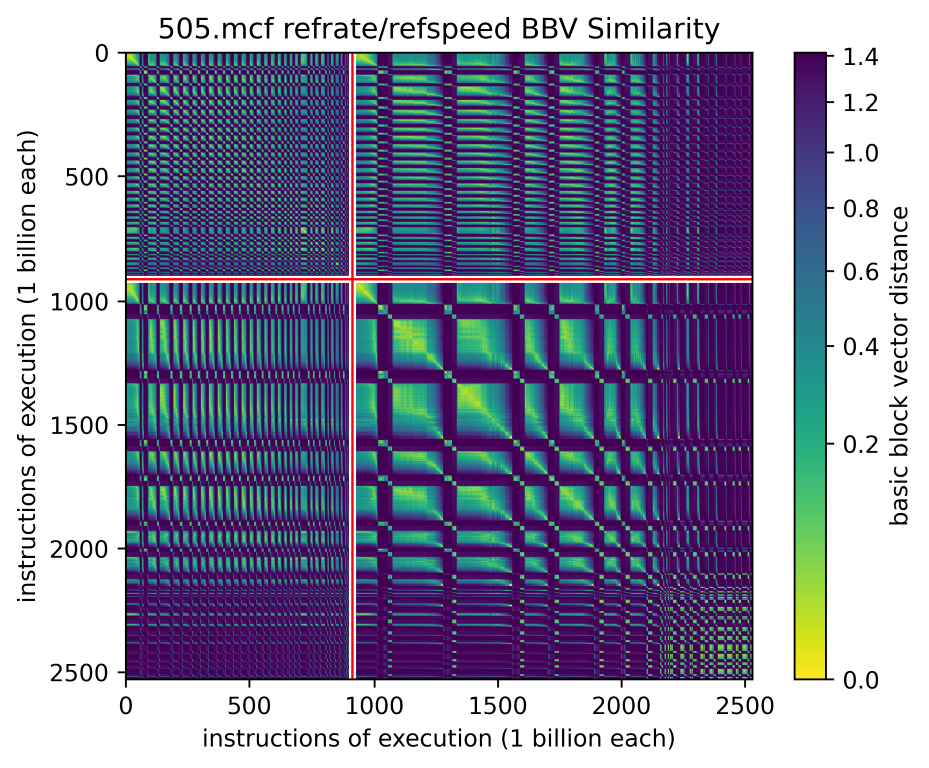}
            \label{fig:bbv_rate_speed_505}
        \end{subfigure}
        &
        \begin{subfigure}[b]{\linewidth}
            \includegraphics[width=\linewidth]{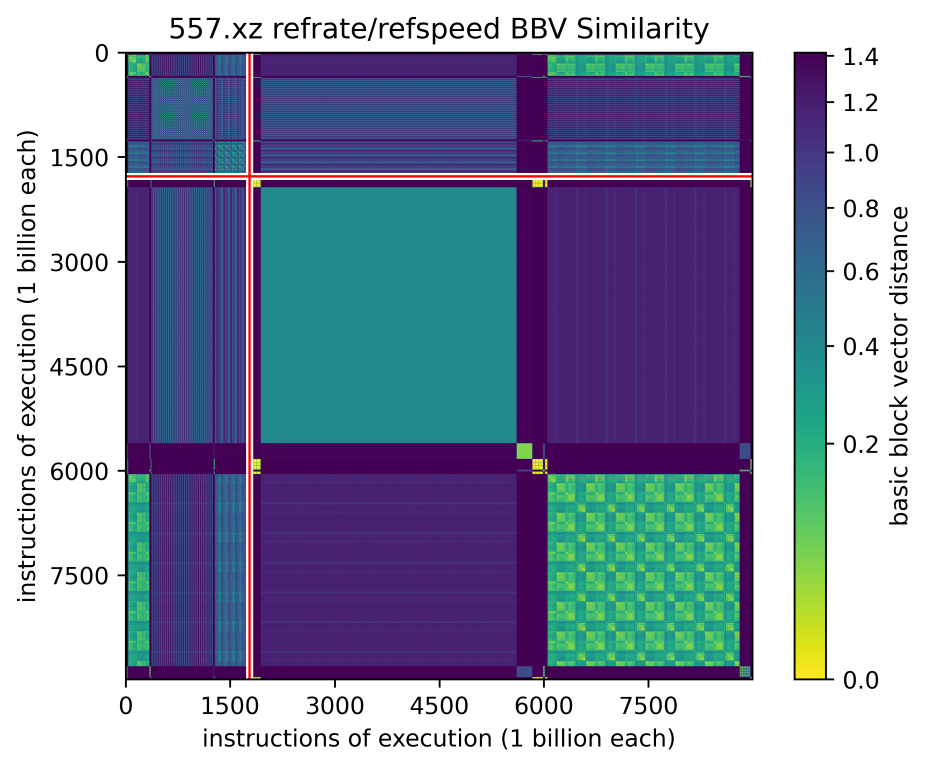}
            \label{fig:bbv_rate_speed_557}
        \end{subfigure}
        \\[+5pt]

        \begin{subfigure}[b]{\linewidth}
            \includegraphics[width=\linewidth]{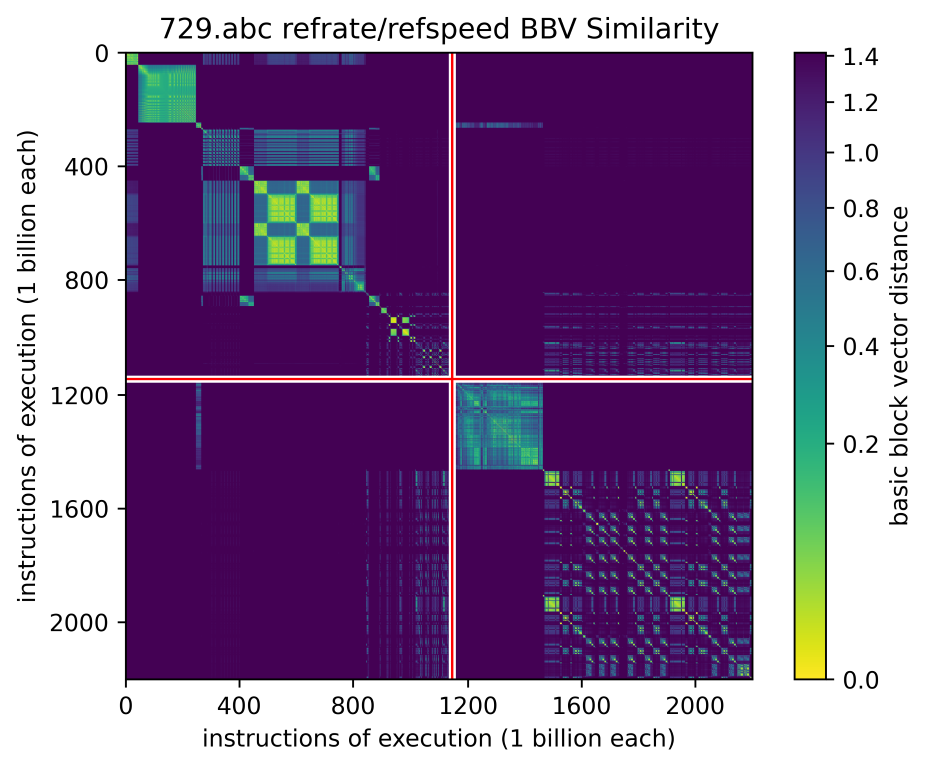}
            \label{fig:bbv_rate_speed_729}
        \end{subfigure}
        &
        \begin{subfigure}[b]{\linewidth}
            \includegraphics[width=\linewidth]{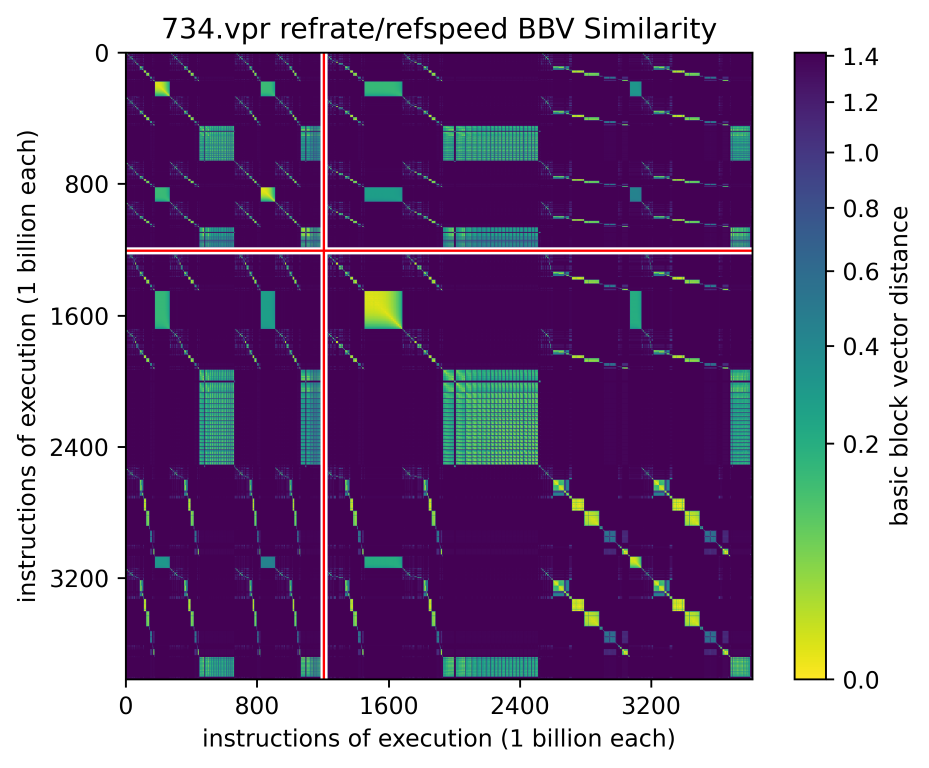}
            \label{fig:bbv_rate_speed_734}
        \end{subfigure}
        &
        \begin{subfigure}[b]{\linewidth}
            \includegraphics[width=\linewidth]{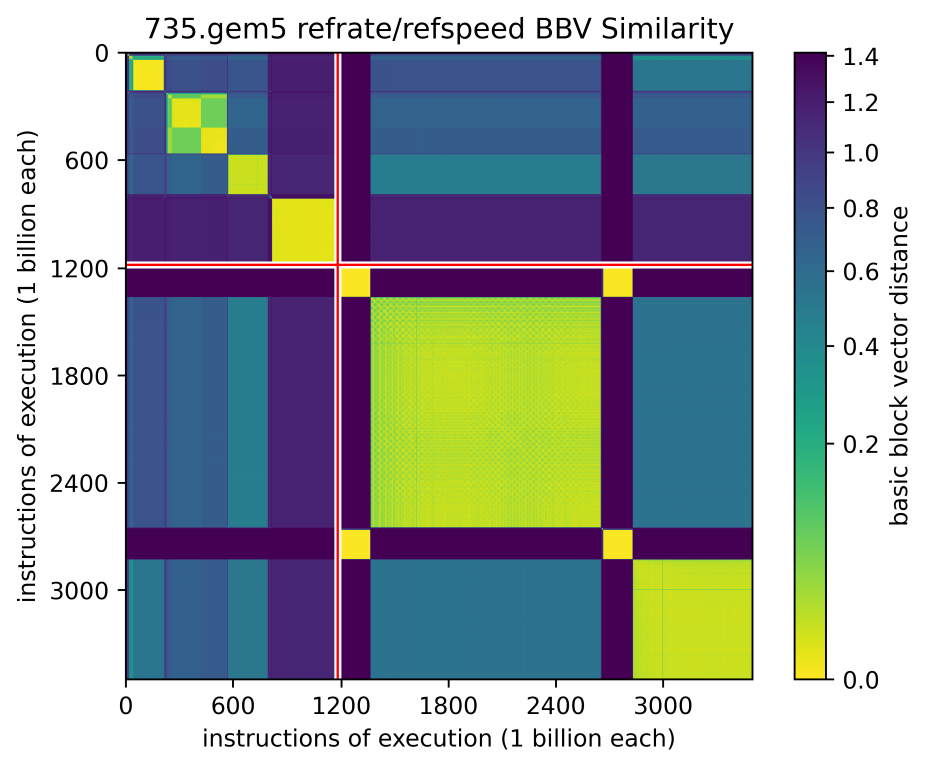}
            \label{fig:bbv_rate_speed_735}
        \end{subfigure}
        \\[+5pt]

        \begin{subfigure}[b]{\linewidth}
            \includegraphics[width=\linewidth]{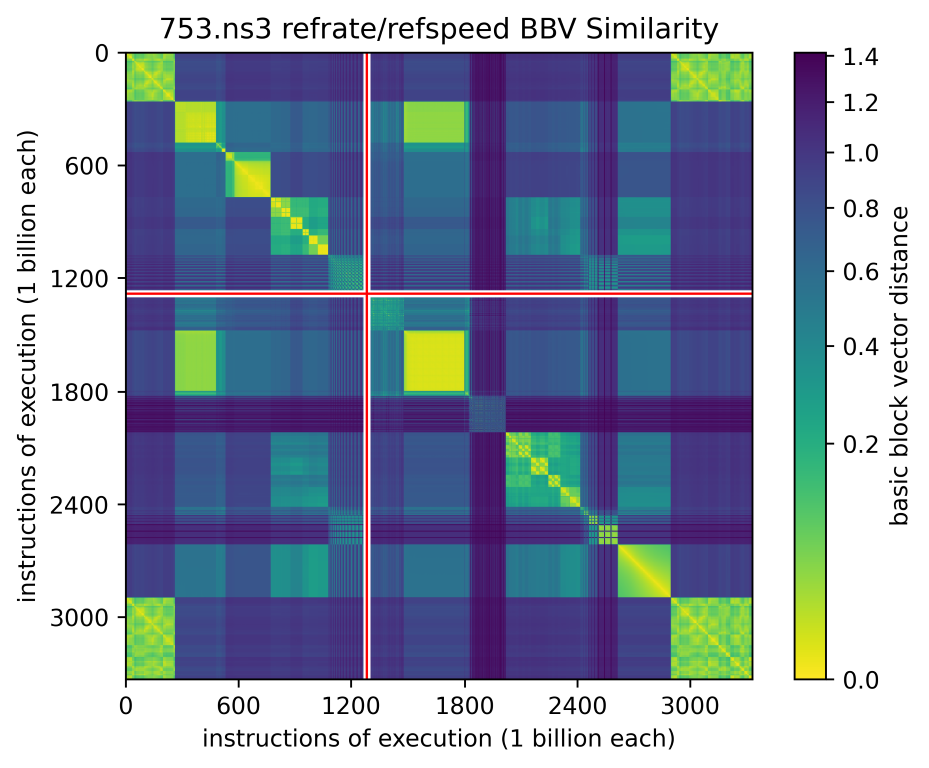}
            \label{fig:bbv_rate_speed_753}
        \end{subfigure}
    \end{tabularx}
    \Description{Grid of seven basic-block-vector (BBV) recurrence matrices comparing refrate and refspeed workloads of the same rate binary, with a red marker separating the refrate and refspeed intervals.}
\end{figure*}
\clearpage

\fi

\end{document}